\documentclass[preprint, superscriptaddress,amsmath, nofootinbib]{revtex4-1}
\pdfoutput=1
\usepackage{dcolumn}% Align table columns on decimal point
\usepackage{bm}% bold math
\usepackage{graphicx}% Include figure files
\usepackage{amssymb,amsmath}
\usepackage{units,changes}
\usepackage{color,url}
\usepackage{tabu}
\usepackage{array}
\usepackage[colorlinks=true,urlcolor=blue,anchorcolor=blue
,citecolor=blue,filecolor=blue,linkcolor=blue,menucolor=blue
,linktocpage=true,pdfproducer=medialab,pdfa=true]{hyperref}
\usepackage{colordvi}
\usepackage{subcaption}
\def\beqa{\begin{eqnarray}}
\def\eeqa{\end{eqnarray}}

\usepackage{soul}
\usepackage{multirow}
\usepackage{makecell} 
\usepackage{diagbox}
\usepackage{tabularx}

\begin{document}
%\preprint{CPTNP-2026-xxx}

\title{Probing dark showers through the electroweak portal at the LHC and in far detectors}
\def\slash#1{#1\!\!\!/}

\author{Wanyun Chen}
\email{241002026@njnu.edu.cn}
\affiliation{Department of Physics and Institute of Theoretical Physics, Nanjing Normal University, Nanjing, 210023, P. R. China}

\author{Chih-Ting Lu}
\email{ctlu@njnu.edu.cn}
\affiliation{Department of Physics and Institute of Theoretical Physics, Nanjing Normal University, Nanjing, 210023, P. R. China}
\affiliation{Nanjing Key Laboratory of Particle Physics and Astrophysics, Nanjing, 210023, China}

\begin{abstract}

Motivated by Higgs naturalness, we investigate a QCD-like dark sector coupled to the SM through heavy vectorlike $SU(2)_L$ fermion doublets. We study dark showers originating from $Z$ exotic decays and directly produced heavy-fermion decays in three benchmark scenarios with distinct Yukawa structures and dark pion masses of $1.5$ and $4~\mathrm{GeV}$. Exploiting multiple displaced vertices (DVs) and the angular correlation between jets and missing transverse momentum, we study semi-visible emerging jet (SVEJ) search at the High-Luminosity LHC. It can probe $\mathrm{BR}(Z\to\psi'\bar{\psi}')$ to $\mathcal{O}(10^{-5})$, while background-free searches in the CMS muon system and at AL3X reach $\mathcal{O}(10^{-8})$ and $\mathcal{O}(10^{-9})$, respectively. For direct heavy-fermion searches, we develop a dynamic-cone jet reconstruction strategy that determines the jet axis and cone radius from the angular distribution of multiple DVs, substantially improving the efficiency of signals. Our estimates indicate that electroweak fusion complements Drell-Yan production by extending the sensitivity to larger heavy-fermion masses. In Scenario~1, for $M=2~\mathrm{TeV}$ and $m_{\hat{\pi}}=4~\mathrm{GeV}$, the projected SVEJ exclusion reach extends to $|y|/M\simeq0.7~\mathrm{TeV}^{-1}$ and $0.4~\mathrm{TeV}^{-1}$ for Drell-Yan production and electroweak fusion, respectively, assuming three expected background events. For electroweak fusion, searches in the muon system and far detectors further extend the reach to $\mathcal{O}(10^{-1})~\mathrm{TeV}^{-1}$ and $\mathcal{O}(10^{-2})~\mathrm{TeV}^{-1}$, respectively. These searches probe both the portal couplings and the mediator mass scale, complementing existing constraints from $Z$ and Higgs exotic decays, CMS displaced-dimuon searches, and projected Belle~II searches for FCNC processes in $B$ decays.
%Direct production further complements exotic $Z$ decays by probing the mediator mass scale even at fixed $\mathcal{B}_Z$ and dark pion lifetimes.

%Bounds on undetected Higgs decays exclude the $4~\mathrm{GeV}$ benchmarks in Scenarios~2 and~3 throughout the heavy fermion mass range studied. 

\end{abstract}

\maketitle

%To-Do-List: 
%\begin{itemize} 
%\item Using the Feynruels to write down the full Lagrangian from the paper 2110.10691 and generate the UFO model file. 

%\item Arrange the proc card, param card, run card and pythia card (Hidden valley module) for the $W\gamma$ fusion process and dark showers in this model and then generate MC events. 

%\item Try to plot some kinematic distributions and design relevant event selections. 

%\item The main goal is to show the future bounds for the mass of heavy  $SU(2)_L$-doublet fermions versus the dark pion mass and decay width (related to the new Yukawa couplings).
%\end{itemize}

\newpage

\section{Introduction}

% %{\color{red}
% %1. The Higgs Electroweak Hierarchy Problem
% %}

With the discovery of the Higgs boson at the Large Hadron Collider (LHC) in 2012~\cite{ATLAS:2012yve,CMS:2012qbp}, all elementary particles predicted by the Standard Model (SM) have now been observed. Although its predictions have been tested to high precision~\cite{ALEPH:2005ab}, the SM leaves several questions open, including the nature of dark matter~\cite{Bertone:2004pz,Planck:2018vyg}, the origin of the matter--antimatter asymmetry in the Universe~\cite{Dine:2003ax,Morrissey:2012db}, and the electroweak hierarchy problem~\cite{Susskind:1978ms,Giudice:2008bi,Graham:2015cka}. The hierarchy problem stems from the quadratic sensitivity of the Higgs mass parameter to the ultraviolet (UV) cutoff. This sensitivity arises from loops involving the top quark, electroweak gauge bosons, and other SM particles. If the SM remains valid up to the grand unified theory (GUT) scale ($\sim 10^{16}\,\mathrm{GeV}$) or even the Planck scale ($\sim 10^{19}\,\mathrm{GeV}$), keeping the Higgs mass at the electroweak scale, $\mathcal{O}(100\,\mathrm{GeV})$, would require an extremely precise cancellation between the bare mass parameter and its radiative corrections.

% %{\color{red}
% %2. How to Address the Problem: Two Possible Approaches
% %}

One approach to this fine-tuning problem is to protect the Higgs mass through new symmetries. In supersymmetry (SUSY), contributions from superpartners cancel the quadratic divergences induced by SM particles~\cite{Dimopoulos:1981zb,Martin:1997ns}. In the Twin Higgs framework, a mirror symmetry ensures that the leading quadratically divergent contributions from the SM top quark and its twin partner together respect an approximate global $SU(4)$ symmetry~\cite{Chacko:2005pe}. Cosmological relaxation offers a dynamical alternative~\cite{Graham:2015cka}. In relaxion models, a new scalar field, the relaxion, scans the Higgs mass parameter as it evolves in the early Universe. Once the Higgs field acquires a nonzero vacuum expectation value (VEV), a backreaction potential can halt the relaxion's evolution and naturally stabilize the Higgs mass at the electroweak scale. In some realizations, a strongly interacting dark sector generates the periodic backreaction potential~\cite{Graham:2015cka,Beauchesne:2017ukw}. 
% %{\color{red}
% %3. Constraints from Collider Experiments and Phenomenological Searches
% %}
This possible link to Higgs naturalness motivates collider searches for strongly interacting dark sectors through the electroweak portal~\cite{Cheng:2021kjg,Cheng:2024aco}. In the Hidden Valley framework and related QCD-like dark sector models~\cite{Strassler:2006im}, dark quarks produced through portal interactions initiate dark parton showers. Subsequent hadronization produces a spectrum of dark hadrons.
%, including dark mesons. 
Depending on their masses, lifetimes, and couplings to the SM, these hadrons may decay at vertices displaced from the primary interaction point or escape the detector before decaying. The resulting signatures include emerging jets (EJs)~\cite{Schwaller:2015gea,Renner:2018fhh}, semi-visible jets (SVJs)~\cite{Cohen:2015toa,Cohen:2017pzm,Liu:2024rbe,Kar:2026yzj,Batz:2026jka}, semi-visible emerging jets (SVEJs)~\cite{Carmona:2024tkg,Carrasco:2025bct,Forsyth:2026dmy,Lu:2026mjq} and missing transverse momentum~\cite{Mies:2020mzw,Cheng:2024aco}.

The ATLAS and CMS collaborations have conducted extensive searches for long-lived particles (LLPs)~\cite{ATLAS:2023oti,CMS:2024trg,CMS:2024bvl}, EJs~\cite{CMS:2018bvr,CMS:2024gxp,ATLAS:2025bsz,ATLAS:2025lfx}, SVJs~\cite{CMS:2021dzg,ATLAS:2023swa,ATLAS:2025kuz,CMS:2026jur}, and mono-X~\cite{CMS:2018bvr,ATLAS:2021kxv,CMS:2021far,ATLAS:2020uiq,CMS:2020ulv}. These searches use displaced tracks and vertices, unusual jet substructure, and missing transverse momentum to constrain the parameter space of models beyond the SM (BSM)~\cite{Pierce:2017taw,Cohen:2020afv,Knapen:2021eip,Linthorne:2021oiz,Lu:2023gjk,Carrasco:2023loy,Chen:2025btv,Cheng:2026bqf,Li:2026jop}. Existing and proposed far detectors, including FASER~\cite{FASER:2022hcn}, MATHUSLA~\cite{Chou:2016lxi}, and AL3X~\cite{Gligorov:2018vkc}, offer complementary sensitivity to long-lived dark hadrons that may escape the main LHC detectors before decaying~\cite{Archer-Smith:2021ntx}. In addition to the decay properties of dark hadrons and their detector signatures, the mechanisms that produce dark showers provide insight into the portal interactions between the dark sector and the SM~\cite{Albouy:2022cin,Cheng:2024aco}.

% %{\color{red}
% %4. Current Status of Dark Shower Searches
% %}

At the LHC, dark showers can be produced through the electroweak portal via several mechanisms. One production channel of particular interest is the exotic decay of the $Z$ boson into a dark quark--antiquark pair~\cite{Cheng:2019yai,Cheng:2021kjg}. The $Z$ portal admits several UV realizations, including $U(1)_Y-U(1)_X$ mixing in the original Hidden Valley models~\cite{Strassler:2006im}, tripled top models~\cite{Cheng:2019yai}, and models with new $SU(2)_L$-doublet Dirac fermions~\cite{Cheng:2021kjg}. These models can produce similar dark showers through the $Z$ portal, so the shower signatures alone are generally insufficient to identify the underlying UV theory. Direct searches for the heavy mediators provide a complementary probe. In models with $U(1)_Y-U(1)_X$ mixing, searches for a heavy $Z'$ boson can target its decays to dark quarks or SM particles~\cite{Strassler:2006im,Cohen:2015toa}. Heavy $SU(2)_L$-doublet Dirac fermions can be produced directly through electroweak interactions~\cite{Cheng:2021kjg}. In the tripled top realization of Ref.~\cite{Cheng:2019yai}, the scalar top partners also transform as $SU(2)_L$ doublets and can therefore be pair-produced through electroweak interactions.

Even within a given UV theory, dark meson properties can substantially affect dark shower signatures. In the $SU(2)_L$-doublet fermion model of Ref.~\cite{Cheng:2021kjg}, different dark quark Yukawa structures and symmetries give rise to three representative scenarios. The first features a negligible or vanishing Yukawa matrix $\widetilde{Y}$, the second preserves an exact $U(1)$ symmetry, and the third preserves CP symmetry. The stability, decay mechanisms, and lifetime hierarchies of the dark pions differ among these scenarios. Previous studies have focused primarily on light and long-lived dark pions~\cite{Cheng:2021kjg}. In the first scenario, dimuon final states have received particular attention because of their clean experimental signature and relatively low SM backgrounds~\cite{Cheng:2024aco}. The phenomenology of heavier dark pions, including their additional visible decay channels and the resulting collider signatures, remains less explored across these scenarios.

% %{\color{red}
% %5. Main Objectives, Key Highlights, Novelty, and Significance of This Work
% %}

In this work, we investigate these signatures in a QCD-like dark sector coupled to the SM through heavy vectorlike $SU(2)_L$-doublet fermions. We study dark showers initiated by exotic $Z$ boson decays and by the decays of directly produced heavy fermions. For both production mechanisms, we consider all three scenarios and extend our analysis to benchmark dark pion masses of $1.5$ and $4~\mathrm{GeV}$.
These benchmarks allow us to explore additional visible final states, including $\pi^+\pi^-\pi^0$, $c\bar{c}$, and $\tau^+\tau^-$. Our analysis covers SVEJs identified using the inner tracker~\cite{Carrasco:2025bct}, displaced showers in the CMS muon system~\cite{CMS:2021juv,CMS:2024bvl,Liu:2025bbc}, and displaced vertices in proposed far detectors~\cite{Archer-Smith:2021ntx}. We also include constraints from Higgs and $Z$ boson exotic decays and from searches for displaced dimuons. The implications of electroweak precision measurements are discussed qualitatively. 

For direct heavy-fermion production, we study electroweak fusion alongside the conventional Drell--Yan (DY) process~\cite{Dev:2013wba,Alva:2014gxa}. We find that electroweak fusion becomes increasingly important at high mediator masses. The heavy fermions subsequently decay into a $W$, $Z$, or Higgs boson and a dark quark, which initiates a high-energy dark shower. To reconstruct the resulting dark jets, we develop a dynamic-cone method based on multiple displaced vertices. Searches for exotic $Z$ boson decays and direct heavy-fermion searches thus offer complementary probes of the decay properties of dark hadrons and the underlying electroweak mediators. Together, they provide new collider tests of QCD-like dark sectors motivated by possible solutions to the electroweak hierarchy problem.

% %{\color{red}
% %6. Outline of the Paper
% %}

The presentation is organized as follows. Section~\ref{sec:model} introduces the QCD-like dark sector with heavy $SU(2)_L$-doublet Dirac fermions and three benchmark scenarios are presented. In Sec.~\ref{sec:Zportal}, we evaluate the sensitivity of LHC and far-detector searches to several signatures of $Z$-portal dark showers. Section~\ref{sec:EWportal} examines the electroweak production and decay of heavy $SU(2)_L$-doublet Dirac fermions and the complementary dark-shower signatures they yield. In Sec.~\ref{sec:complementarity}, we discuss the theoretical and experimental constraints on the model parameter space and perform a combined analysis to assess their complementarity. We summarize our results and conclude in Sec.~\ref{sec:conclusion}. 

\section{QCD-like dark sector with the mixing of heavy $SU(2)_L$-doublet fermions}
\label{sec:model}

Following Ref.~\cite{Cheng:2021kjg}, we consider a QCD-like dark sector with a confining $SU(3)_d$ gauge symmetry and $N_f=2$ flavors of light Dirac fermions $\psi_i$. These fermions transform in the fundamental representation of $SU(3)_d$ and are singlets under the SM gauge group. Their interactions with the SM are mediated by two heavy vectorlike fermion doublets $Q_i=(Q_i^+,\,Q_i^0)^T$, which transform as $(\mathbf{1},\mathbf{2},1/2)$ under $SU(3)_c\times SU(2)_L\times U(1)_Y$ and as fundamentals under $SU(3)_d$. These quantum numbers allow renormalizable Yukawa interactions between the heavy fermions, the light dark quarks, and the SM Higgs doublet $H$. The relevant terms in the UV Lagrangian are
\begin{equation}
-\mathcal{L}_{\mathrm{UV}}
=\bar{Q}_L Y\psi_R H
+\bar{Q}_R\widetilde{Y}\psi_L H
+\bar{Q}_L M Q_R
+\bar{\psi}_L\omega\psi_R
+\mathrm{h.c.},
\end{equation}
where $Y$ and $\widetilde{Y}$ are the Yukawa coupling matrices, and $M$ and $\omega$ are the mass matrices of the heavy fermions and light dark quarks, respectively. All four matrices are $N_f\times N_f$. We work in a basis where $M$ is diagonal with real, positive entries.

At energies well below the heavy fermion masses and in the limit $M_i\gg |Y_{ij}|v,|\widetilde{Y}_{ij}|v$, the heavy fermions can be integrated out at tree level, where $v\simeq246~\mathrm{GeV}$ is the Higgs VEV. Retaining operators up to dimension-six, we obtain the following terms in the effective Lagrangian~\cite{Cheng:2021kjg},
\begin{equation}
\begin{aligned}
\mathcal L_{\mathrm{EFT}}
={}&
\frac12\overline{\psi}_R
Y^\dagger M^{-2}Y
\left[
|H|^2i\not D+i\gamma^\mu H^\dagger D_\mu H
\right]\psi_R+\mathrm{h.c.}
\\
&+\frac12\overline{\psi}_L
\widetilde Y^\dagger M^{-2}\widetilde Y
\left[
|H|^2i\not D+i\gamma^\mu H^\dagger D_\mu H
\right]\psi_L+\mathrm{h.c.}
\\
&-\overline{\psi}_L\omega\psi_R
+\overline{\psi}_L
\widetilde Y^\dagger M^{-1}Y
\psi_R|H|^2+\mathrm{h.c.}
\end{aligned}
\label{eq:L_eff}
\end{equation} 
After electroweak symmetry breaking (EWSB), we neglect the small corrections to the dark quark kinetic terms. The dark quark mass matrix and its diagonal form are then given by
\begin{equation}
m_\psi=\omega-\frac{v^2}{2}\widetilde{Y}^{\dagger}M^{-1}Y,
\qquad
m_{\psi'}=U_L^\dagger m_\psi U_R,
\end{equation}
where $\psi_{L,R}=U_{L,R}\psi'_{L,R}$. In the mass eigenstate basis, we define three dimensionless coupling matrices,
\begin{align}
A &= \frac{v^2}{2}U_R^\dagger Y^\dagger M^{-2}YU_R, \\
\widetilde{A} &= \frac{v^2}{2}U_L^\dagger\widetilde{Y}^\dagger M^{-2}\widetilde{Y}U_L, \\
B &= vU_L^\dagger\widetilde{Y}^\dagger M^{-1}YU_R.
\end{align}

The dimension-six and dimension-five operators induce the $Z$- and Higgs-portal interactions, respectively,
\begin{align}
\mathcal{L}_Z &=
-\frac{g_Z}{2}Z_\mu
\left(
\overline{\psi}'_R A\gamma^\mu\psi'_R
+
\overline{\psi}'_L\widetilde{A}\gamma^\mu\psi'_L
\right),\\
\mathcal{L}_h &=
\overline{\psi}'_L B\psi'_R h+\mathrm{h.c.},
\end{align}
where $g_Z=\sqrt{g^2+g'^2}$, with $g$ and $g'$ denoting the $SU(2)_L$ and $U(1)_Y$ gauge couplings, respectively, and $h$ denotes the physical Higgs boson. The relative strengths of the two portals depend on the flavor structures and hierarchies of the Yukawa matrices and the heavy fermion masses. We use the EFT to describe exotic $Z$ boson decays and dark pion decays, while retaining the full UV theory for the direct production and decay of heavy fermions. 

For $m_{\psi'_i}\ll\Lambda_d\ll M_i$, where $\Lambda_d$ is the dark confinement scale, the approximate chiral symmetry of the two-flavor dark sector is spontaneously broken according to $SU(2)_L^D\times SU(2)_R^D\rightarrow SU(2)_V^D$. The three resulting pseudo-Nambu--Goldstone bosons (pNGBs), referred to as dark pions, are represented in the dark quark mass eigenstate basis by
\begin{equation}
\hat{\pi}_a\sim\overline{\psi}'i\sigma_a\gamma_5\psi',
\qquad a=1,2,3,
\end{equation}
where $\sigma_a$ are the Pauli matrices. In the $CP$-conserving limit, $\hat{\pi}_1$ and $\hat{\pi}_3$ are $CP$-odd states with $J^{PC}=0^{-+}$, whereas $\hat{\pi}_2$ is a $CP$-even state with $J^{PC}=0^{--}$.

At leading order in chiral perturbation theory, the dark pion mass satisfies the Gell-Mann--Oakes--Renner (GMOR) relation~\cite{Berlin:2018tvf,Bernreuther:2019pfb,Cheng:2021kjg},
\begin{equation}
m_{\hat{\pi}}^2
=\hat{B}_0\operatorname{Tr}(m_{\psi'})
\simeq4\pi\hat{f}_\pi\operatorname{Tr}(m_{\psi'}),
\end{equation}
where $\hat{B}_0$ is a low-energy constant related to the dark quark condensate. We adopt the naive dimensional analysis (NDA) estimate $\hat{B}_0\simeq4\pi\hat{f}_\pi$. The dark pion decay constant $\hat{f}_\pi$ is defined through the matrix element of the dark axial-vector current,
\begin{equation}
\langle 0|
\overline{\psi}'\gamma^\mu\gamma_5
\frac{\sigma_a}{2}\psi'
|\hat{\pi}_b(p)\rangle
=-i\delta_{ab}\hat{f}_\pi p^\mu.
\end{equation}

Previous studies have extensively investigated dark pion decays into $\mu^+\mu^-$~\cite{Cheng:2021kjg,Cheng:2024aco}. We extend the analysis to heavier dark pions with two representative benchmark masses, $m_{\hat{\pi}}=1.5~\mathrm{GeV}$ and $4~\mathrm{GeV}$. At $1.5~\mathrm{GeV}$, we focus on a variety of hadronic decay channels. At $4~\mathrm{GeV}$, heavier SM final states, such as $\tau^+\tau^-$ and $c\bar{c}$, become kinematically accessible and can have sizable branching fractions, while sufficient phase space remains for the production of multiple dark pions in a shower. Substantially larger dark pion masses would further restrict the available phase space for dark hadron production and could reduce the dark pion multiplicity. These two benchmarks therefore allow us to explore different decay regimes while retaining a sufficiently rich dark shower phenomenology. In the collider simulations, we neglect the small mass splittings among the three dark pions and assign them a common mass at each benchmark, while retaining their distinct lifetimes. 
%The parameter choices and corresponding dark pion lifetimes for the three benchmark scenarios are discussed in Sec.~\ref{sec:three scenarios}. 

Below the dark confinement scale, we use chiral perturbation theory to match the effective interactions between dark quarks and SM particles onto those of dark pions. At leading order, single dark pion decays through the $Z$ and Higgs portals are governed by the dark axial-vector current and the pseudoscalar density, respectively~\cite{Cheng:2021kjg}.

For $m_{\hat{\pi}}\ll m_Z$, integrating out the $Z$ boson and using the conservation of the SM fermion vector current yields the effective interaction
\begin{equation}
\mathcal{L}_{\hat{\pi}f\bar{f}}^{Z}
=-\sum_{b,f}
\frac{c_f}{f_a^{(b)}}
\partial_\mu\hat{\pi}_b
\bar{f}\gamma^\mu\gamma_5 f,
\end{equation}
where $c_f=T_{Lf}^{3}$ is the third component of the weak isospin of the SM fermion $f$, and $f_a^{(b)}$ is the effective axion-like particle (ALP) decay constant associated with $\hat{\pi}_b$,
\begin{equation}
\frac{1}{f_a^{(b)}}=
\frac{\hat{f}_\pi}{2v^2}
\operatorname{Tr}
\left[\sigma_b(A-\widetilde{A})\right].
\end{equation}
The corresponding tree-level partial decay width is
\begin{equation}
\Gamma_Z(\hat{\pi}_b\to f\bar{f})
=
\frac{N_c^f}{2\pi}
\frac{c_f^2m_f^2m_{\hat{\pi}_b}}
{|f_a^{(b)}|^2}
\left(1-\frac{4m_f^2}{m_{\hat{\pi}_b}^2}\right)^{1/2}.
\end{equation}

The Higgs portal induces dark pion--Higgs mixing, with the leading-order mixing angle given by
\begin{equation}
\sin\theta^{(b)}
=
\frac{\hat{f}_\pi\hat{B}_0}
{2(m_h^2-m_{\hat{\pi}_b}^2)}
\operatorname{Tr}
\left[i\sigma_b(B-B^\dagger)\right].
\end{equation}
The resulting effective interaction and tree-level partial decay width are
\begin{equation}
\mathcal{L}_{\hat{\pi}f\bar{f}}^{h}
=-\sum_{b,f}
\sin\theta^{(b)}
\frac{m_f}{v}
\hat{\pi}_b\bar{f}f,
\end{equation}
\begin{equation}
\Gamma_h(\hat{\pi}_b\to f\bar{f})
=
\frac{N_c^f}{8\pi}
|\sin\theta^{(b)}|^2
\frac{m_f^2m_{\hat{\pi}_b}}{v^2}
\left(1-\frac{4m_f^2}{m_{\hat{\pi}_b}^2}\right)^{3/2},
\end{equation}
where $N_c^f=3$ for quarks and $N_c^f=1$ for leptons. 

In the $CP$-conserving limit, the $CP$-odd dark pions $\hat{\pi}_{1,3}$ decay through the $Z$ portal, whereas the $CP$-even dark pion $\hat{\pi}_2$ decays through the Higgs portal. In the presence of $CP$ violation, a single dark pion may decay through both portals, as occurs for $\hat{\pi}^0\equiv\hat{\pi}_3$ in Scenario~2 discussed in Sec.~\ref{sec:model}. For $f\bar f$ final states, interference between the $Z$- and Higgs-mediated amplitudes vanishes after summing over spins. Following Ref.~\cite{Cheng:2021kjg}, we neglect it for more complex final states.

For GeV-scale dark pions, the tree-level fermionic decay widths alone are insufficient to describe the full decay pattern. In particular, nonperturbative QCD effects become important at low masses, requiring an explicit treatment of exclusive hadronic decay channels. We therefore adopt the decay results for ALPs and Higgs-mixed scalars presented in Ref.~\cite{Cheng:2021kjg}. We extract the approximate branching fractions of the dominant decay modes at the two benchmark masses from the corresponding curves in Figs.~1, 2, and 4 of that reference. The results, summarized in Tables~\ref{tab:dark_pion_BR}, serve as representative inputs to our Monte Carlo simulations\footnote{The number of decimal places retained in the tables reflects the numerical inputs used in the simulations and does not indicate the theoretical precision of the predictions. Since only the dominant decay channels are listed, the quoted branching fractions need not sum to unity.}. 

\begin{table*}[t]
\centering
\renewcommand{\arraystretch}{1.15}

%==================== (a) ====================
\begin{tabular*}{\linewidth}
{@{\extracolsep{\fill}}l c c c c c c@{}}
\hline\hline
\multicolumn{7}{c}{
(a) $m_{\hat{\pi}}=1.5~\mathrm{GeV}$:
$Z$ portal and $\hat{\pi}^0$
} \\
\hline
$\mathrm{BR}$
& $\pi^+\pi^-\pi^0$
& $K\bar{K}\pi$
& $3\pi^0$
& $\pi\pi\eta$
& $K^+K^-\pi^0$
& $K\bar{K}$ \\
\hline
$Z$ portal
& $78.75\%$
& $4.78\%$
& $4.29\%$
& $3.45\%$
& $2.90\%$
& -- \\
$\hat{\pi}^0$
& $78.05\%$
& $4.54\%$
& $4.23\%$
& $3.34\%$
& $2.73\%$
& $2.77\%$ \\
\hline\hline
\end{tabular*}
\par\nointerlineskip
%==================== (b) ====================
\begin{tabular*}{\linewidth}
{@{\extracolsep{\fill}}l c c c c@{}}
\multicolumn{5}{c}{
(b) $m_{\hat{\pi}}=1.5~\mathrm{GeV}$:
Higgs portal
} \\
\hline
$\mathrm{BR}$
& $K\bar{K}$
& $4\pi,\eta\eta,\ldots$
& $\mu^+\mu^-$
& $\pi\pi$ \\
\hline
Higgs portal
& $74.40\%$
& $13.35\%$
& $9.39\%$
& $2.61\%$ \\
\hline\hline
\end{tabular*}
\par\nointerlineskip
%==================== (c) ====================
\begin{tabular*}{\linewidth}
{@{\extracolsep{\fill}}l c c c c c@{}}
\multicolumn{6}{c}{
(c) $m_{\hat{\pi}}=4~\mathrm{GeV}$:
$Z$ portal, Higgs portal and $\hat{\pi}^0$
} \\
\hline
$\mathrm{BR}$
& $\tau^+\tau^-$
& $c\bar{c}$
& $gg$
& $s\bar{s}$
& $\mu^+\mu^-$ \\
\hline
$Z$ portal
& $43.24\%$
& $50.57\%$
& $5.95\%$
& --
& -- \\
Higgs portal
& $48.76\%$
& $23.44\%$
& $21.54\%$
& $3.98\%$
& -- \\
$\hat{\pi}^0$
& $46.69\%$
& $34.27\%$
& $15.44\%$
& $2.36\%$
& $1.21\%$ \\
\hline\hline
\end{tabular*}

\caption{\label{tab:dark_pion_BR}
Approximate branching fractions of the dominant dark pion
decay modes for the $Z$ and Higgs portals and for
$\hat{\pi}^0$ in Scenario~2 with $r=1$, at
$m_{\hat{\pi}}=1.5$ and $4~\mathrm{GeV}$.
In panel (a), the $K\bar{K}\pi$ channel includes
$K^+\bar{K}^0\pi^-$ and its charge-conjugate mode,
while $\pi\pi\eta$ includes $\pi^+\pi^-\eta$
and $\pi^0\pi^0\eta$.
Dashes indicate that no branching fraction is quoted for the corresponding channel.}
\end{table*}

In the Monte Carlo simulations, we approximate the inclusive contribution from $4\pi,\eta\eta,\ldots$ final states by the $4\pi$ channel, which we further divide into the $\pi^+\pi^-2\pi^0$ and $2(\pi^+\pi^-)$ subchannels. The $K\bar{K}$ final state includes both $K^+K^-$ and $K^0\bar{K}^0$ modes. 

In Scenario~2 and Scenario~3, we define $r\equiv y/\widetilde{y}$, where $y$ and $\widetilde{y}$ characterize the overall strengths of the two Yukawa matrices. In Scenario~2, for $r=1$, we adopt the $\hat{\pi}^0$ branching fractions from the lower panels of Fig.~4 in Ref.~\cite{Cheng:2021kjg}. These correspond to the reference benchmark with $M=1.1~\mathrm{TeV}$, $y\widetilde{y}/M$ saturating the invisible Higgs decay bound used in that reference, and $\hat{f}_\pi$ determined by Eq.~(4.13) therein. For $r=100$, the $Z$ portal dominates, and we use the branching fractions from Fig.~1 of the same reference. For simplicity, we keep the branching fractions fixed across the heavy fermion mass benchmarks considered in this work. For $r=1$, this approximation neglects the dependence of the relative contributions of the two portals on the heavy fermion mass. We do not quantify its impact on the projected sensitivities.

Depending on Yukawa structures and dark-sector symmetries, dark pions can exhibit distinct decay patterns, lifetime hierarchies, and stability properties, leading to a variety of dark shower signatures. 
%In the next section, we describe three representative benchmark scenarios in detail. 
%\section{Benchmark points}
%\label{sec:three scenarios}
Following the framework established in Ref.~\cite{Cheng:2021kjg}, we consider three representative scenarios characterized by different Yukawa structures, dark-sector symmetries, and dark pion decay patterns. Throughout the rest parts of this section, we denote the heavy fermion mass matrix by $\mathbf{M}=\operatorname{diag}(M_1,M_2)$ and use $M\equiv M_2$ as the reference heavy fermion mass scale. 

\begin{itemize}

\item \textbf{Scenario 1: $\widetilde{Y}=0$.}

%Following
As in Ref.~\cite{Cheng:2021kjg}, we adopt the following benchmark textures for the Yukawa and heavy fermion mass matrices,
\begin{equation}
Y=y
\begin{pmatrix}
\sqrt{2} & \dfrac{1}{\sqrt{2}}e^{i\pi/3} \\
\dfrac{1}{3} & 1
\end{pmatrix},
\qquad
\mathbf{M}=M
\begin{pmatrix}
\dfrac{3}{2} & 0 \\
0 & 1
\end{pmatrix}.
\end{equation}

We further assume degenerate dark quark mass parameters, $\omega_1=\omega_2$, such that $\omega=\omega_1\mathbf{I}_2$. In this limit, the complex phase in $Y$ can be removed by a $U(2)$ rotation of the dark quark fields, and the dark sector preserves $CP$ symmetry. Since $\widetilde{Y}=0$, both $\widetilde{A}$ and $B$ vanish, eliminating the leading dimension-five Higgs portal interaction. Neglecting corrections to the dark quark kinetic terms, the dark quark mass matrix and dark pion mass relation reduce to
\begin{equation}
m_{\psi'}=\omega_1\mathbf{I}_2,
\qquad
m_{\hat{\pi}}^2\simeq8\pi\hat{f}_\pi\omega_1.
\end{equation}

For $Z$-mediated dark pion decays, we adopt the phase convention introduced in Eq.~(4.2) of Ref.~\cite{Cheng:2021kjg}. Keeping the original Yukawa matrix $Y$, we implement the corresponding field redefinition through the rotated pion generators
\begin{equation}
\sigma'_b=U\sigma_b U^\dagger,
\qquad
U=\operatorname{diag}(e^{i\hat{\alpha}},1),
\end{equation}
where
\begin{equation}
\hat{\alpha}
=\arg\left[(Y^\dagger\mathbf{M}^{-2}Y)_{12}\right]
=\arctan\left(\frac{2\sqrt{3}}{5}\right).
\end{equation}
In this convention, $\operatorname{Tr}(\sigma'_2 A)=0$, and only $\hat{\pi}_1$ and $\hat{\pi}_3$ couple directly to the $Z$ boson at leading order. In our collider analysis, we assume that $\hat{\pi}_2$ is stable on detector scales. The effective ALP decay constants of the two unstable dark pions are approximately~\cite{Cheng:2021kjg}
\begin{equation}
f_a^{(1)}\simeq3.0\frac{M^2}{y^2\hat{f}_\pi},
\qquad
f_a^{(3)}\simeq-18\frac{M^2}{y^2\hat{f}_\pi}.
\end{equation}

We further assume that $\hat{\pi}_1$ and $\hat{\pi}_3$ are approximate propagation eigenstates with the effective couplings given above. We treat their decays independently and neglect the small dark pion mass splittings in the collider kinematics. The two unstable dark pions decay through the same $Z$ portal and therefore share the same branching ratios in the common-mass approximation, while their proper decay lengths scale as $|f_a^{(b)}|^2$.

Motivated by the above effective decay constants, we adopt the following phenomenological lifetime hierarchy in our collider simulations,
\begin{equation}
c\tau_{\hat{\pi}_1}:c\tau_{\hat{\pi}_3}
\simeq 1:36.
\end{equation} 

\item \textbf{Scenario 2: Exact $U(1)$.}

In this scenario, we impose an exact dark $U(1)$ symmetry under which $\{\psi,Q\}\rightarrow e^{ix\sigma_3}\{\psi,Q\}$. The Yukawa and mass matrices are therefore diagonal in flavor space. Following Ref.~\cite{Cheng:2021kjg}, we adopt
\begin{equation}
\begin{aligned}
Y&=y\begin{pmatrix}
\dfrac{1}{3} & 0 \\
0 & 1
\end{pmatrix},
\qquad
\widetilde{Y}=\widetilde{y}
\begin{pmatrix}
3e^{i\pi/3} & 0 \\
0 & e^{-i\pi/4}
\end{pmatrix},
\qquad
\mathbf{M}=M
\begin{pmatrix}
2 & 0 \\
0 & 1
\end{pmatrix}.
\end{aligned}
\end{equation}

The dark quark mass parameters are chosen as
\begin{equation}
\omega_i=\frac{y_i\widetilde{y}_i v^2}{M_i}\cos\alpha_i,
\end{equation}
where $Y_{ii}=y_i$ and $\widetilde{Y}_{ii}=\widetilde{y}_i e^{i\alpha_i}$. After EWSB and rephasing the dark quark fields, the physical masses are $m_{\psi'_i}=y_i\widetilde{y}_i v^2/(2M_i)$. For the above textures, the UV and physical dark quark mass matrices are
\begin{equation}
\omega=
\frac{y\widetilde{y}v^2}{M}
\begin{pmatrix}
\dfrac{1}{4} & 0 \\
0 & \dfrac{1}{\sqrt{2}}
\end{pmatrix},
\qquad
m_{\psi'}=
\frac{y\widetilde{y}v^2}{M}
\begin{pmatrix}
\dfrac{1}{4} & 0 \\
0 & \dfrac{1}{2}
\end{pmatrix}.
\end{equation}
The corresponding dark pion mass relation is
\begin{equation}
m_{\hat{\pi}}^2\simeq
3\pi\hat{f}_\pi\frac{y\widetilde{y}v^2}{M}.
\end{equation}

The exact dark $U(1)$ symmetry ensures the stability of the two dark pions carrying nonzero dark flavor charge,
\begin{equation}
\hat{\pi}^{\pm}
=\frac{\hat{\pi}_1\mp i\hat{\pi}_2}{\sqrt{2}}.
\end{equation}
The neutral dark pion $\hat{\pi}^0=\hat{\pi}_3$ is unstable and can decay through both the $Z$ and Higgs portals owing to the $CP$-violating phases in the Yukawa interactions.

Defining the Yukawa coupling ratio as $r\equiv y/\widetilde{y}$, we consider two representative values, $r=1$ and $100$. The effective ALP decay constant and dark pion--Higgs mixing angle are given by~\cite{Cheng:2021kjg}
\begin{align}
f_a^{(0)}
&\simeq
-4.1\frac{M^2}{y\widetilde{y}\hat{f}_\pi}
\left(r+1.3r^{-1}\right)^{-1},\\
\sin\theta^{(0)}
&\simeq
5.7\pi\hat{f}_\pi^2
\frac{y\widetilde{y}v}
{M(m_h^2-m_{\hat{\pi}}^2)}.
\end{align}

The relative contributions of the two portals depend on $r$, $M$, and the dark pion properties. For hierarchical Yukawa couplings ($r\gg1$ or $r\ll1$), the $Z$ portal generally dominates, whereas for $r\sim1$, the Higgs-mediated contribution can dominate at sufficiently large dark pion masses. Neglecting interference as discussed above, we sum the $Z$- and Higgs-mediated partial widths to obtain the total decay width of $\hat{\pi}^0$. 
%and hence its proper decay length.

\item \textbf{Scenario 3: Exact $CP$.}

In this scenario, the dark sector preserves $CP$ symmetry, and the Yukawa and mass matrices are real. Following Ref.~\cite{Cheng:2021kjg}, we adopt
\begin{equation}
\begin{aligned}
Y&=y
\begin{pmatrix}
\sqrt{2} & \dfrac{1}{\sqrt{2}} \\
\dfrac{1}{3} & 1
\end{pmatrix},
\qquad
\widetilde{Y}=\widetilde{y}
\begin{pmatrix}
\dfrac{4}{3} & \dfrac{1}{5} \\
1 & 1
\end{pmatrix},
\qquad
\mathbf{M}=M
\begin{pmatrix}
\dfrac{3}{2} & 0 \\
0 & 1
\end{pmatrix},
\qquad
\omega=\kappa\frac{y\widetilde{y}v^2}{M}
\begin{pmatrix}
1 & 0 \\
0 & 2
\end{pmatrix},
\end{aligned}
\end{equation}
where $\kappa$ controls the relative contributions of the bare and electroweak-induced dark quark masses. We fix $\kappa=1$ throughout our analysis. Diagonalizing the dark quark mass matrix gives
\begin{equation}
\operatorname{Tr}(m_{\psi'})
\simeq1.7\frac{y\widetilde{y}v^2}{M},
\qquad
m_{\hat{\pi}}^2\simeq
6.8\pi\hat{f}_\pi\frac{y\widetilde{y}v^2}{M}.
\end{equation}

As a consequence of $CP$ conservation, the two $CP$-odd dark pions $\hat{\pi}_1$ and $\hat{\pi}_3$ decay through the $Z$ portal, whereas the $CP$-even dark pion $\hat{\pi}_2$ decays through the Higgs portal. All three dark pions are unstable for the benchmark parameters considered here.

The effective ALP decay constants of the two $CP$-odd dark pions and the Higgs mixing angle of the $CP$-even dark pion are given by~\cite{Cheng:2021kjg}
\begin{align}
f_a^{(1)}
&\simeq
2.6\frac{M^2}{y\widetilde{y}\hat{f}_\pi}
\left(r-0.32r^{-1}\right)^{-1},\\
f_a^{(3)}
&\simeq
10\frac{M^2}{y\widetilde{y}\hat{f}_\pi}
\left(r-6r^{-1}\right)^{-1},\\
\sin\theta^{(2)}
&\simeq
-7.6\pi\hat{f}_\pi^2
\frac{y\widetilde{y}v}
{M(m_h^2-m_{\hat{\pi}}^2)}.
\end{align}

Using the dark pion mass relation to eliminate $y\widetilde{y}/M$, we obtain
\begin{equation}
\sin\theta^{(2)}
\simeq
-\frac{7.6}{6.8}
\frac{\hat{f}_\pi m_{\hat{\pi}}^2}
{v(m_h^2-m_{\hat{\pi}}^2)}.
\end{equation}
Thus, for fixed $m_{\hat{\pi}}$, $\hat{f}_\pi$, and $\kappa$, the Higgs mixing angle and the proper decay length of $\hat{\pi}_2$ are independent of $M$ at leading order. The different dependence of the $Z$- and Higgs-mediated decay widths on $M$ leads to distinct lifetime hierarchies among the three dark pions.

For the phenomenological analysis of $Z$-initiated dark showers, we scan the overall dark pion lifetime scale while keeping the relative lifetime ratios fixed. We consider $r=1$ and $100$ and adopt representative lifetime hierarchies extracted from Fig.~5 of Ref.~\cite{Cheng:2021kjg}, corresponding to the reference parameters $y\widetilde{y}/M=0.01~\mathrm{TeV}^{-1}$, $\kappa=1$, and $M=1.1~\mathrm{TeV}$. For $m_{\hat{\pi}}=1.5~\mathrm{GeV}$, the benchmark lifetime ratios $c\tau_{\hat{\pi}_1}:c\tau_{\hat{\pi}_2}:c\tau_{\hat{\pi}_3}$ are approximately $3:11:1$ and $1:75915:16$ for $r=1$ and $r=100$, respectively. For $m_{\hat{\pi}}=4~\mathrm{GeV}$, the corresponding ratios are approximately $11:1:3$ and $1:1897:15$, respectively. These reference parameters are used solely to determine the lifetime ratios for the phenomenological scan. We vary the overall lifetime scale independently, without requiring each scan point to correspond to a specific set of UV parameters. The UV parameters are determined separately using the benchmark assumptions introduced below.

\end{itemize}

For all three scenarios, we define the average dark quark mass after EWSB as
\begin{equation}
m_q\equiv\frac{m_{\psi'_1}+m_{\psi'_2}}{2}
=\frac{1}{2}\operatorname{Tr}(m_{\psi'}).
\end{equation}
To reduce the number of independent parameters, we adopt the benchmark assumption $\hat{f}_\pi=m_q$. Combining the GMOR relation with the NDA estimate $\hat{B}_0\simeq4\pi\hat{f}_\pi$ yields
\begin{equation}
m_{\hat{\pi}}^2\simeq8\pi\hat{f}_\pi m_q
=8\pi m_q^2,
\qquad
\hat{f}_\pi=m_q\simeq\frac{m_{\hat{\pi}}}{\sqrt{8\pi}}.
\end{equation}
Following Ref.~\cite{Born:2023vll}, we further adopt the estimate
\begin{equation}
\Lambda_d\simeq4\pi\hat{f}_\pi
\simeq\sqrt{2\pi}\,m_{\hat{\pi}}.
\end{equation}

For a given dark pion mass, the three scenarios therefore share the same average dark quark mass, dark pion decay constant, and dark confinement scale. These relations also fix $\omega_1$ in Scenario~1 and the combination $y\widetilde{y}/M$ in Scenarios~2 and~3 through their respective dark pion mass relations, providing the basis for the subsequent analysis of the UV parameter space and experimental constraints. 

\section{Search strategies for $Z$ portal dark showers at the LHC}
\label{sec:Zportal}

For exotic $Z$ boson decays, we use \texttt{MadGraph5\_aMC@NLO} (v3.4.2)~\cite{Alwall:2014hca} for hard-process event generation and \texttt{PYTHIA~8.312}~\cite{Bierlich:2022pfr} for (dark) parton showering, hadronization, dark pion decays, and underlying-event effects. We employ the Hidden Valley module~\cite{Carloni:2010tw,Carloni:2011kk} in \texttt{PYTHIA} with $N_d=3$, $N_f=2$, and separate flavor treatment~\cite{Albouy:2022cin}. Following Sec.~\ref{sec:model}, we assign the two dark quark flavors their respective physical masses obtained by diagonalizing the dark quark mass matrix after EWSB. In Scenario~1, we assume degenerate dark quark masses, $m_{\psi'_1}=m_{\psi'_2}=m_q$. For all three scenarios, we set $\Lambda_{\mathrm{HV}}=\Lambda_d\simeq4\pi\hat{f}_{\pi}$, with one-loop running of the dark gauge coupling and a shower cutoff of $p_{T,\min}^{\mathrm{FSR}}\simeq1.1\Lambda_{\mathrm{HV}}$. To focus on dark pion phenomenology, we adopt a simplified hadronization model that excludes dark vector mesons and the flavor-singlet pseudoscalar by setting \texttt{HiddenValley:probVector} and \texttt{HiddenValley:probKeepEta1} to zero, as in Ref.~\cite{Cazzaniga:2025piw}.

For Scenarios~1 and~3, we modify the \texttt{PYTHIA} source code to reassign particle identifiers and independently specify the lifetimes of the three dark pion species. The hadronization labels $4900211$, $4900111$, and $-4900211$ are mapped to $\hat{\pi}_1$, $\hat{\pi}_2$, and $\hat{\pi}_3$, respectively. In Scenario~2, only the neutral dark pion $\hat{\pi}_3$, labeled $4900111$, is unstable. In all three scenarios, the relative production fractions of the three dark pion species are determined by \texttt{PYTHIA} hadronization and are approximately $1:1:1$. We generate $Z$-initiated dark shower events in all three benchmark scenarios with %$m_Z=91~\mathrm{GeV}$ and 
up to two additional partons at the matrix-element level. The matching and merging parameters \texttt{xqcut} and \texttt{JetMatching:qCut} are set to $30~\mathrm{GeV}$ and $67.5~\mathrm{GeV}$, respectively. 

We study $Z$-initiated dark showers at the LHC via SVEJ signatures in the CMS inner tracker, displaced shower signatures in the cathode strip chambers (CSCs) of the CMS muon system, and displaced vertices (DVs) in proposed far detectors. As these signatures probe complementary dark pion lifetime ranges, we scan $c\tau_{\min}$ over $1~\mathrm{mm}$--$1~\mathrm{m}$, $50~\mathrm{mm}$--$100~\mathrm{m}$, and $1~\mathrm{mm}$--$10^7~\mathrm{m}$, respectively. Throughout this section, $c\tau_{\min}$ denotes the shortest proper decay length among unstable dark pions, with the remaining lengths fixed by the lifetime hierarchy of each benchmark. In Scenario~2, $c\tau_{\min}=c\tau_{\hat{\pi}^0}$, and all three analyses use the branching ratios corresponding to $r=1$.

In our analysis, jets are clustered using the anti-$k_T$ algorithm with $R=0.4$ and required to have $p_T^j>20~\mathrm{GeV}$ and $|\eta_j|<2.5$. The CMS EJ search~\cite{CMS:2018bvr} required $H_T>900~\mathrm{GeV}$ at trigger level, where $H_T$ is the scalar sum of the transverse momenta of jets satisfying $p_T^j>30~\mathrm{GeV}$ and $|\eta_j|<2.4$. The CMS displaced shower search~\cite{CMS:2021juv} employed a missing transverse momentum (MET) trigger requiring $p_T^{\mathrm{miss}}>120~\mathrm{GeV}$ and imposed $p_T^{\mathrm{miss}}>200~\mathrm{GeV}$ offline. The low efficiencies of these selections for $Z$-initiated dark showers motivate alternative trigger strategies. In particular, the standard $H_T$ trigger has nearly zero signal efficiency owing to the relatively low $Z$ boson mass and the invisible component of dark showers. We therefore do not consider the EJ analysis at $\sqrt{s}=13~\mathrm{TeV}$.

For the CSC cluster analysis at $\sqrt{s}=13~\mathrm{TeV}$, we consider integrated luminosities of $137$ and $3000~\mathrm{fb}^{-1}$. Following Ref.~\cite{CMS:2021juv}, we require $p_T^{\mathrm{miss}}>200~\mathrm{GeV}$ and at least one jet with $p_T^j>50~\mathrm{GeV}$ and $|\eta_j|<2.4$. At the $\sqrt{s}=14~\mathrm{TeV}$ High-Luminosity LHC (HL-LHC), we consider an integrated luminosity of $3000~\mathrm{fb}^{-1}$ for both the SVEJ and CSC cluster analyses. Following Refs.~\cite{Linthorne:2021oiz,Chen:2025btv}, we combine the single-jet, dijet, and MET triggers listed in Table~\ref{tab:trigger} using a logical OR, without imposing an additional $50~\mathrm{GeV}$ jet requirement. Motivated by the projected CMS Phase-2 High-Level Trigger (HLT) performance~\cite{FernandezPerezTomei:2022saj}, we adopt an idealized MET trigger requiring only $p_T^{\mathrm{miss}}>140~\mathrm{GeV}$. We further veto events containing an isolated electron (muon) with $p_T>35~(25)~\mathrm{GeV}$ and $|\eta|<2.5~(2.4)$ at $\sqrt{s}=13$ and~$14~\mathrm{TeV}$. 

\begin{table}[h!]
\centering
\renewcommand{\arraystretch}{1.2}
\begin{tabular}{|w{c}{4cm}|w{c}{8cm}|}
\hline
\textbf{Trigger} & \textbf{Condition} \\ \hline
Single jet & $p_T^j>180~\mathrm{GeV}$, $|\eta_j|<2.4$ \\ \hline
\multirow{2}{*}{Dijet} & $|\eta_{j_{1,2}}|<2.4$, $\Delta\eta_{jj}=|\eta_{j_1}-\eta_{j_2}|<1.6$ \\ \cline{2-2}
& $p_T^{j_1}>70~\mathrm{GeV}$, $p_T^{j_2}>40~\mathrm{GeV}$ \\ \hline
MET & $p_T^{\mathrm{miss}}>140~\mathrm{GeV}$ \\ \hline
Photon & Isolated photon with $p_T^\gamma>140~\mathrm{GeV}$ \\ \hline
\end{tabular}
\caption{\label{tab:trigger}
Idealized trigger requirements for $Z$-initiated dark showers at the $14~\mathrm{TeV}$ HL-LHC. The single-jet, dijet, and MET triggers are combined using a logical OR for both the SVEJ and CSC cluster analyses. The photon trigger is included for comparison.}
\end{table}

We also consider an isolated-photon trigger for $Z\gamma$ production~\cite{Linthorne:2021oiz} as shown in Table~\ref{tab:trigger}. Despite a trigger efficiency comparable to that of the MET trigger, the $Z\gamma$ channel yields weaker sensitivity owing to its nearly three orders of magnitude smaller production cross section in our simulation. We therefore use only the merged $Z+\mathrm{jets}$ sample for the final sensitivity projections.

\begin{figure}[ht]
\centering
\includegraphics[width=0.75\textwidth]{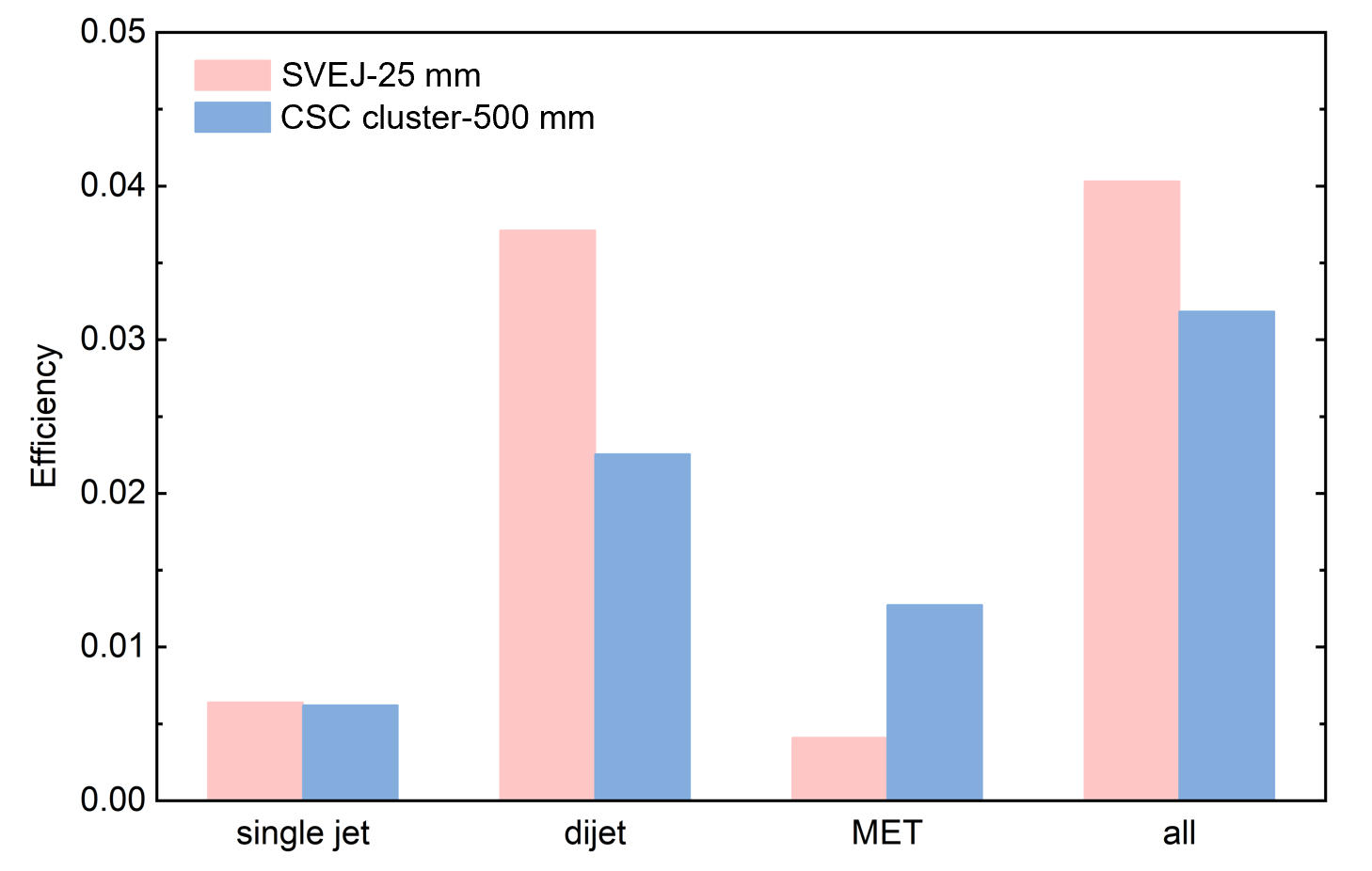}
\caption{Individual and combined trigger efficiencies for Scenario~2 with $m_{\hat{\pi}}=1.5~\mathrm{GeV}$ and $r=1$ at the $14~\mathrm{TeV}$ HL-LHC, evaluated before the offline lepton veto. The red and blue bars correspond to $c\tau_{\min}=25$ and $500~\mathrm{mm}$, respectively. The combined trigger is the logical OR of the single-jet, dijet, and MET triggers.}
\label{fig_trig_eff}
\end{figure}

Figure~\ref{fig_trig_eff} illustrates the trigger efficiencies for Scenario~2, where only $\hat{\pi}^0$ is unstable. The two benchmark proper decay lengths, $c\tau_{\min}=25$ and $500~\mathrm{mm}$, represent the characteristic sensitivity regions of the SVEJ and CSC cluster searches, respectively. At the larger $c\tau_{\min}$ benchmark, fewer dark pions decay within the tracker and calorimeters, reducing the jet trigger efficiencies. Meanwhile, the increased invisible component of the dark shower can enhance the reconstructed MET, leading to a higher MET trigger efficiency.

In the following subsections, we evaluate the sensitivities of the SVEJ and CSC cluster searches for the three benchmark scenarios. We also investigate the complementary sensitivities of proposed far detectors at $\sqrt{s}=14~\mathrm{TeV}$ based on the dark pion decay probabilities within their respective fiducial volumes. 

\subsection{Semi-visible emerging jet signatures in the tracker system}
\label{sec:EJ_analysis}

In events where some dark pions decay within the inner tracker while others remain very long-lived or stable, the resulting DVs, multiple displaced charged tracks, and MET give rise to SVEJ signatures. The dominant SM background arises from QCD multijet production, 
%($pp\to jj$), 
in which the weak decays of heavy-flavor hadrons can mimic SVEJ signatures. We generate inclusive QCD samples at $\sqrt{s}=14~\mathrm{TeV}$ using the \texttt{HardQCD:all} processes in \texttt{PYTHIA~8.312}, with a minimum hard-scattering transverse momentum of $\hat{p}_{T,\min}=25~\mathrm{GeV}$. The proper decay lengths of the primary $B$ mesons are set to values close to the PDG world averages~\cite{ParticleDataGroup:2024cfk}\footnote{The corresponding \texttt{PYTHIA~8} settings are \texttt{511:tau0 = 0.4557}, \texttt{521:tau0 = 0.4914}, \texttt{531:tau0 = 0.4545}, and \texttt{541:tau0 = 0.1530}, in units of $\mathrm{mm}/c$.}. Parton showering, hadronization, and underlying-event effects are included.

%Following the analysis strategy of Ref.~\cite{Chen:2025btv}, we adapt the SVEJ selection criteria to the $Z$-portal process and adopt the $\mathit{It}_5$ tracking efficiency parametrization~{\color{red}\cite{CMS:2014pgm}}. To improve signal acceptance, we require at least one tagged EJ. We retain the EJ tagging criteria associated with the seven selection sets in Table~1 of Ref.~\cite{Carrasco:2023loy}, replacing their original event-level selections with Cuts 1--5 in Table~\ref{tab:selection_ppzjj}.

Following the analysis strategy of Ref.~\cite{Chen:2025btv}, we adapt the SVEJ selection criteria to the $Z$-portal process and adopt the $\mathit{It}_5$ tracking efficiency parametrization~\cite{CMS:2014pgm}. To tag EJ candidates, we employ four track-based observables sensitive to DVs~\cite{Carrasco:2023loy,Chen:2025btv}. To mitigate pileup effects, we use the longitudinal separation $\mathrm{PU}_{dz}=|z_{\mathrm{trk}}-z_{\mathrm{PV}}|$, where $z_{\mathrm{trk}}$ is the longitudinal coordinate of the track at its point of closest approach to the primary vertex (PV), and $z_{\mathrm{PV}}$ is the longitudinal coordinate of the PV. The three-dimensional impact parameter significance $D_N$ and the transverse momentum fraction carried by prompt tracks $\alpha_{3\mathrm{D}}$ are defined, respectively, as
\begin{equation}
    D_N =
    \sqrt{
    \left(\frac{z_{\mathrm{trk}}-z_{\mathrm{PV}}}{0.01~\mathrm{cm}}\right)^2
    + \left(\frac{d_0}{\sigma_{d_0}}\right)^2
    },
    \qquad
    \alpha_{3\mathrm{D}} =
    \frac{\sum_{k\in\mathrm{jet},\,D_{N,k}<D_N^{\max}}p_{T,k}}
    {\sum_{k\in\mathrm{jet}}p_{T,k}},
\end{equation}
where $d_0$ and $\sigma_{d_0}$ denote the transverse impact parameter of the track and its measurement uncertainty, respectively. In addition, $\langle\mathrm{IP}_{2\mathrm{D}}\rangle$ is defined as the median of the absolute transverse impact parameters of the selected tracks associated with the jet.

We adopt the six EJ tagging groups (EMJ-1 to EMJ-6) defined in Table~1 of Ref.~\cite{Carrasco:2023loy}. All six groups require $\alpha_{3\mathrm{D}}<0.25$, while the thresholds for $(\mathrm{PU}_{dz}^{\max}~[\mathrm{cm}],\,D_N^{\max},\,\langle\mathrm{IP}_{2\mathrm{D}}\rangle^{\min}~[\mathrm{cm}])$ are set to $(2.5,4,0.05)$, $(4.0,4,0.10)$, $(4.0,20,0.25)$, $(2.5,4,0.10)$, $(2.5,20,0.05)$, and $(2.5,10,0.05)$ for EMJ-1 through EMJ-6, respectively. To improve signal acceptance, we require at least one tagged EJ per event and replace the original event-level selection criteria with Cuts~1--5 in Table~\ref{tab:selection_ppzjj}. For each proper decay length, we scan the six EJ tagging working points and select the one that yields the strongest expected upper limit on the branching ratio.

\begin{table}[htbp]
\centering
\renewcommand{\arraystretch}{1.2} 
\small 
\begin{tabular}{|w{c}{1.3cm}|w{c}{1.6cm}|w{c}{1.6cm}|w{c}{2.9cm}|w{c}{2.9cm}|w{c}{2.9cm}|w{c}{2.9cm}|}
\hline
\multirow{3}{*}{\textbf{Cut}} &
\multicolumn{6}{c|}{$pp\to Z+\text{jets},\quad Z\to\psi'\bar{\psi}'$} \\
\cline{2-7}
 & \multicolumn{2}{c|}{Scenario 1} & \multicolumn{2}{c|}{Scenario 2} & \multicolumn{2}{c|}{Scenario 3} \\
\cline{2-7}
 & 1.5 GeV & 4 GeV & 1.5 GeV & 4 GeV & 1.5 GeV & 4 GeV \\
\hline
\textbf{1} & \multicolumn{6}{c|}{$N_{\text{jets}} \ge 2$} \\
\hline
\textbf{2} & \multicolumn{6}{c|}{Combined trigger (Table~\ref{tab:trigger}) and isolated-lepton veto} \\
\hline
\textbf{3} & \multicolumn{6}{c|}{$N_{\text{EJ}} \ge 1$} \\
\hline
\textbf{4} & \multicolumn{6}{c|}{$p_T(J_1) > 40$ GeV, \ $|\eta| < 2.4$} \\
\hline
\textbf{5} & 
\multicolumn{2}{c|}{\makecell{$1 \le n_{\text{tracks}} \le 5$, \\ $p_T^{\text{miss}} > 30\text{ GeV}$, \\ $M_T > 40\text{ GeV}$}} &
\makecell{$1 \le n_{\text{tracks}} \le 5$, \\ $p_T^{\text{miss}} > 30\text{ GeV}$, \\ $M_T > 40\text{ GeV}$} &
\makecell[c]{$p_T^{\text{miss}} > 30$ GeV, \\ $M_T > 40$ GeV} &
$1 \le n_{\text{tracks}} \le 5$ & 
\makecell[c]{($y/\tilde{y}=1$): \\ $p_T^{\text{miss}} > 30$ GeV, \\ $M_T > 40$ GeV \\[0.5em] \hline \vspace{-0.8em} \\ ($y/\tilde{y}=100$): \\ $1 \le n_{\text{tracks}} \le 5$, \\ $p_T^{\text{miss}} > 30$ GeV, \\ $M_T > 40$ GeV}  \\
\hline
\end{tabular}
 \caption{Summary of the event selection criteria at $\sqrt{s} = 14~\mathrm{TeV}$ HL-LHC for the SVEJ search. The analysis proceeds sequentially from Cuts~1--5.}
\label{tab:selection_ppzjj}
\end{table} 

\begin{figure}[h]
\centering
\includegraphics[width=0.45\textwidth]{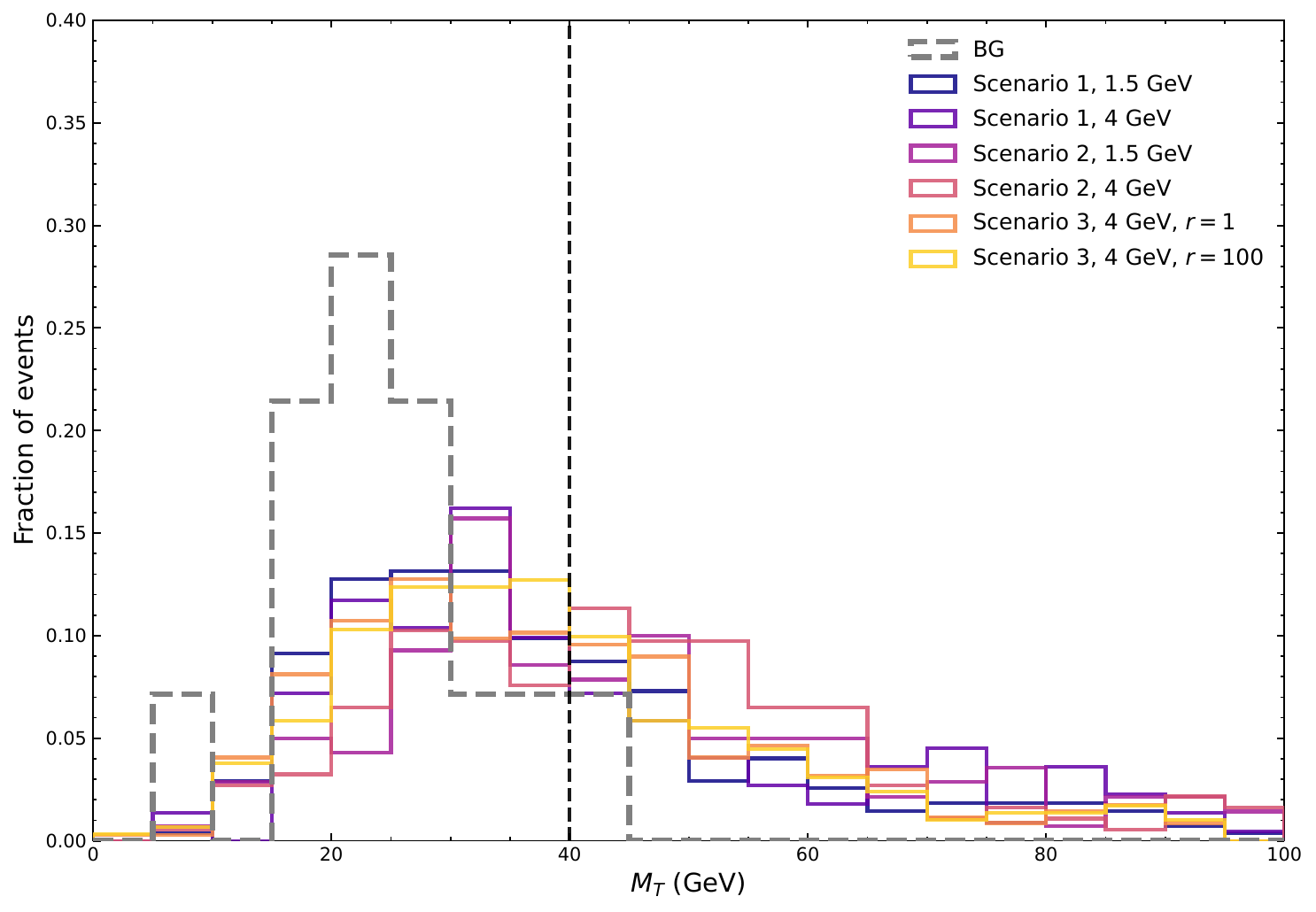}
\includegraphics[width=0.45\textwidth]{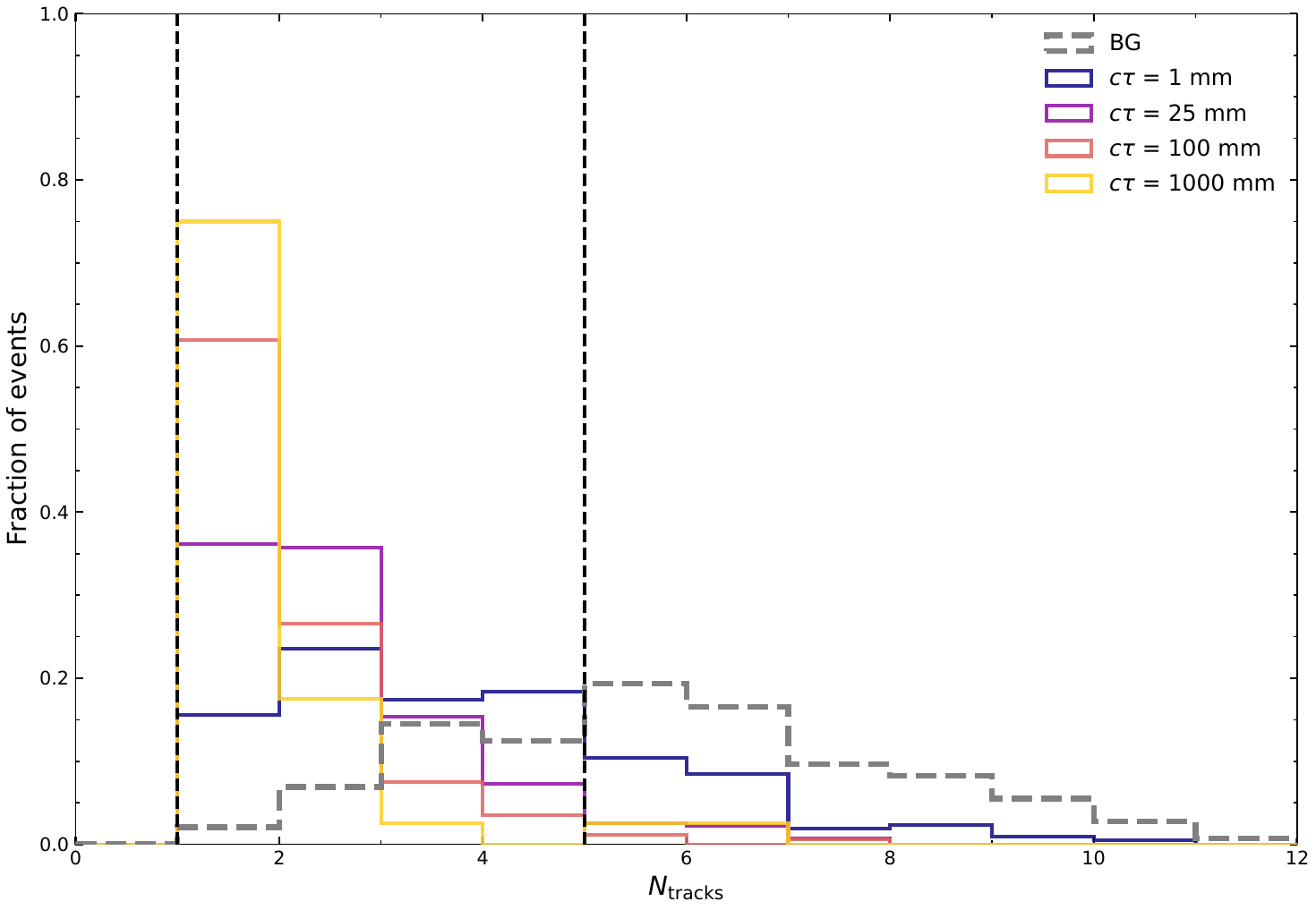}
\caption{Left panel: Normalized $M_T$ distributions for the signal benchmarks and the QCD background at $\sqrt{s}=14~\mathrm{TeV}$. The signal samples are generated with $c\tau_{\min}=25~\mathrm{mm}$. The blue and purple curves correspond to Scenario~1 with $m_{\hat{\pi}}=1.5$ and $4~\mathrm{GeV}$, respectively, and the light purple and pink curves to Scenario~2 with the same mass benchmarks. The orange and yellow curves correspond to Scenario~3 with $m_{\hat{\pi}}=4~\mathrm{GeV}$ and $r=1$ and $100$, respectively. The gray dashed line represents the QCD background. Right panel: Normalized track multiplicity distributions within a jet after Cuts 1--4 for Scenario~1 with $m_{\hat{\pi}}=1.5~\mathrm{GeV}$ and $c\tau_{\min}=1$, $25$, $100$, and $1000~\mathrm{mm}$. The gray dashed line represents the QCD background. The distributions are normalized after requiring at least one reconstructed track.}
\label{fig:ntracks&mt}
\end{figure}

The transverse mass $M_T$ is constructed from the leading tagged SVEJ $J_1$ and the missing transverse momentum, assuming a vanishing invisible test mass,
\begin{equation}
M_T(J_1,p_T^{\mathrm{miss}})=\sqrt{m_{J_1}^2+2\left(\sqrt{m_{J_1}^2+p_{T,J_1}^2}\,p_T^{\mathrm{miss}}-\vec{p}_{T,J_1}\cdot\vec{p}_T^{\,\mathrm{miss}}\right)}.
\label{eq:MT_def}
\end{equation} 
Figure~\ref{fig:ntracks&mt} presents the normalized $M_T$ distributions at $c\tau_{\min}=25~\mathrm{mm}$. The signal distributions extend to higher $M_T$ values than the QCD background, motivating the requirement $M_T>40~\mathrm{GeV}$. For Scenario~3 with $m_{\hat{\pi}}=4~\mathrm{GeV}$, the distributions for $r=1$ and $100$ are nearly identical despite their substantially different lifetime hierarchies. For Scenario~3 with $m_{\hat{\pi}}=1.5~\mathrm{GeV}$, neither $M_T$ nor $p_T^{\mathrm{miss}}$ provides sufficient signal-background discrimination. We therefore omit both requirements for this benchmark, as summarized in Table~\ref{tab:selection_ppzjj}.

The number of reconstructed tracks within a jet after Cuts~1--4, denoted by $n_{\mathrm{tracks}}$, provides an additional discriminant against the QCD background, which generally exhibits a higher track multiplicity. As illustrated in Fig.~\ref{fig:ntracks&mt} for Scenario~1 with $m_{\hat{\pi}}=1.5~\mathrm{GeV}$, the signal distributions shift towards lower track multiplicities as $c\tau_{\min}$ increases. This behavior reflects the finite geometrical acceptance of the inner tracker, since longer-lived dark pions are more likely to decay outside the active tracking volume. Although pileup effects are not explicitly simulated in this study, their impact can be mitigated by the $\mathrm{PU}_{dz}$ requirement employed in the SVEJ tagging procedure, together with the pileup suppression techniques discussed in Refs.~\cite{Schwaller:2015gea,Linthorne:2021oiz,ATLAS:2025bsz}. 

The track multiplicity distributions also depend on the dark pion masses, decay channels, and lifetime hierarchies. For Scenario~2 with $m_{\hat{\pi}}=4~\mathrm{GeV}$ and Scenario~3 with $m_{\hat{\pi}}=4~\mathrm{GeV}$ and $r=1$, the signal distributions overlap substantially with the QCD background, particularly at short lifetimes. We therefore impose $1\leq n_{\mathrm{tracks}}\leq5$ only on the remaining benchmarks, for which this requirement effectively suppresses the background while retaining a sizable fraction of the signal. 

For each SVEJ tagging configuration, the expected signal and background yields are given by
\begin{equation}
N_s^i(c\tau_{\min})=\mathcal{L}\times\sigma_{\mathrm{proc}}^{\mathrm{SM}}\times\mathrm{BR}_{\mathrm{exo}}\times A_i(c\tau_{\min}),
\qquad
N_b^i=\mathcal{L}\times\sigma_{\mathrm{bg}}^{\mathrm{LO}}\times A_{i,\mathrm{bg}},
\label{eq:Ns_sum}
\end{equation}
where $i=1,\ldots,7$, $\mathcal{L}$ is the integrated luminosity, and $\mathrm{BR}_{\mathrm{exo}}\equiv\mathrm{BR}(Z\to\psi'\bar{\psi}')$. Here, $\sigma_{\mathrm{proc}}^{\mathrm{SM}}$ denotes the SM $Z$ boson production cross section for the merged $Z+\mathrm{jets}$ sample, and $\sigma_{\mathrm{bg}}^{\mathrm{LO}}$ is the QCD background cross section obtained from \texttt{PYTHIA~8}. The corresponding signal and background acceptances are denoted by $A_i(c\tau_{\min})$ and $A_{i,\mathrm{bg}}$, respectively. For each benchmark and SVEJ tagging configuration, we determine $A_{i,\mathrm{bg}}$ by applying the same selection criteria as for the signal to the simulated QCD sample. The resulting background yields are treated as fixed inputs in the significance calculation, neglecting uncertainties in the background estimates. 
%Following the prescription adopted for the EJ sensitivity projections in Ref.~\cite{Chen:2025btv}, 
We evaluate the statistical significance for the $i$-th selection configuration as
\begin{equation}
Z_i(c\tau_{\min})=\sqrt{2\left[(N_s^i+N_b^i)\ln\left(1+\frac{N_s^i}{N_b^i}\right)-N_s^i\right]}.
\end{equation}
For each $c\tau_{\min}$, we determine the branching ratio satisfying $Z_i=1.96$ for each selection configuration and adopt the most stringent result as our projected $95\%$ C.L. upper limit.

\begin{figure}[h]
\centering
\includegraphics[width=0.48\textwidth]{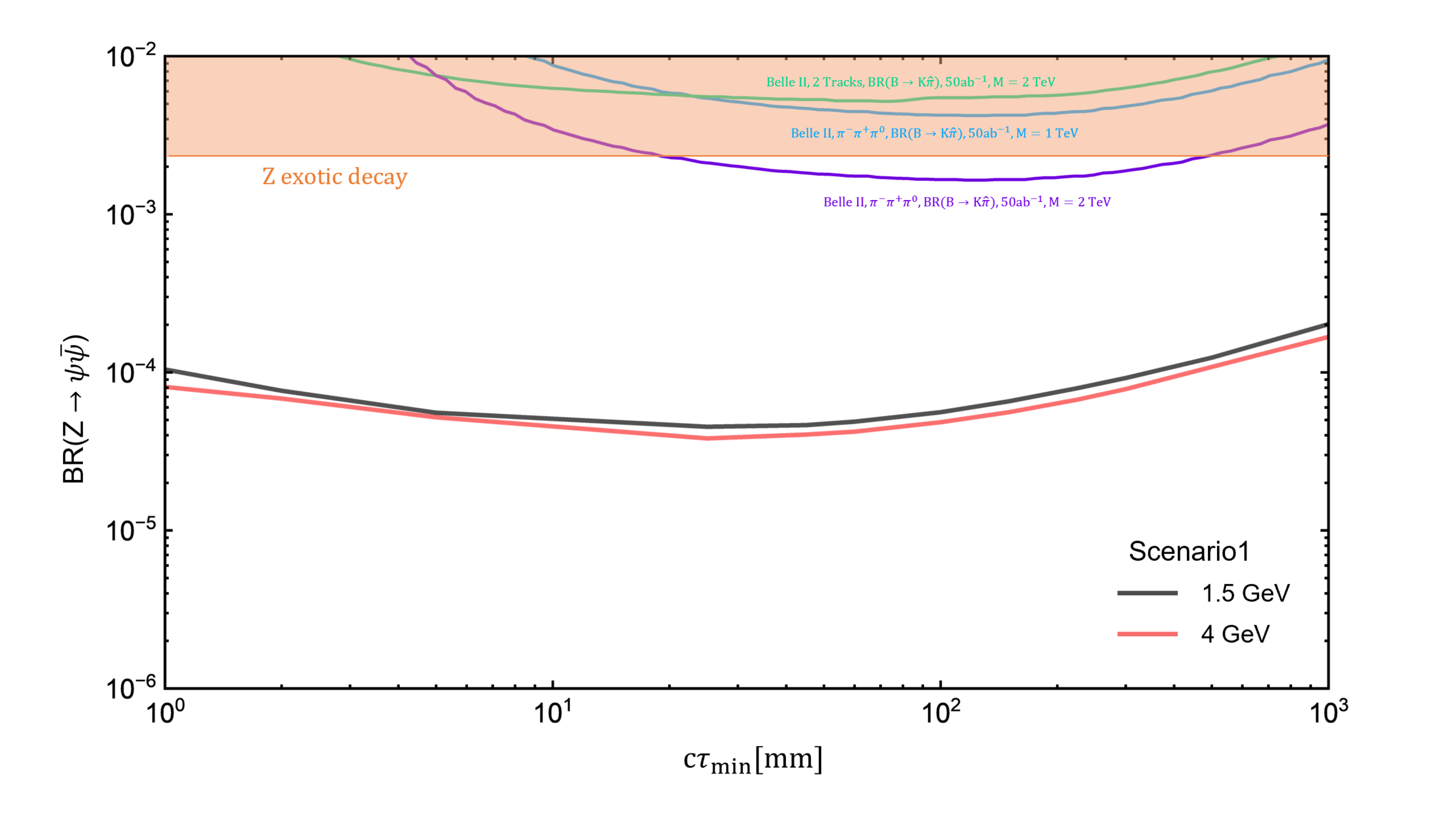}
\includegraphics[width=0.48\textwidth]{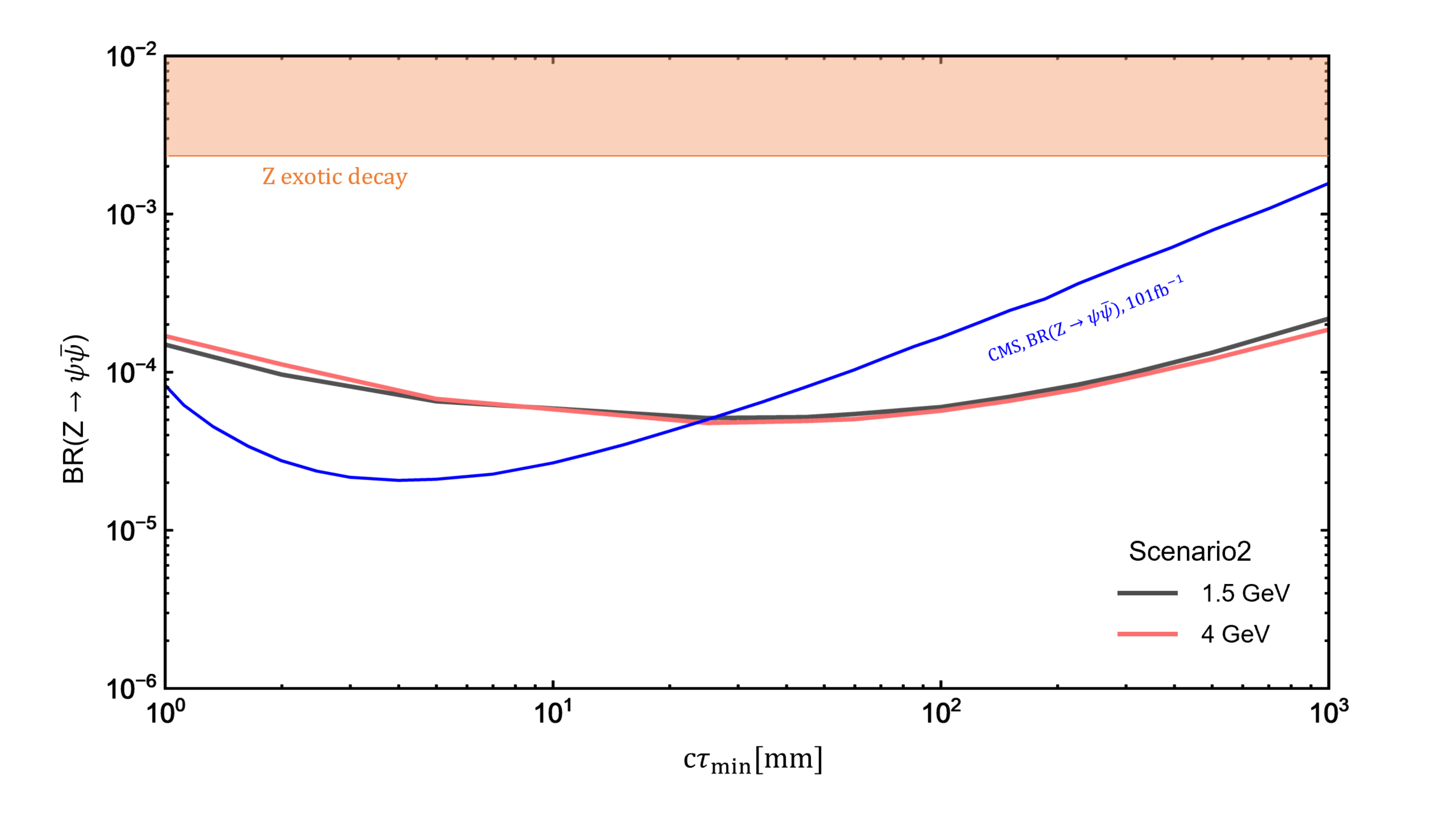}
\includegraphics[width=0.48\textwidth]{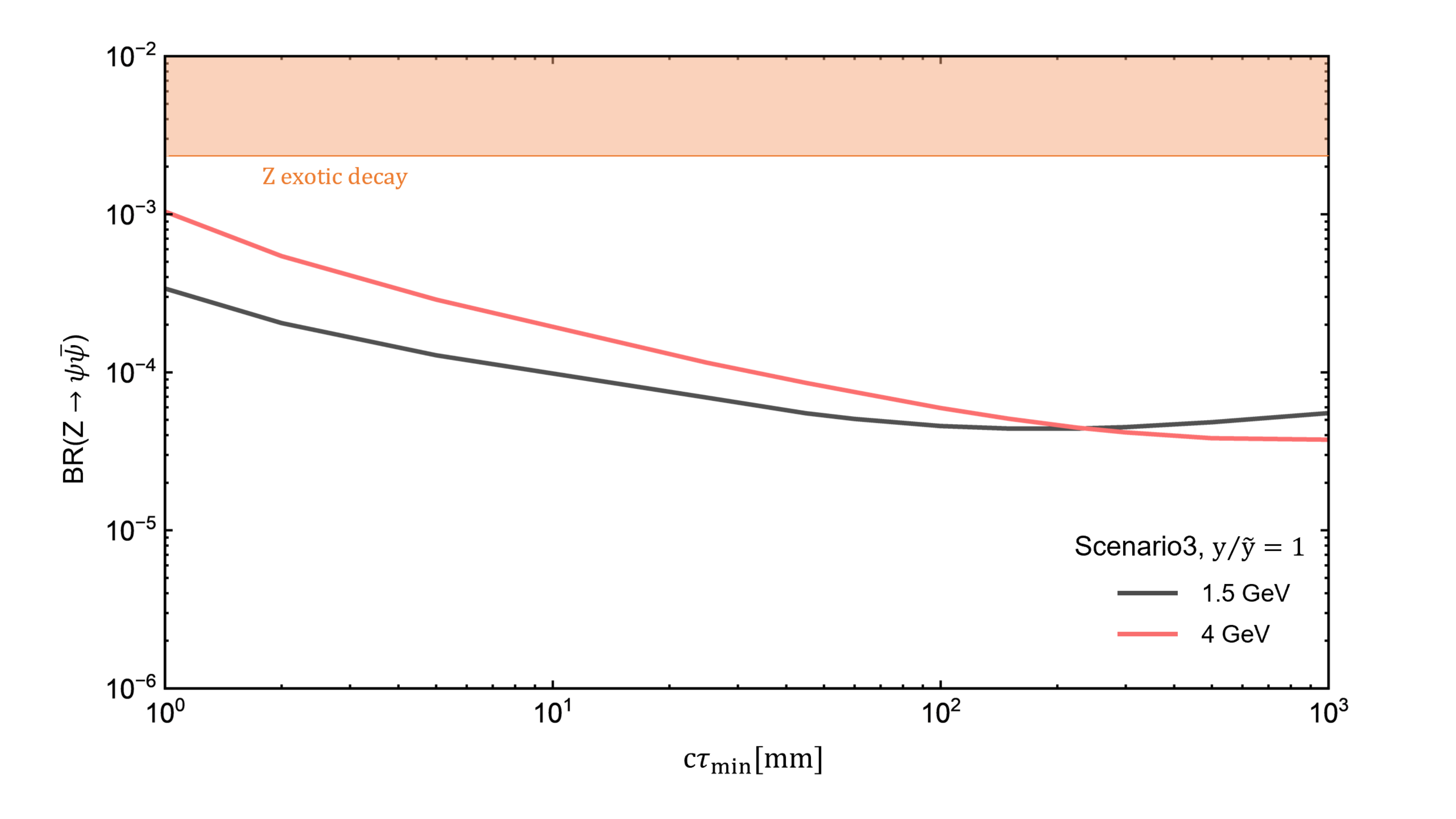}
\includegraphics[width=0.48\textwidth]{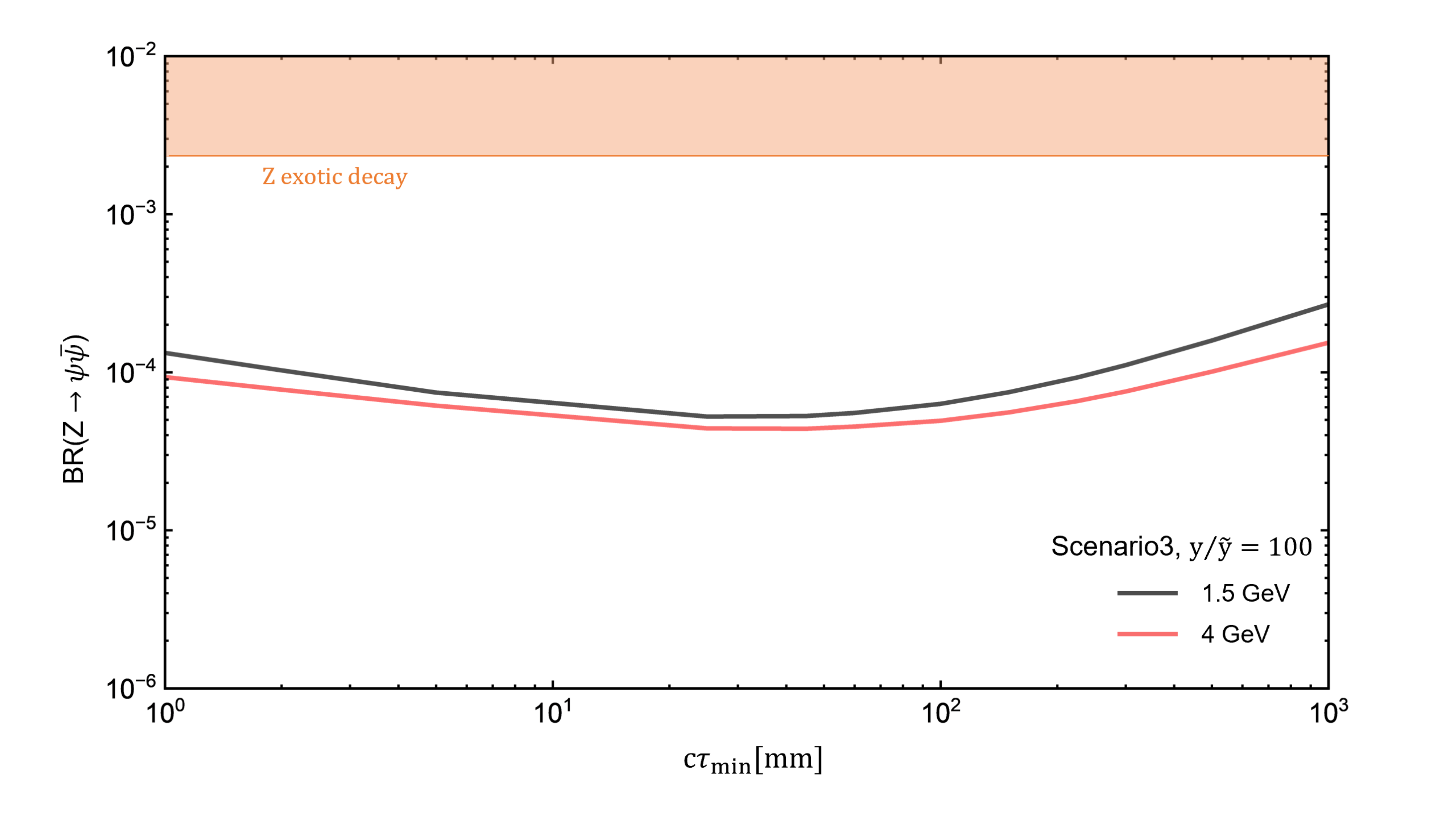}
\caption{Projected $95\%$ C.L. upper limits on $\mathrm{BR}(Z\to\psi'\bar{\psi}')$ from the SVEJ search at the $14~\mathrm{TeV}$ HL-LHC ($\mathcal{L}=3000~\mathrm{fb}^{-1}$) as a function of $c\tau_{\min}$. The panels show Scenario~1 (top-left), Scenario~2 (top-right), and Scenario~3 with $r=1$ (bottom-left) and $100$ (bottom-right). The black and red curves correspond to $m_{\hat{\pi}}=1.5$ and $4~\mathrm{GeV}$, respectively.}
\label{fig:EJ}
\end{figure}

As shown in Fig.~\ref{fig:EJ}, the SVEJ search can probe $\mathrm{BR}(Z\to\psi'\bar{\psi}')$ down to a few times $10^{-5}$. The sensitivity deteriorates at both short and long lifetimes of the dark pion, where dark pions are more likely to decay near the primary interaction point (IP) or outside the active tracking volume, respectively, reducing the probability of reconstructing displaced tracks.

For Scenario~1, both mass benchmarks achieve their best sensitivities around $c\tau_{\min}\simeq25~\mathrm{mm}$. The $m_{\hat{\pi}}=4~\mathrm{GeV}$ benchmark exhibits better sensitivity throughout the considered lifetime range, reaching an optimal branching ratio limit of approximately $3.6\times10^{-5}$. For Scenario~2, the two mass benchmarks yield comparable sensitivities, indicating a relatively weak dependence on the dark pion mass. 

For Scenario~3 with $r=1$, the $m_{\hat{\pi}}=1.5~\mathrm{GeV}$ benchmark yields better sensitivity at short lifetimes. The two sensitivity curves intersect at $c\tau_{\min}\sim200$--$300~\mathrm{mm}$. At larger proper decay lengths, the $4~\mathrm{GeV}$ benchmark becomes more sensitive, reaching projected branching ratio limits of approximately $4\times10^{-5}$ near the upper end of the lifetime scan. This behavior may arise from the different lifetime orderings, decay modes, and selection criteria of the two mass benchmarks. However, for Scenario~3 with $r=100$, both mass benchmarks achieve their best sensitivities around $c\tau_{\min}\simeq25~\mathrm{mm}$, similar to Scenario~1. In both cases, $\hat{\pi}_2$ is substantially longer-lived than $\hat{\pi}_1$, $\hat{\pi}_3$ and is unlikely to decay within the tracker system near the optimal sensitivity region. Therefore, similar relative lifetimes of $\hat{\pi}_1$ and $\hat{\pi}_3$ may account for the comparable sensitivity profiles. 

\subsection{Displaced shower signatures in the CMS muon system}
\label{sec:CSC_analysis}

The CMS endcap muon system, consisting of alternating layers of gaseous tracking chambers and steel absorber plates in the return yoke, effectively acts as a sampling calorimeter. The decay products of long-lived dark pions interacting with the steel absorbers can initiate electromagnetic and hadronic showers, producing localized, high-multiplicity hit clusters known as muon detector showers (MDS)~\cite{CMS:2021juv,Mitridate:2023tbj,CMS:2024bvl}.

We employ the updated \texttt{Delphes} card developed and validated in Ref.~\cite{Chen:2025btv} to simulate displaced showers in the CMS CSC system. The geometric acceptance is defined by $0<R<6955~\mathrm{mm}$, $5000<|z|<11000~\mathrm{mm}$, and $0.9<|\eta|<2.4$~\cite{CMS:2021juv}. The parametrized cluster reconstruction efficiency used in the detector simulation includes the requirement $N_{\mathrm{hits}}\geq130$ from Ref.~\cite{CMS:2024bvl}.

Following the event-level preselection described in Sec.~\ref{sec:Zportal}, we apply the same cluster-level selection criteria at $\sqrt{s}=13$ and~$14~\mathrm{TeV}$. To suppress punch-through jets and muon bremsstrahlung, we reject clusters within $\Delta R<0.4$ of either a particle-flow jet reconstructed using the anti-$k_T$ algorithm with $R=0.4$ and $p_T>10~\mathrm{GeV}$ or a muon with $p_T>20~\mathrm{GeV}$. We further require $|\eta_{\mathrm{cluster}}|\leq2.0$ to suppress residual muon backgrounds. The veto on the innermost muon station is approximated using the cluster position, and a timing window of $-5<\Delta t_{\mathrm{cluster}}<12.5~\mathrm{ns}$ is applied when timing information is available. Finally, we require $\Delta\phi(\vec{p}_T^{\,\mathrm{miss}},\mathrm{cluster})<0.75$, exploiting the angular correlation between the signal cluster and the MET. Events containing at least one CSC cluster satisfying all selection criteria are retained. 

\begin{figure}[h]
\centering
\includegraphics[width=0.48\textwidth]{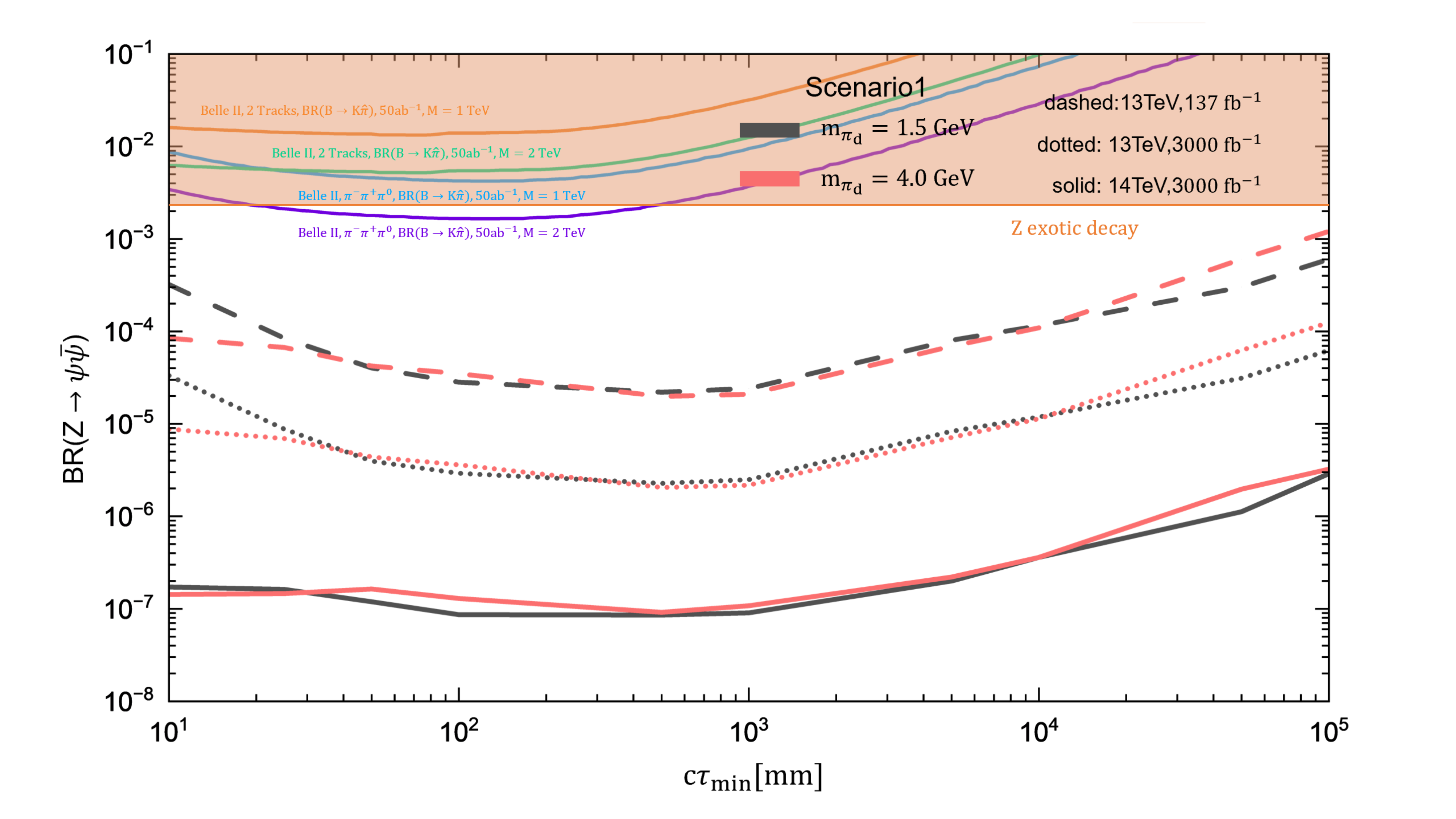}
\includegraphics[width=0.48\textwidth]{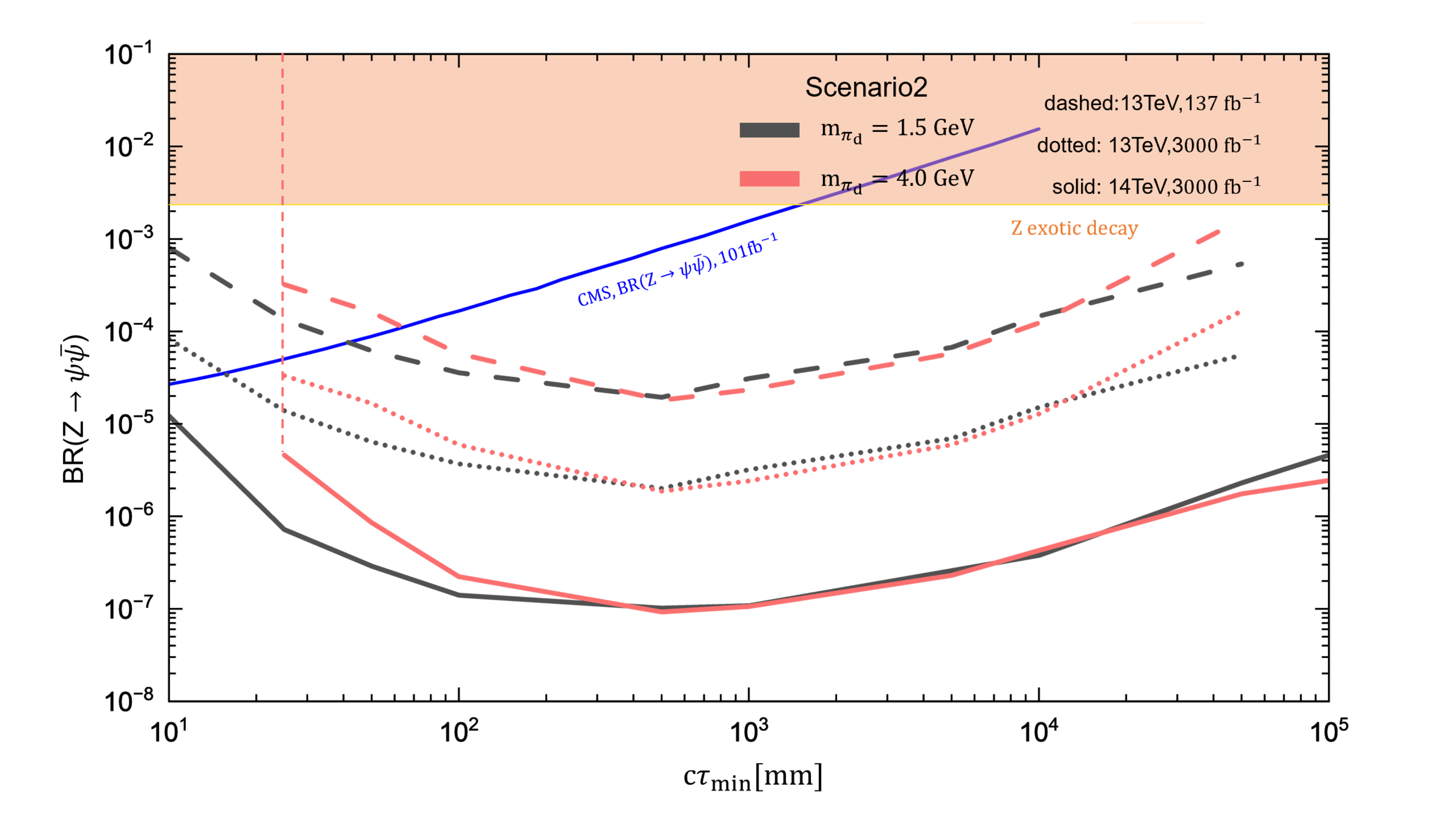}
\includegraphics[width=0.48\textwidth]{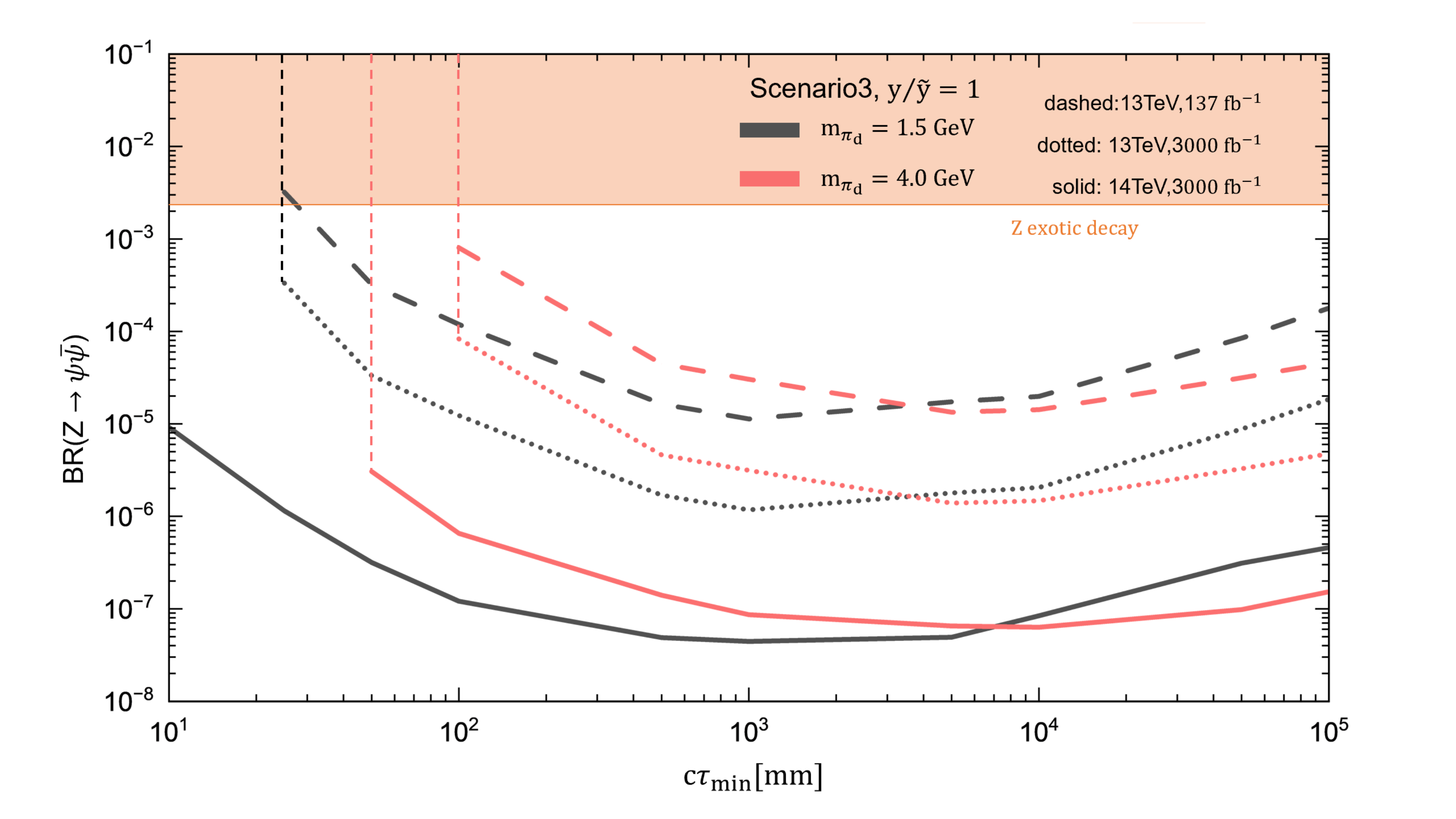}
\includegraphics[width=0.48\textwidth]{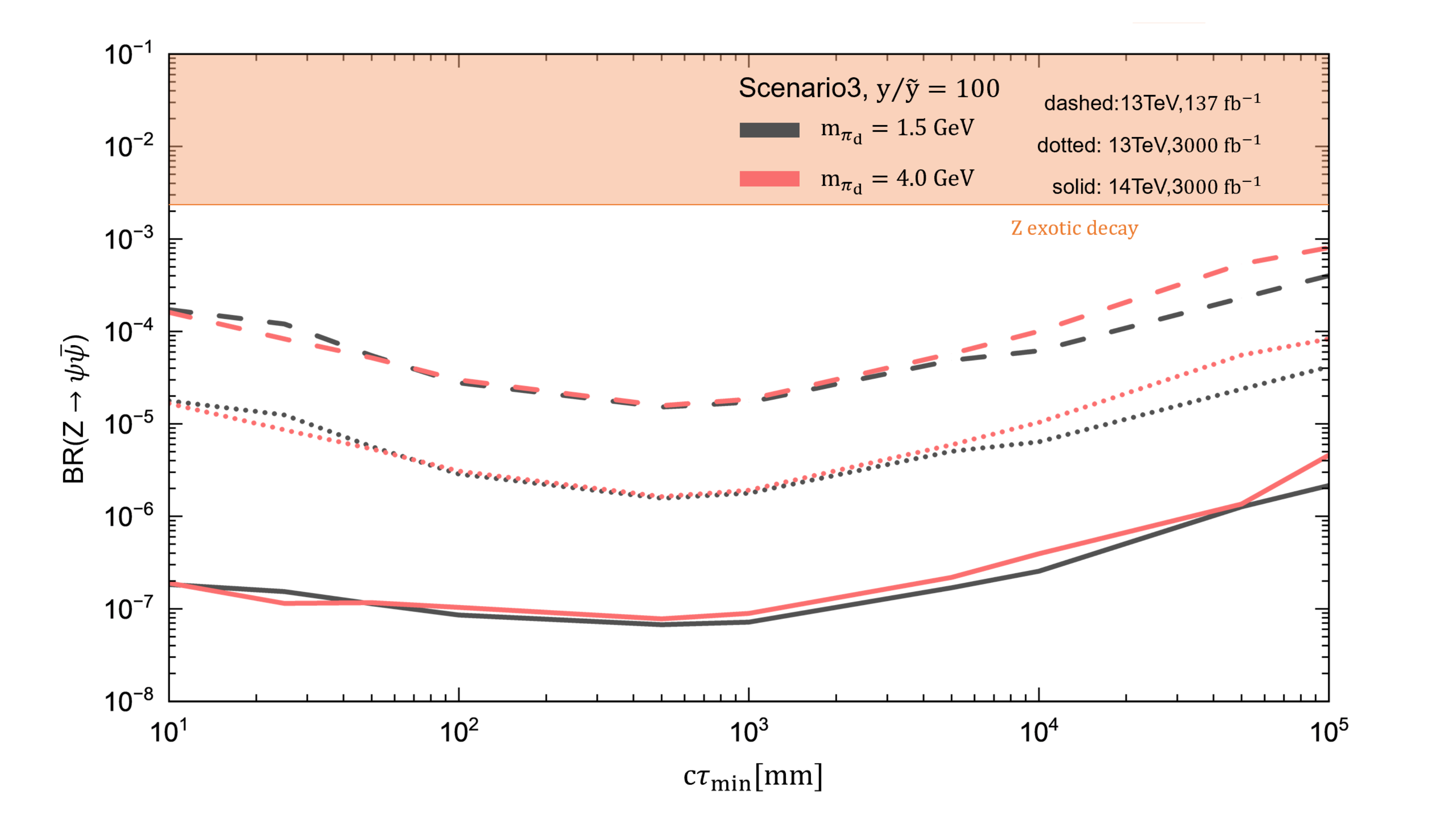}
\caption{Projected $95\%$ C.L. upper limits on $\mathrm{BR}(Z\to\psi'\bar{\psi}')$ from the CSC cluster search as a function of $c\tau_{\min}$. The panels show Scenario~1 (top-left), Scenario~2 (top-right), and Scenario~3 with $r=1$ (bottom-left) and $r=100$ (bottom-right). The black and red curves correspond to $m_{\hat{\pi}}=1.5$ and $4~\mathrm{GeV}$, respectively. The dashed, dotted, and solid curves represent $(\sqrt{s},\mathcal{L})=(13~\mathrm{TeV},137~\mathrm{fb}^{-1})$, $(13~\mathrm{TeV},3000~\mathrm{fb}^{-1})$, and $(14~\mathrm{TeV},3000~\mathrm{fb}^{-1})$, respectively.}
\label{fig:CSC}
\end{figure}

Figure~\ref{fig:CSC} presents the projected $95\%$ C.L. upper limits on the $Z$ boson exotic decay branching ratio\footnote{We generate a total of $10^6$ signal events. For some parameter points with small $c\tau_{\min}$, no signal events survive the CSC selection. The vertical dashed lines indicate where the corresponding curves are truncated due to limited Monte Carlo statistics.}. At $\sqrt{s}=13~\mathrm{TeV}$, we adopt signal event thresholds of $N_s=6$ and $13.6$ for integrated luminosities of $137$ and $3000~\mathrm{fb}^{-1}$, respectively. For the $14~\mathrm{TeV}$ HL-LHC projection, we adopt the optimistic background-free assumption and require $N_s=3$. The corresponding sensitivities reach the $\mathcal{O}(10^{-5})$ and $\mathcal{O}(10^{-6})$ levels at $13~\mathrm{TeV}$ and a few times $10^{-8}$ at $14~\mathrm{TeV}$. 
Compared with the SVEJ search, the CSC cluster search is generally most sensitive to longer-lived dark pions, which must traverse the tracker and calorimeters before decaying inside the muon system. For scenarios with multiple unstable dark pions, the longer-lived species can maintain a non-negligible signal acceptance even at relatively small $c\tau_{\min}$.

At the $14~\mathrm{TeV}$ HL-LHC, both mass benchmarks in Scenario~1 exhibit good sensitivity for $c\tau_{\min}\sim10^2$--$10^3~\mathrm{mm}$, with optimal branching ratio limits below $10^{-7}$. For Scenario~2, both mass benchmarks achieve their best sensitivities around $c\tau_{\min}\simeq500~\mathrm{mm}$, reaching approximately $9\times10^{-8}$. Scenario~3 exhibits a more pronounced dependence on the Yukawa coupling ratio and dark pion mass. For $r=1$, the $1.5$ and $4~\mathrm{GeV}$ benchmarks achieve their optimal sensitivities around $c\tau_{\min}\sim10^3~\mathrm{mm}$ and $5\times10^3$--$10^4~\mathrm{mm}$, with branching ratio limits of approximately $4\times10^{-8}$ and $6\times10^{-8}$, respectively. For $r=100$, both mass benchmarks favor $c\tau_{\min}\simeq500~\mathrm{mm}$, reaching approximately $6\times10^{-8}$ and $8\times10^{-8}$, respectively.

Overall, the CSC search extends the sensitivity to $c\tau_{\min}\sim10^2$--$10^4~\mathrm{mm}$, complementing the SVEJ search, which is generally more sensitive to shorter proper decay lengths. 

\subsection{Displaced vertex signatures in far detectors}
\label{sec:FAR_analysis}

In this subsection, we investigate the sensitivity of four proposed far detectors, AL3X, ANUBIS, CODEX-b, and MATHUSLA, to long-lived dark pions produced in $Z$-initiated dark showers. Their distinct geometries and distances from the IPs provide complementary sensitivity to the dark sector parameter space. The detector configurations adopted in our analysis are based on Table~1 of Ref.~\cite{Archer-Smith:2021ntx} and Fig.~7 of Ref.~\cite{Lu:2024ade}, as summarized below: 
\begin{itemize}

    \item \textbf{AL3X}~\cite{Gligorov:2018vkc,Dercks:2018wum}: A Laboratory for Long-Lived eXotics (AL3X) is a proposed cylindrical detector located in the ALICE/L3 cavern, with its near end situated $5.25~\mathrm{m}$ from the IP2. The detector has a length of $12~\mathrm{m}$ and inner and outer radii of $0.85$ and $5~\mathrm{m}$, respectively.

    \item \textbf{ANUBIS}~\cite{Bauer:2019vqk,Shah:2024fpl,Dreiner:2020qbi}: We adopt the shaft configuration of the AN Underground Belayed In-Shaft search experiment (ANUBIS), which utilizes the PX14 installation shaft with a diameter of $18~\mathrm{m}$ and a length of $56~\mathrm{m}$. The detector is positioned $24~\mathrm{m}$ vertically above the ATLAS IP with a horizontal offset of $5~\mathrm{m}$.

    \item \textbf{CODEX-b}~\cite{CODEX-b:2019jve,Gligorov:2017nwh}: The COmpact Detector for EXotics at LHCb (CODEX-b) is a proposed shielded detector located approximately $25~\mathrm{m}$ from the LHCb IP, with a cubical tracking volume of $10~\mathrm{m}\times10~\mathrm{m}\times10~\mathrm{m}$.

    \item \textbf{MATHUSLA}~\cite{MATHUSLA:2020uve,MATHUSLA:2018bqv}: We adopt the benchmark configuration of the Massive Timing Hodoscope for Ultra-Stable neutraL pArticles (MATHUSLA), featuring a box-shaped decay volume of $100~\mathrm{m}\times100~\mathrm{m}\times25~\mathrm{m}$, situated at a baseline distance of approximately $70~\mathrm{m}$ from the CMS IP. Approximately $20~\mathrm{m}$ of the decay volume is located underground, with the remaining $5~\mathrm{m}$ above ground.

\end{itemize}

We perform our analysis at $\sqrt{s}=14~\mathrm{TeV}$, assuming integrated luminosities of $300~\mathrm{fb}^{-1}$ for AL3X and CODEX-b, and $3000~\mathrm{fb}^{-1}$ for ANUBIS and MATHUSLA. For each unstable dark pion whose trajectory intersects the detector fiducial volume, the probability of decaying inside the detector is given by~\cite{Archer-Smith:2021ntx,Lu:2024ade}
\begin{equation}
P_i=\exp\left(-\frac{L_{\mathrm{in}}^i}{\beta_i\gamma_i c\tau_i}\right)-\exp\left(-\frac{L_{\mathrm{out}}^i}{\beta_i\gamma_i c\tau_i}\right),
\label{eq:far_decay_probability}
\end{equation}
where $L_{\mathrm{in}}^i$ and $L_{\mathrm{out}}^i$ denote the distances traveled by the $i$-th dark pion from the IP to the entry and exit points of the detector fiducial volume, respectively. Here, $\beta_i\gamma_i$ is the Lorentz boost factor and $c\tau_i$ is the proper decay length of the corresponding dark pion. For dark pions whose trajectories do not intersect the fiducial volume, we set $P_i=0$. 

For simplicity, we assume that each unstable dark pion decaying within the fiducial volume produces a detectable DV, neglecting the dependence of the reconstruction efficiency on the decay products and their kinematics. Assuming independent dark pion decays, the probabilities of observing at least one and two DVs in a given event are respectively given by
\begin{align}
P_{\geq1}&=1-\prod_i(1-P_i),\\
P_{\geq2}&=1-\prod_i(1-P_i)-\sum_i P_i\prod_{j\neq i}(1-P_j),
\label{eq:far_DV_probability}
\end{align}
where the products and sums run over all unstable dark pions in the event. The corresponding signal acceptances are obtained by averaging these probabilities over the simulated signal events. The expected signal yields are then given by
\begin{equation}
N_S^{\geq k\mathrm{DV}}=\mathcal{L}\,\times\sigma_{\mathrm{proc}}^{\mathrm{SM}}\times\mathrm{BR}_{\mathrm{exo}}\,\langle P_{\geq k}\rangle,\qquad k=1,2. 
\label{eq:far_signal_yield}
\end{equation}
%where $\mathcal{L}$ is the integrated luminosity and $\sigma_Z$ denotes the SM $Z$ boson production cross section. 
Under the background-free assumption, we require $N_S^{95}=3$ to determine the projected $95\%$ C.L. upper limits for both DV selections.

\begin{figure}[h]
\centering
\includegraphics[width=0.48\textwidth]{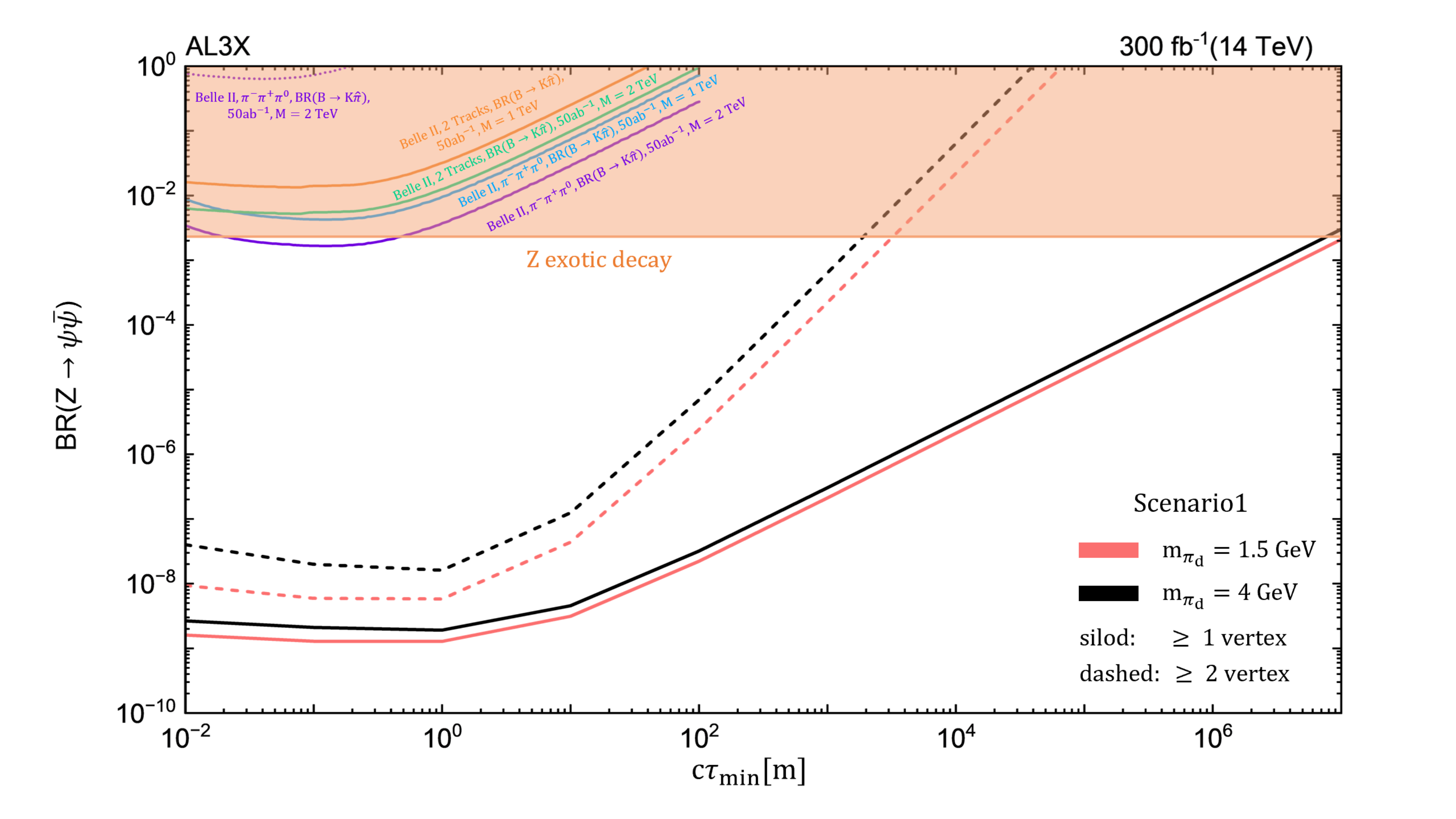}
\includegraphics[width=0.48\textwidth]{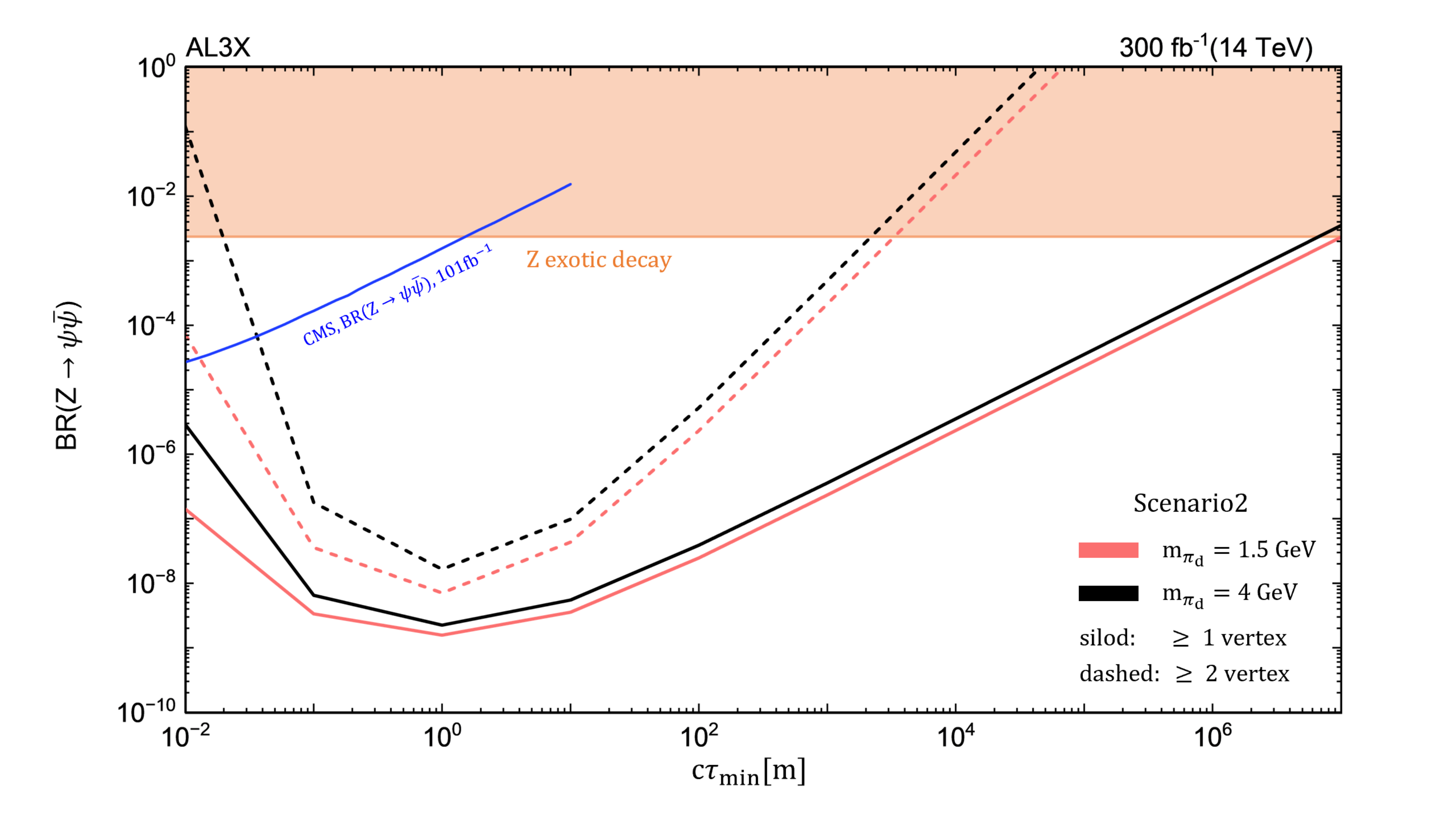}
\includegraphics[width=0.48\textwidth]{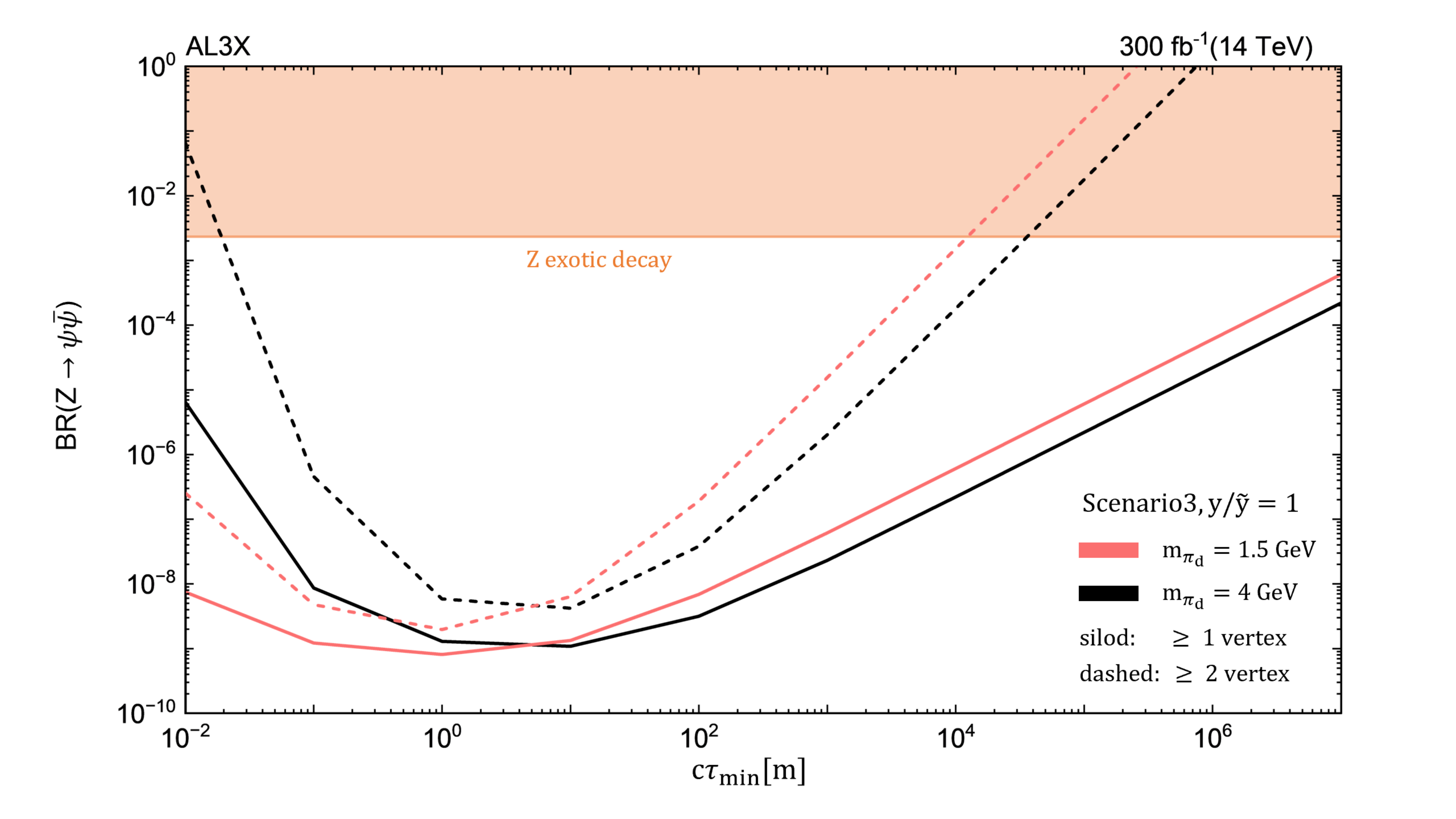}
\includegraphics[width=0.48\textwidth]{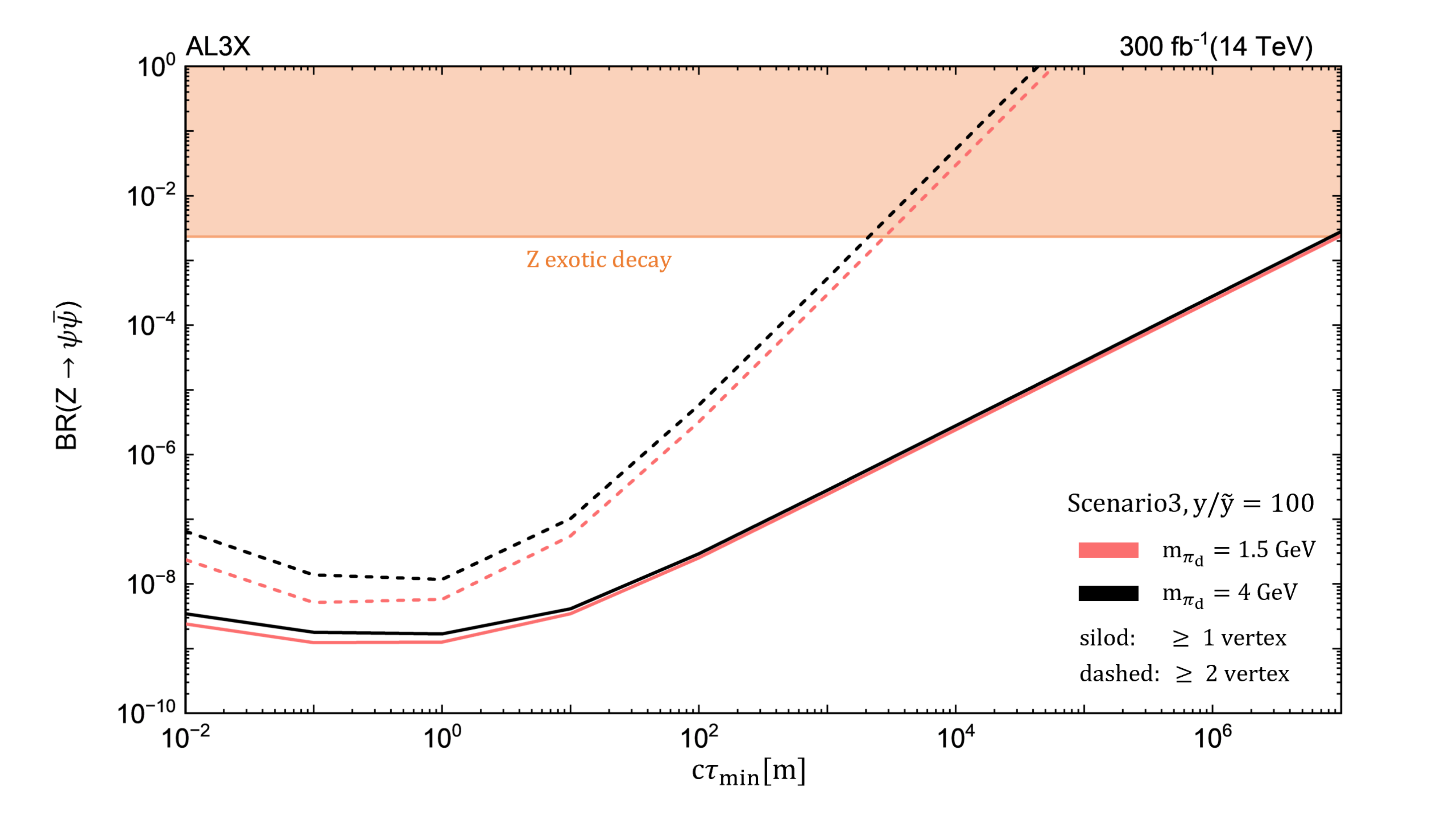}
\caption{Projected $95\%$ C.L. upper limits on $\mathrm{BR}(Z\to\psi'\bar{\psi}')$ at AL3X as a function of $c\tau_{\min}$, the shortest proper decay length among unstable dark pions. For $m_{\hat{\pi}}=1.5~\mathrm{GeV}$ (red) and $4~\mathrm{GeV}$ (black), the solid and dashed curves correspond to at least one and at least two DVs in the fiducial volume, respectively. The panels show Scenario~1 (top-left), Scenario~2 (top-right), and Scenario~3 with $r=1$ (bottom-left) and $r=100$ (bottom-right).}
\label{fig:AL3X}
\end{figure}

\begin{figure}[h]
\centering
\includegraphics[width=0.48\textwidth]{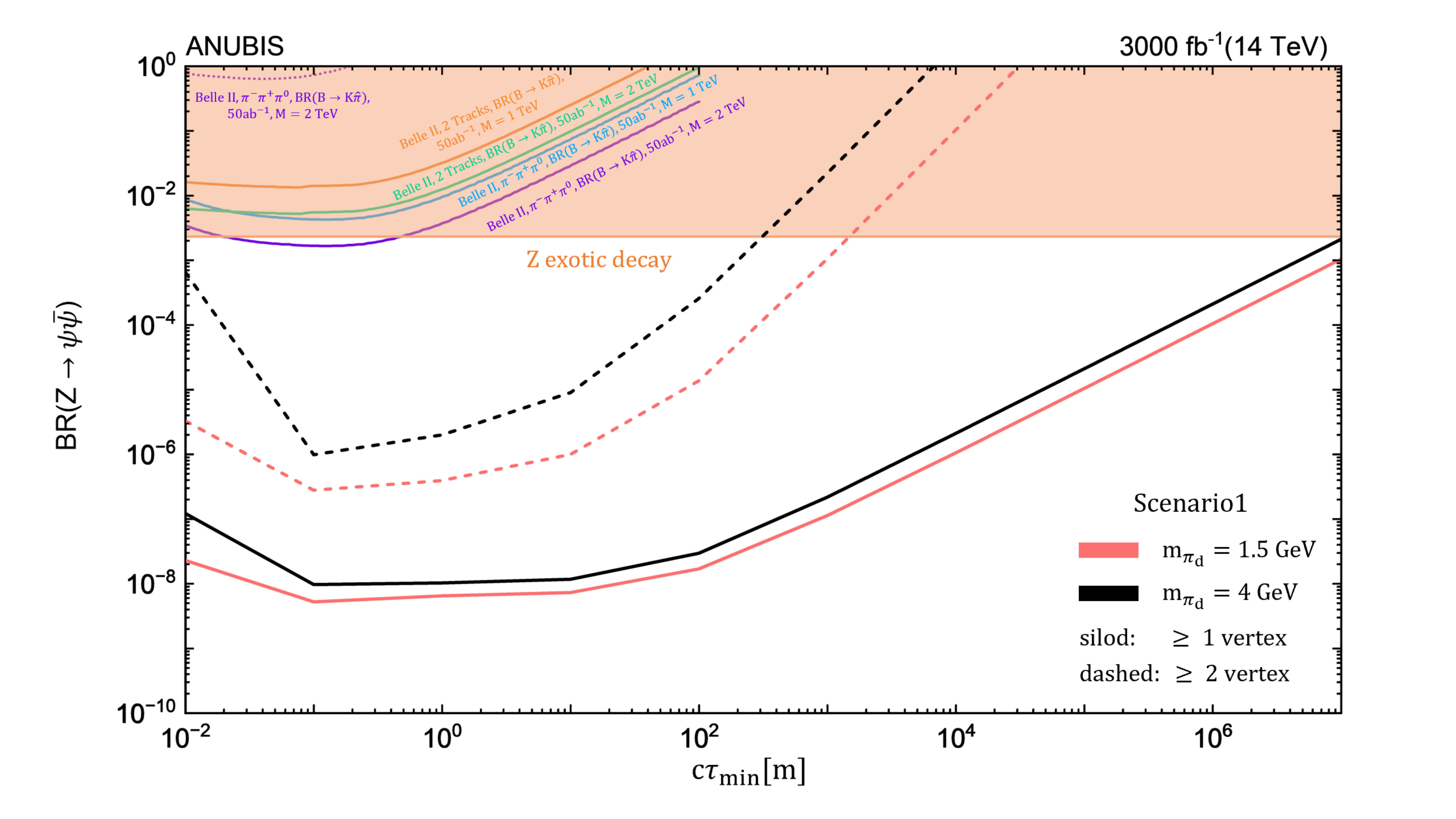}
\includegraphics[width=0.48\textwidth]{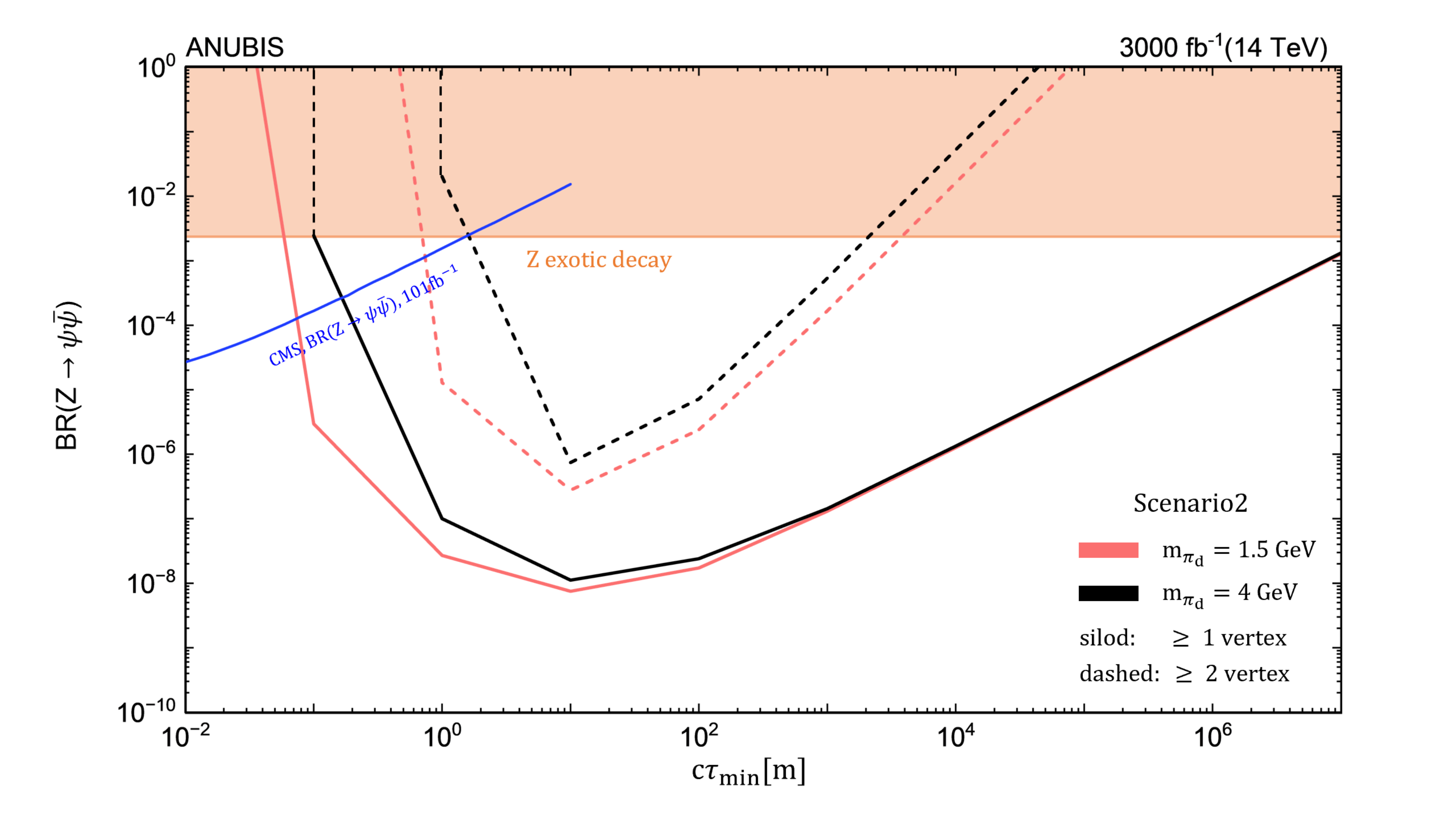}
\includegraphics[width=0.48\textwidth]{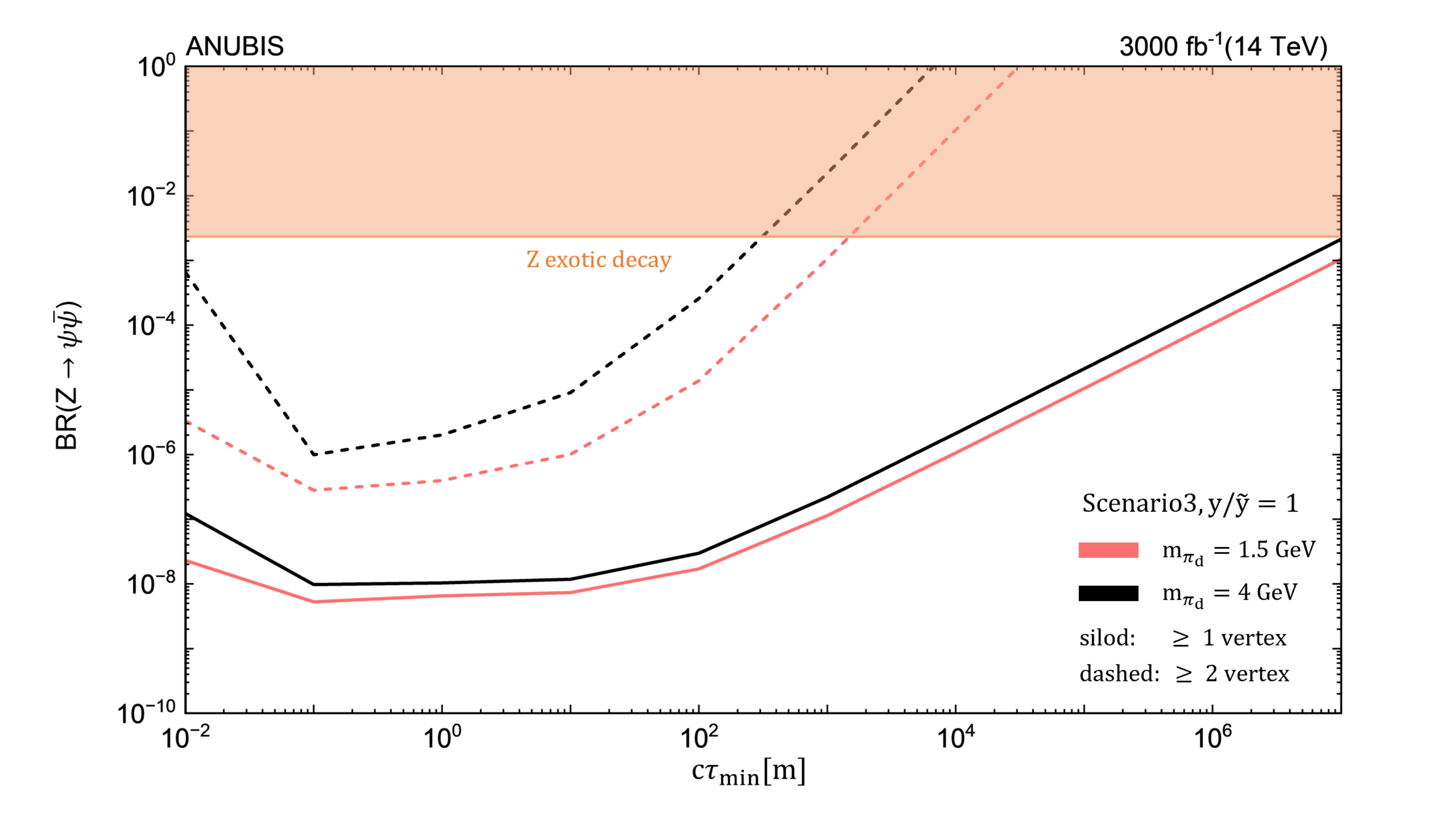}
\includegraphics[width=0.48\textwidth]{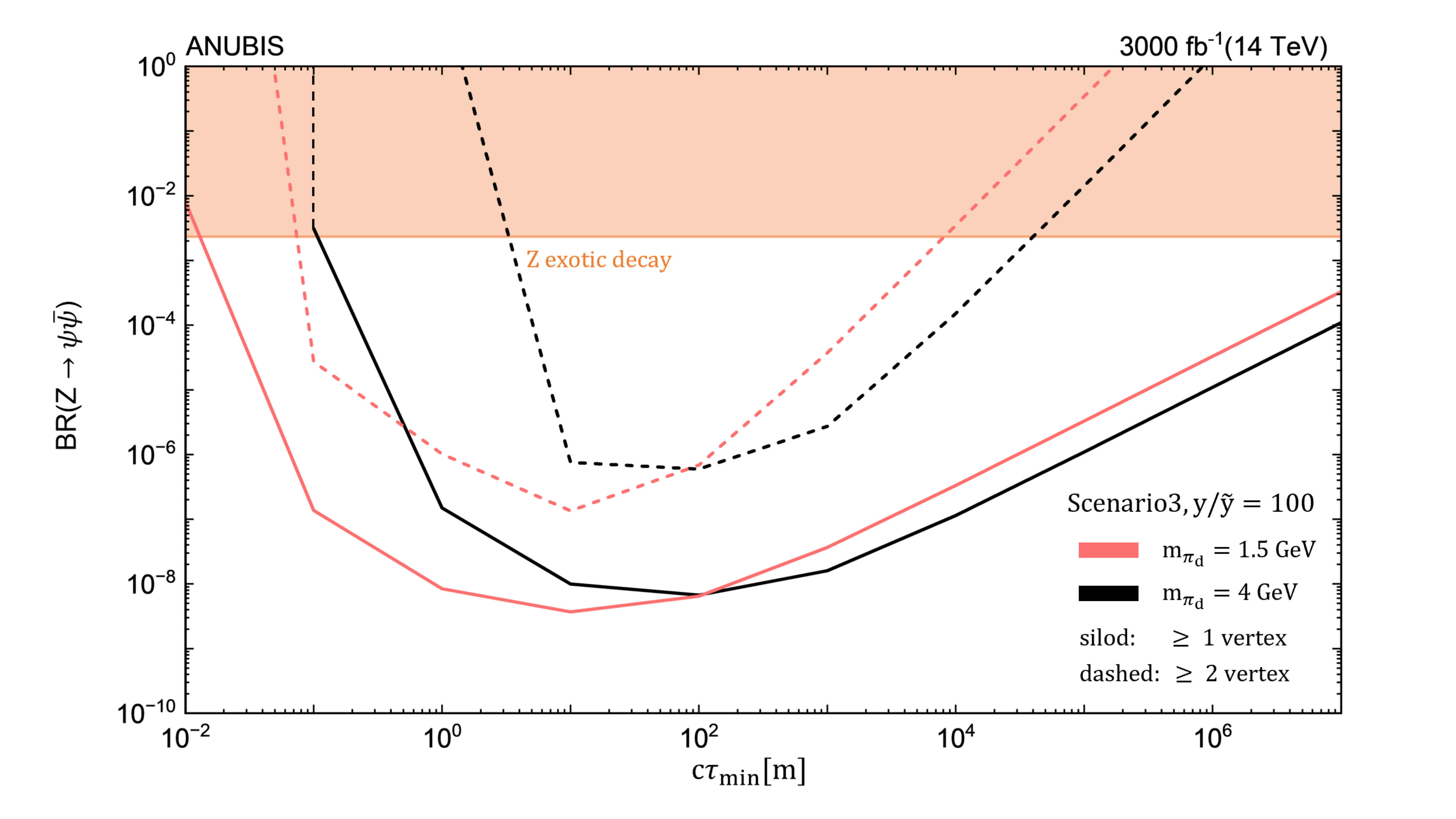}
\caption{Same as Fig.~\ref{fig:AL3X}, but for ANUBIS.}
\label{fig:ANUBIS}
\end{figure}

\begin{figure}[h]
\centering
\includegraphics[width=0.48\textwidth]{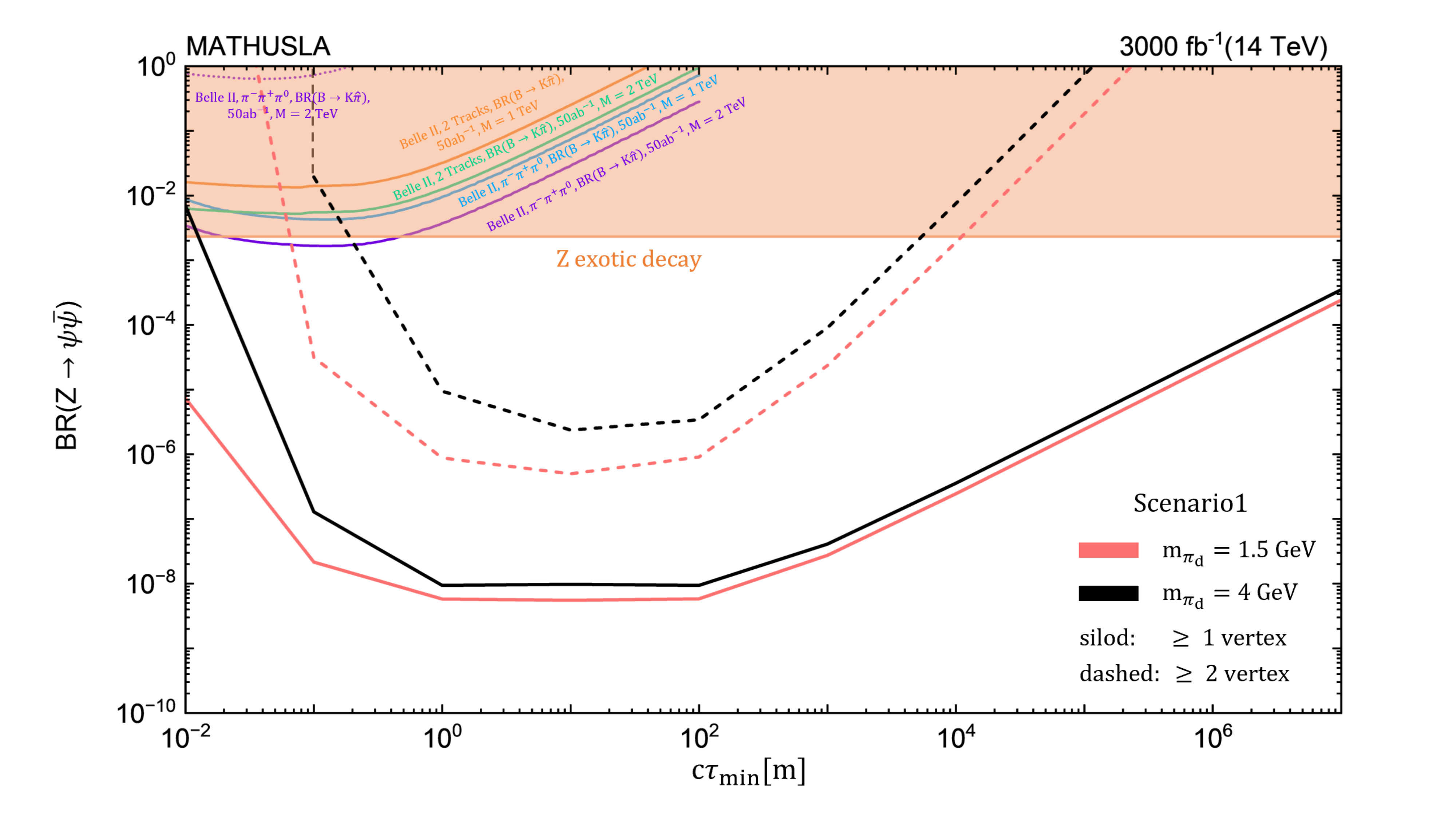}
\includegraphics[width=0.48\textwidth]{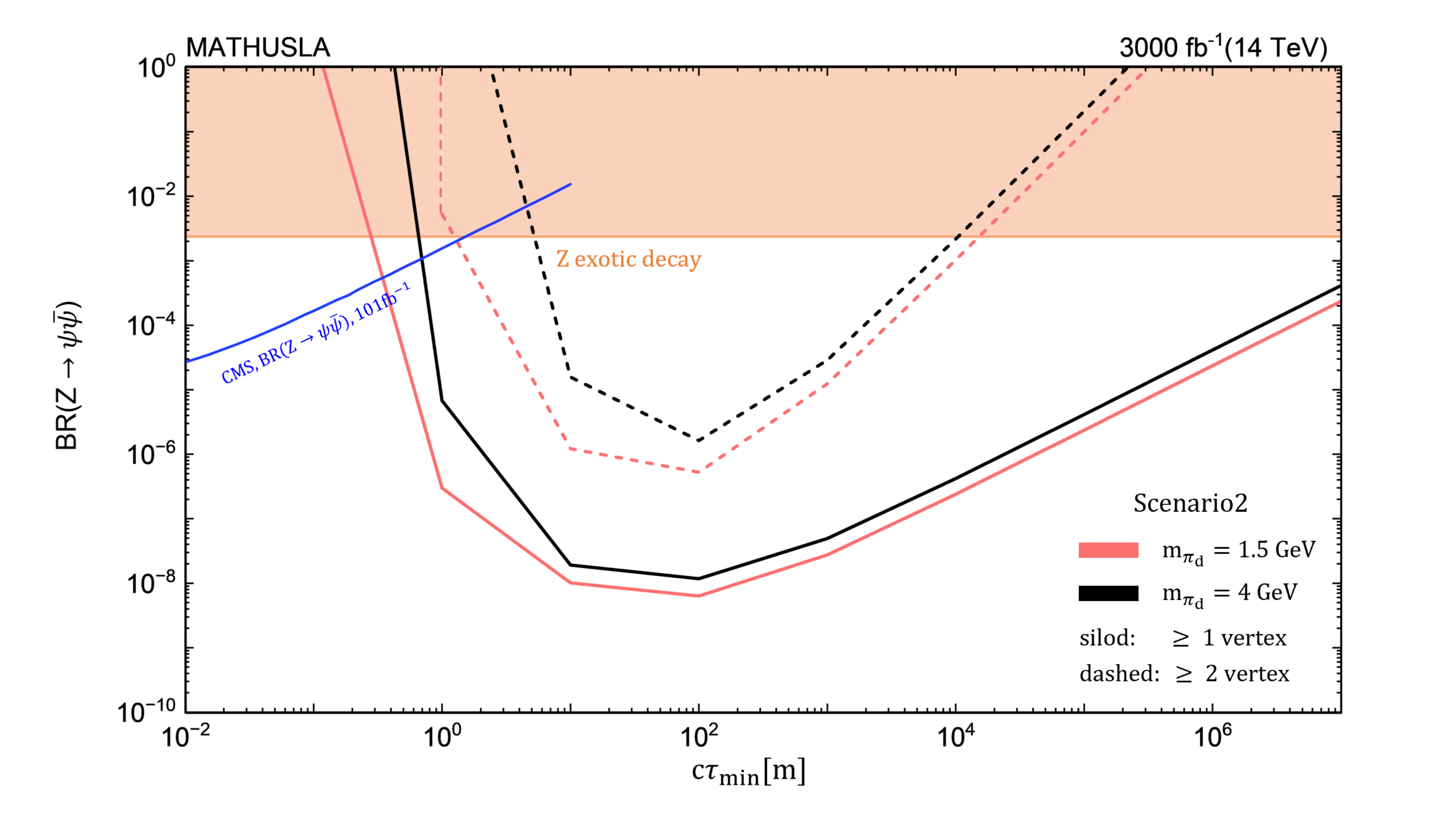}
\includegraphics[width=0.48\textwidth]{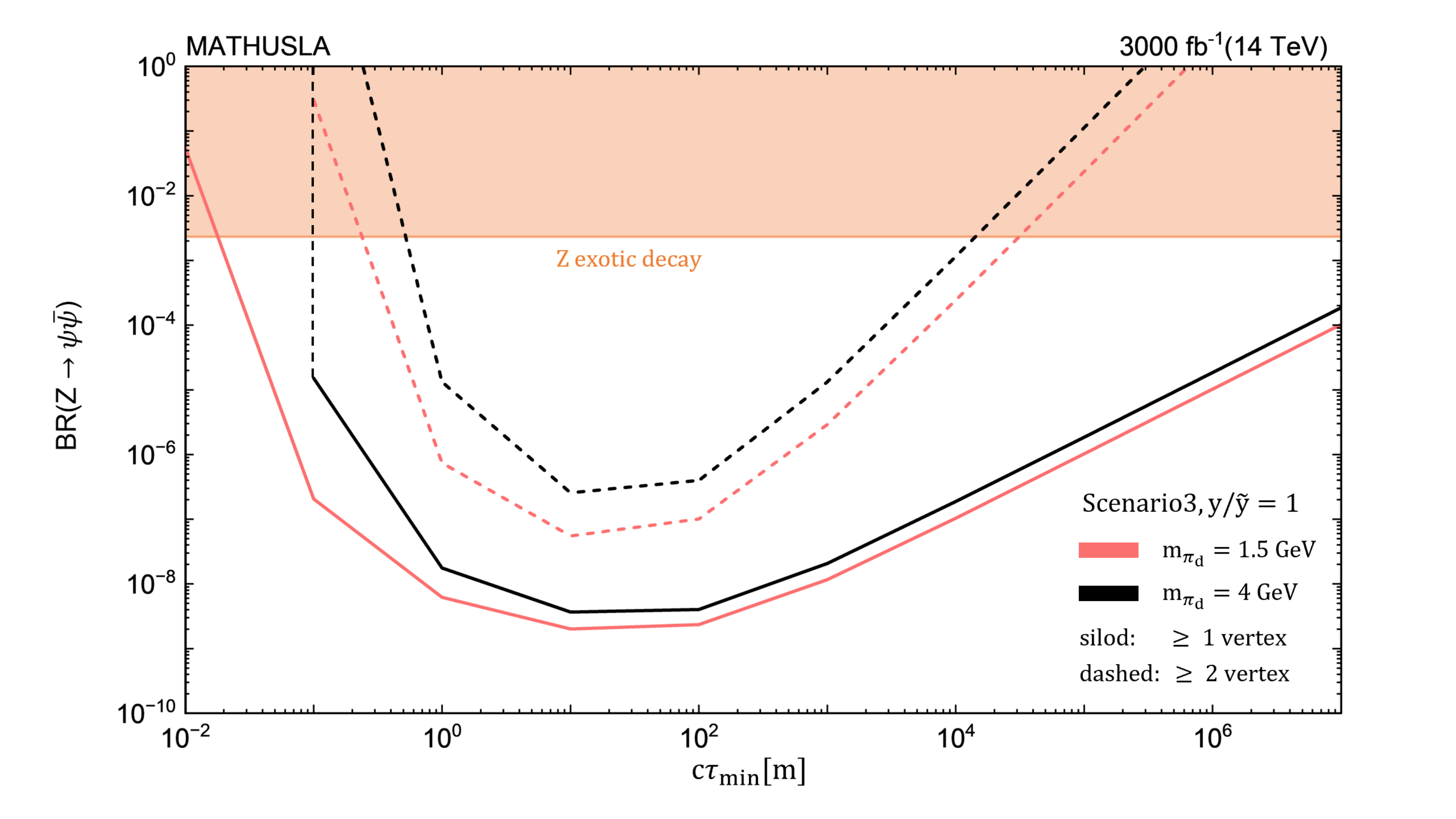}
\includegraphics[width=0.48\textwidth]{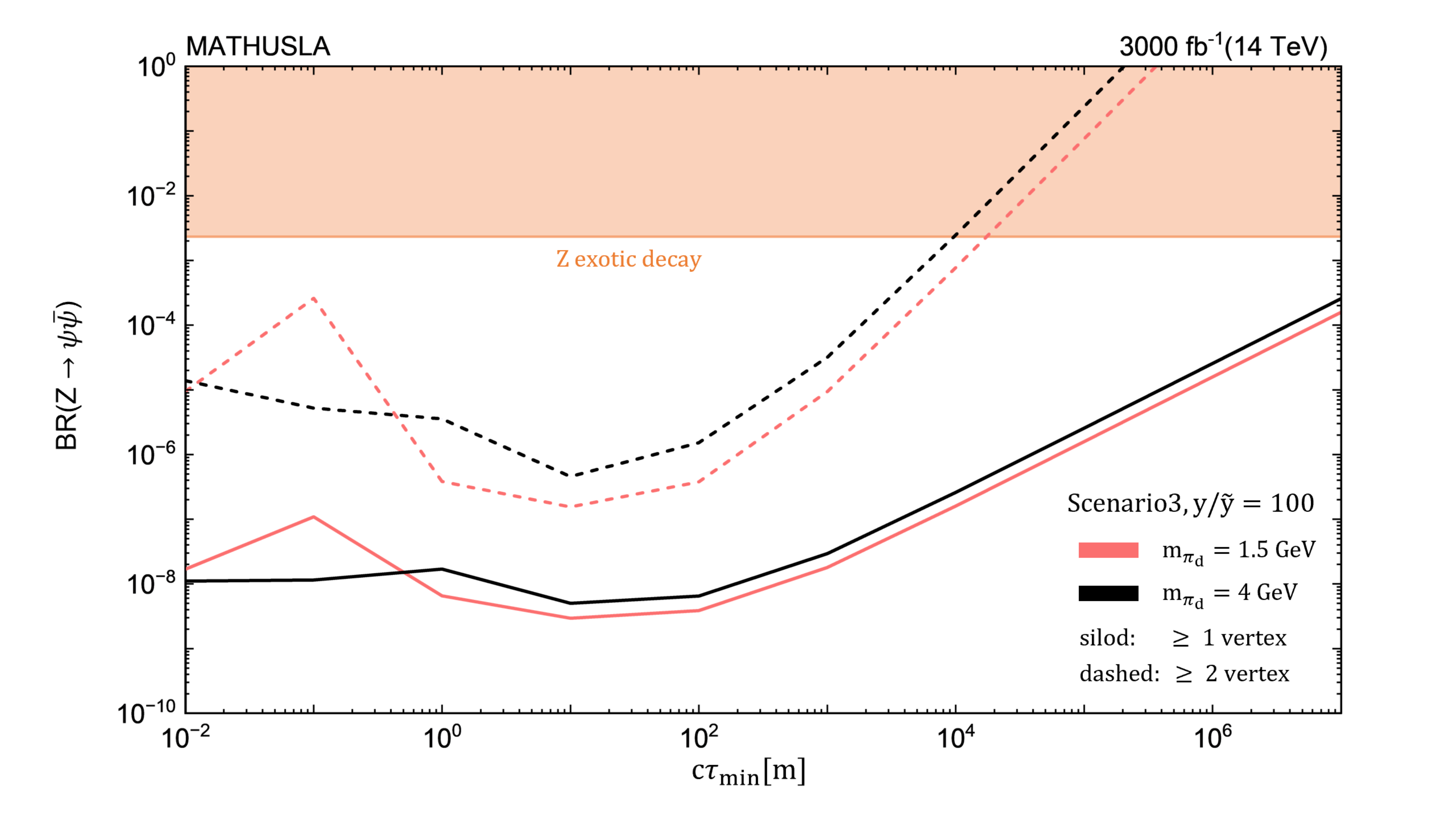}
\caption{Same as Fig.~\ref{fig:AL3X}, but for MATHUSLA.}
\label{fig:MATHUSLA}
\end{figure}

\begin{figure}[h]
\centering
\includegraphics[width=0.48\textwidth]{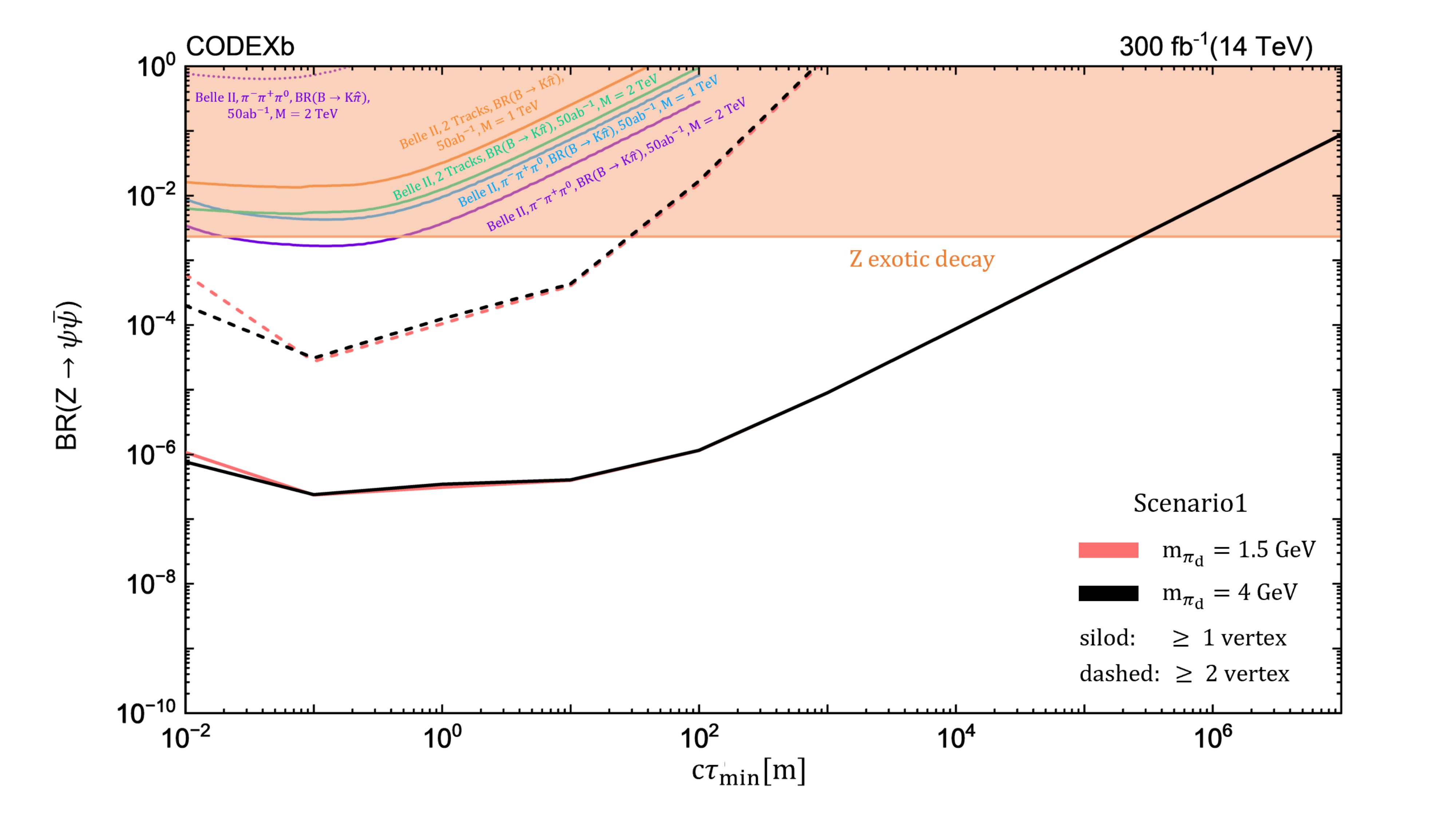}
\includegraphics[width=0.48\textwidth]{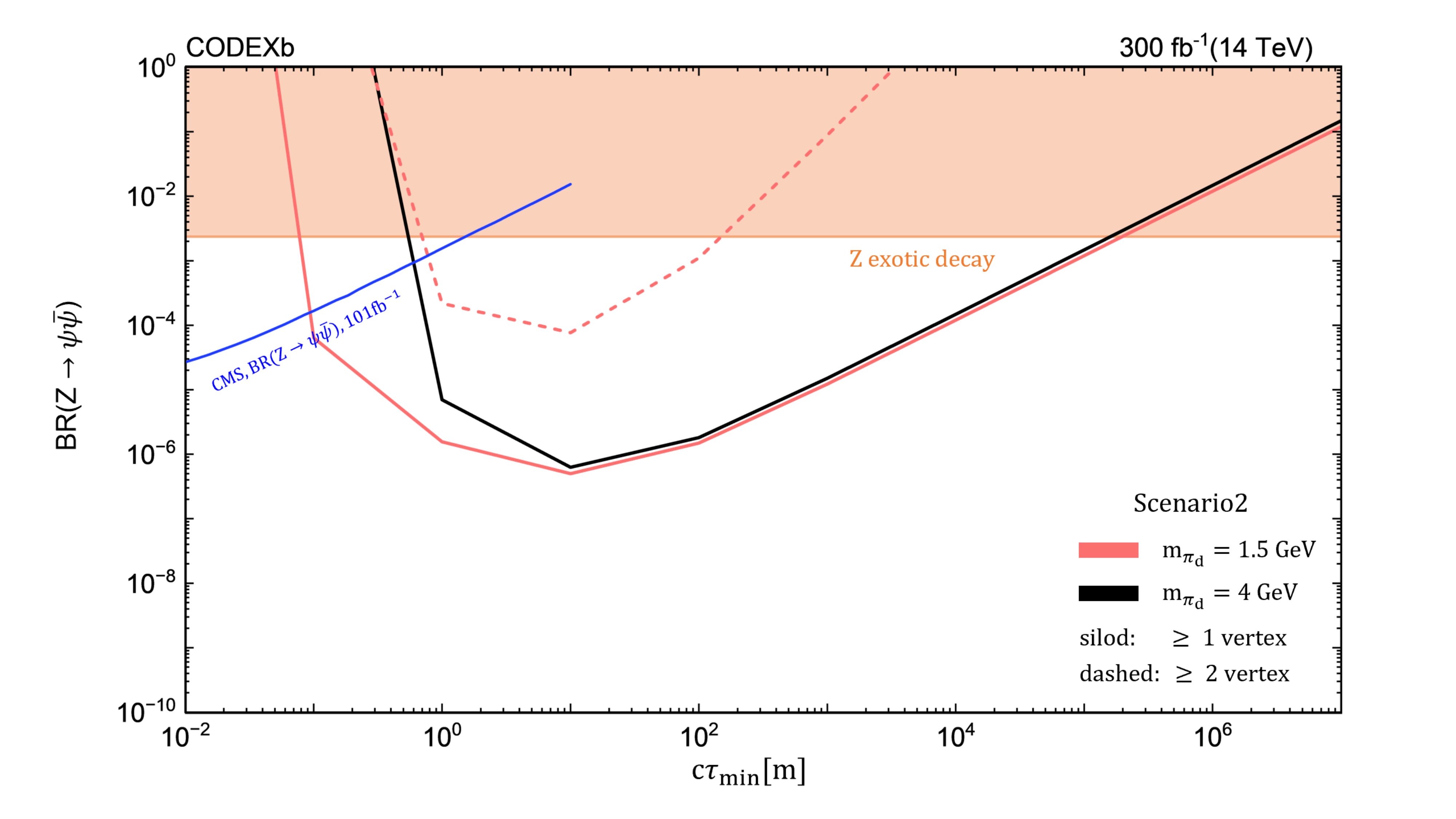}
\includegraphics[width=0.48\textwidth]{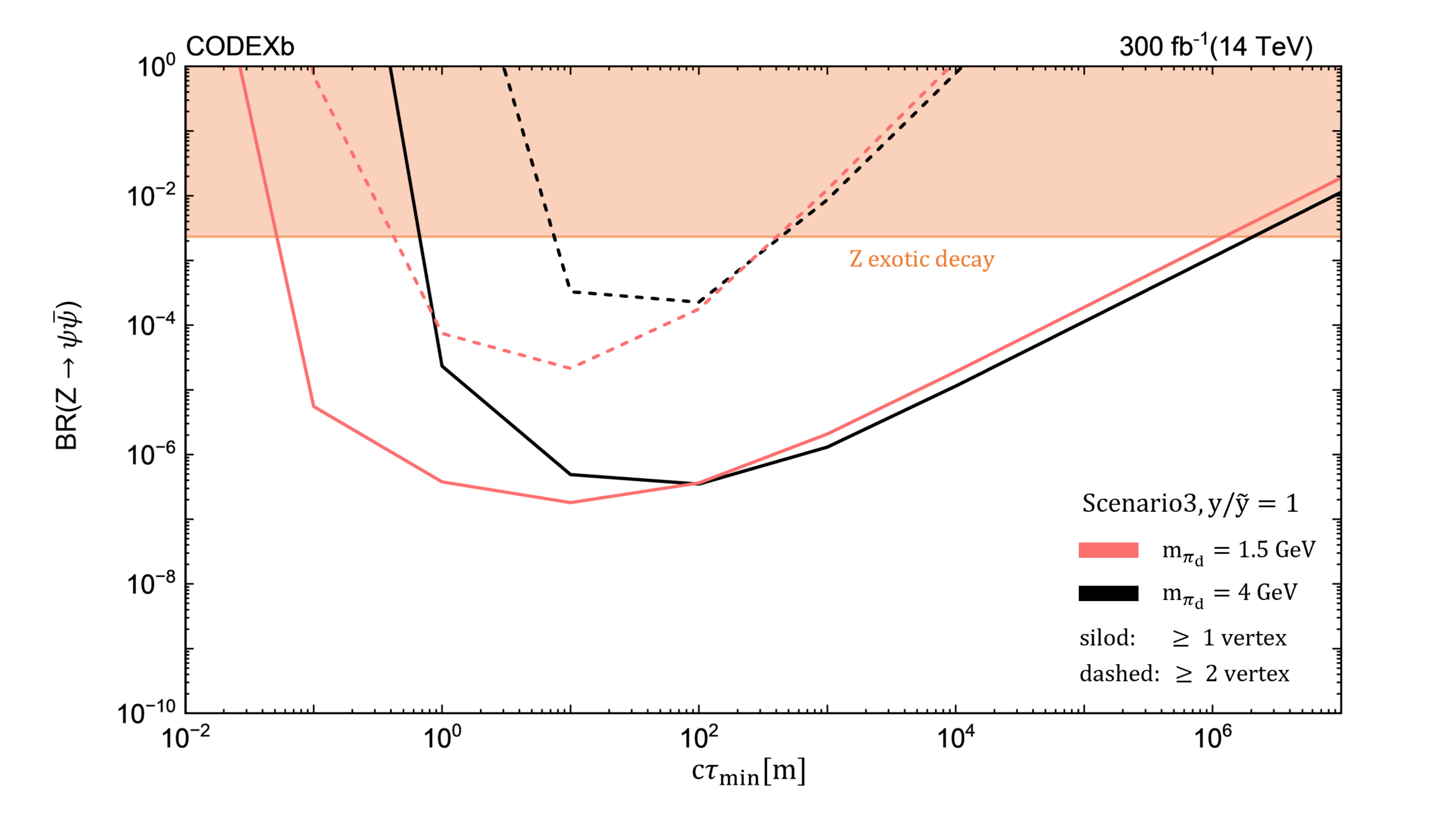}
\includegraphics[width=0.48\textwidth]{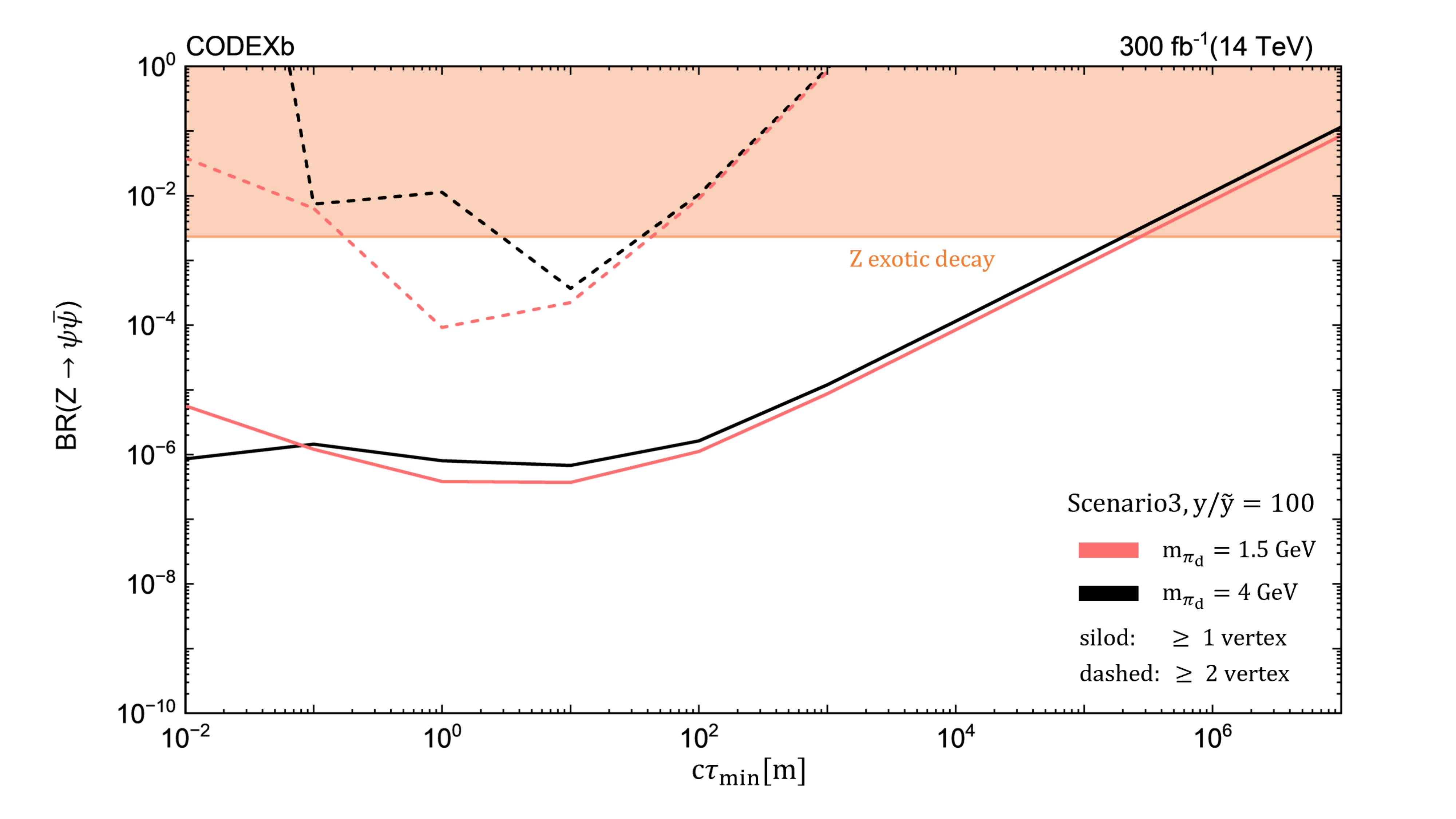}
\caption{Same as Fig.~\ref{fig:AL3X}, but for CODEX-b.}
\label{fig:CODEX-b}
\end{figure}

Figures~\ref{fig:AL3X}--\ref{fig:CODEX-b} present the projected exclusion limits for the four proposed far detectors. Among them, AL3X provides the strongest sensitivity, probing $\mathrm{BR}(Z\to\psi'\bar{\psi}')$ down to the $\mathcal{O}(10^{-9})$ level under the background-free assumption. In Scenario~1 and Scenario~3 with $r=100$, the pronounced lifetime hierarchies among the unstable dark pions significantly affect the far-detector sensitivities. At small $c\tau_{\min}$, the signal is dominated by the longer-lived dark pions, while the shorter-lived species predominantly decay before reaching the detectors and as $c\tau_{\min}$ increases, the longer-lived species increasingly decay beyond the fiducial volumes, and the shorter-lived species become more important. The interplay between these contributions can give rise to distinct structures in the sensitivity curves.

We further compare the expected numbers of dark pions entering
the four proposed far detectors, taking into account their
respective integrated luminosities. We find that AL3X receives
the largest number of dark pions, exceeding the corresponding
yields at the other three detectors by one to three orders of
magnitude. This is primarily attributed to the relatively large
geometric acceptance of AL3X, which also increases the probability of observing multiple dark pion decays within the same event. This may explain why, near the regions of optimal sensitivity, the double-DV selection efficiency at AL3X is less than an order of magnitude below the single-DV efficiency, whereas the two efficiencies differ by approximately two orders of magnitude for the other three detectors. 

Furthermore, although the expected number of dark pions whose trajectories intersect the MATHUSLA fiducial volume is approximately five times that for ANUBIS, both detectors achieve optimal branching fraction limits at the $\mathcal{O}(10^{-8})$ level. This can be understood from the decay probability in Eq.~\eqref{eq:far_decay_probability}, which depends on both the distance from the IP to the detector and the path length traversed within its fiducial volume. In the relevant lifetime region, the smaller average decay probability obtained for MATHUSLA in our simulations partially offsets its larger geometric acceptance, leading to comparable expected numbers of dark pion decays in the two detectors. In Scenario~3 with $r=100$, the double-DV sensitivity curves for MATHUSLA and CODEX-b exhibit non-monotonic behavior in the short-lifetime region. This feature may be attributed to the more pronounced lifetime hierarchy among the unstable dark pions compared with Scenario~1. The larger separation between their proper decay lengths can reduce the overlap between their contributions to the signal as a function of $c\tau_{\min}$, leading to a local weakening of the sensitivity. Differences in detector geometry and the kinematic distributions of the accepted dark pions may further affect this overlap, potentially explaining why this feature is less pronounced for AL3X and ANUBIS.
%For the three detectors other than AL3X, the double-DV sensitivity curves exhibit a kink in Scenario~3. This feature may arise from the interplay between different pairs of unstable dark pion species, whose contributions to the double-DV signal can peak in different lifetime regions. 

\section{Exploring heavy $SU(2)_L$-doublet fermions through dark showers at the LHC}
\label{sec:EWportal}

\subsection{Production mechanisms and benchmark configurations}

As discussed in Sec.~\ref{sec:model}, the exotic $Z$ boson branching ratio scales as $\mathrm{BR}(Z\to\psi'\bar{\psi}')\propto M^{-4}$ for fixed Yukawa couplings and heavy fermion mass ratios. In contrast, the cross sections for electroweak pair production of heavy fermions are independent of the Yukawa couplings at leading order in heavy--light fermion mixing, making direct production a complementary probe of the dark sector.

The dominant decay modes of the charged and neutral heavy fermions are
\begin{equation}
Q^{\pm}\to W^{\pm}\psi',
\qquad
Q^0\to Z\psi',\quad
Q^0\to h\psi'.
\end{equation}
In the limit $M\gg m_W,m_Z,m_h$, the two neutral heavy fermion decay modes have approximately equal branching fractions~\cite{Cheng:2021kjg}. Compared with exotic $Z$ boson decays, heavy fermion decays produce more energetic dark quarks, potentially leading to higher dark hadron multiplicities.

We consider heavy fermion pair production via Drell--Yan (DY) and electroweak fusion processes, with $W\gamma$ fusion providing an important contribution to the latter. The electroweak fusion contribution can be enhanced by collinear emission of electroweak gauge bosons. Motivated by Refs.~\cite{Dev:2013wba,Alva:2014gxa}, we estimate the fusion cross section as the sum of elastic, inelastic, and deep inelastic scattering (DIS) contributions,
\begin{equation}
\sigma_{\mathrm{fusion}}
\simeq \sigma_{\mathrm{el}}+\sigma_{\mathrm{inel}}+\sigma_{\mathrm{DIS}}.
\end{equation}
In the elastic channel, we use the equivalent photon approximation (EPA) to describe coherent photon emission from an intact proton, whereas in the inelastic channel, photons are emitted by quarks inside the proton. DIS involves large momentum transfers and additional final-state quarks. We refer to the sum of these three contributions as electroweak fusion. 

\begin{figure}[h]
\centering
\includegraphics[width=0.46\textwidth]{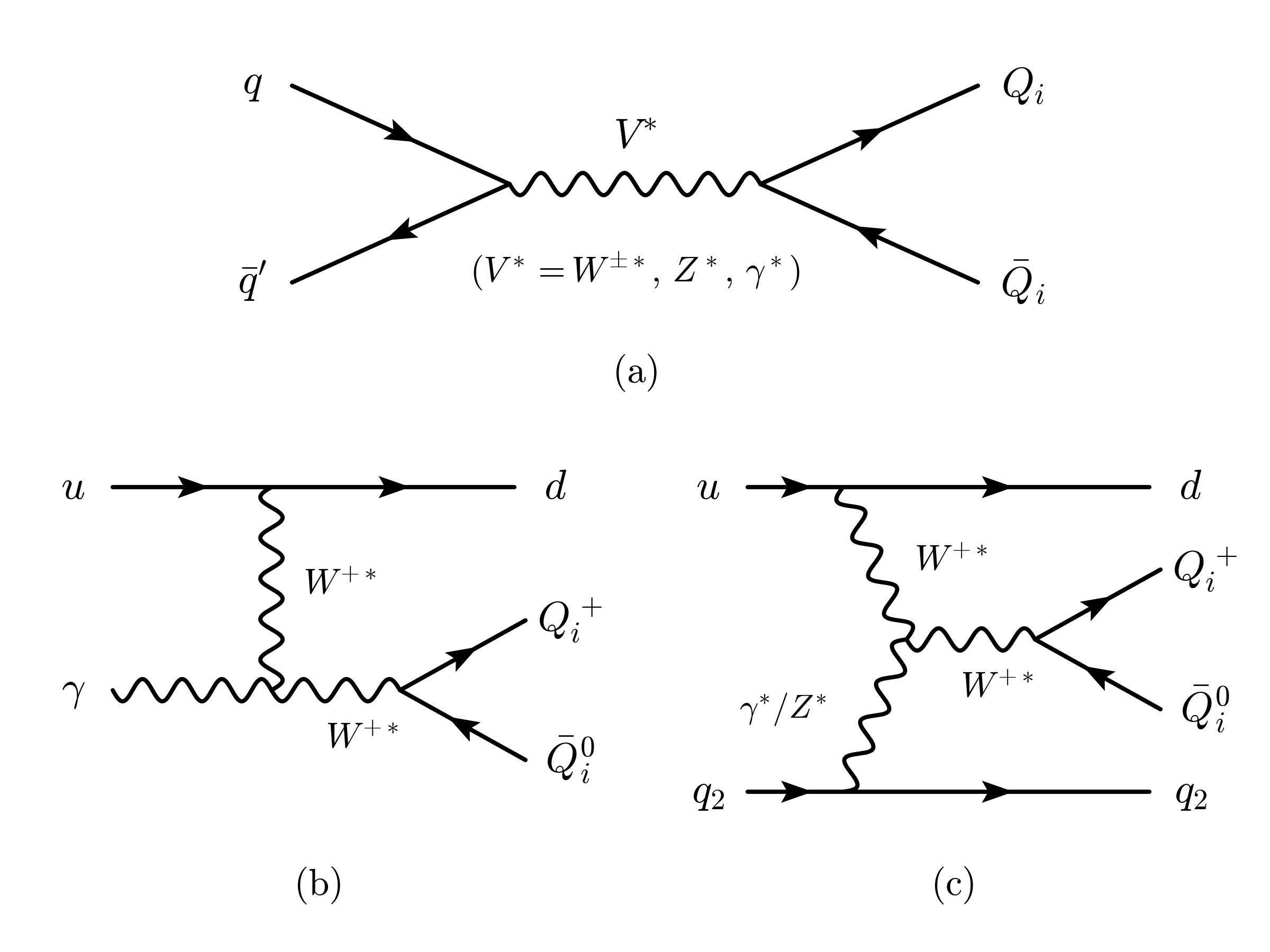}
\hfill
\includegraphics[width=0.46\textwidth]{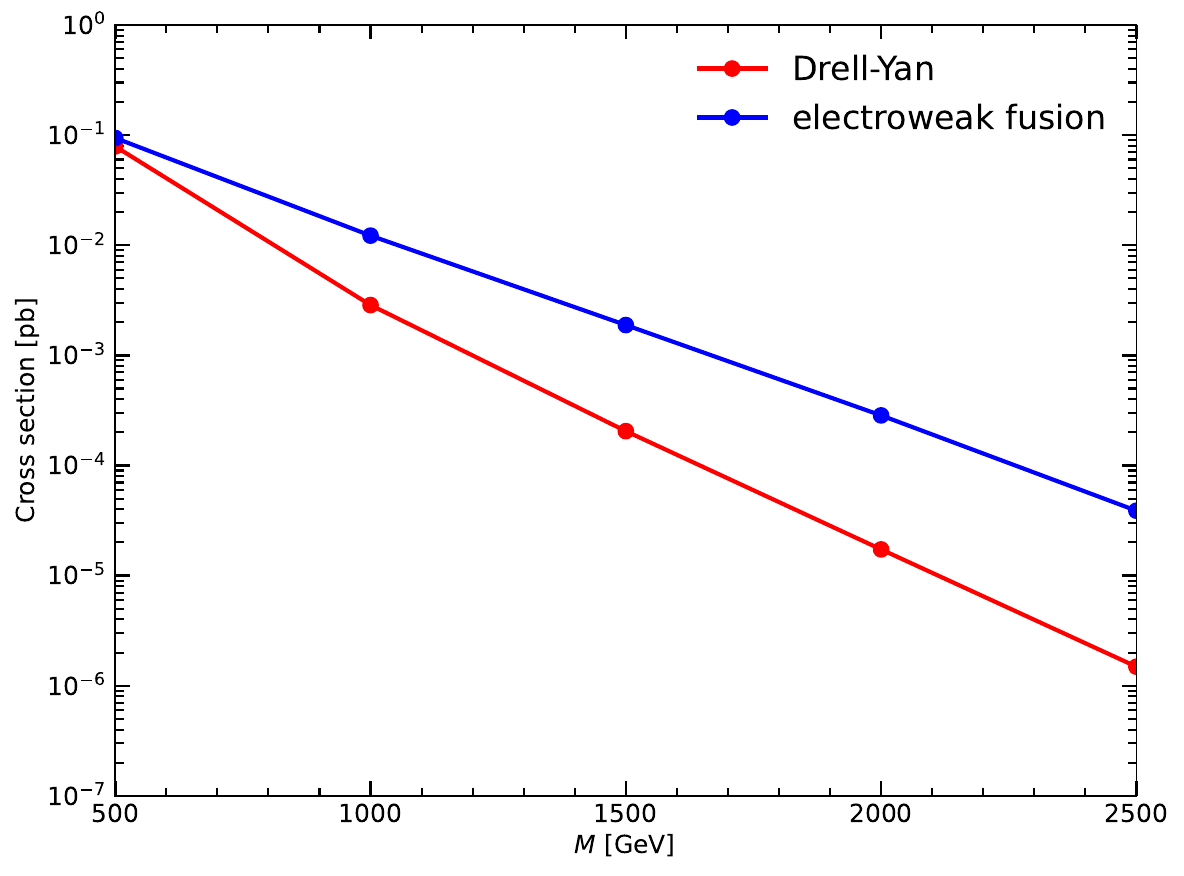}
\caption{Left panel: Representative Feynman diagrams for heavy fermion pair production via (a) the DY process, (b) the photon-initiated process, and (c) deep inelastic scattering (DIS). Right panel: Heavy fermion production cross sections as functions of $M$ at $\sqrt{s}=14~\mathrm{TeV}$ for DY production (red) and the estimated electroweak fusion contribution (blue). The production setup is described in Sec.~\ref{sec:MC simulation}.}
\label{fig:production_xsec}
\end{figure}

Figure~\ref{fig:production_xsec} shows representative Feynman diagrams for heavy fermion pair production and the corresponding cross sections at $\sqrt{s}=14~\mathrm{TeV}$. The diagrams are shown for illustrative purposes only, and a more complete discussion of the relevant production mechanisms can be found in Ref.~\cite{Alva:2014gxa}. The calculation includes both heavy fermion generations at the matrix-element level, with masses determined by the corresponding benchmark mass matrices, and accounts for the dark color multiplicity $N_d=3$. The cross sections for DY production and electroweak fusion are comparable at $M=500~\mathrm{GeV}$. Both decrease with increasing $M$, although the DY cross section falls more steeply. At $M=2~\mathrm{TeV}$, the electroweak fusion cross section exceeds that of DY production by more than an order of magnitude, underscoring the growing importance of electroweak fusion in the high-mass regime.

\begin{figure}[h]
\centering
\includegraphics[width=0.9\textwidth]{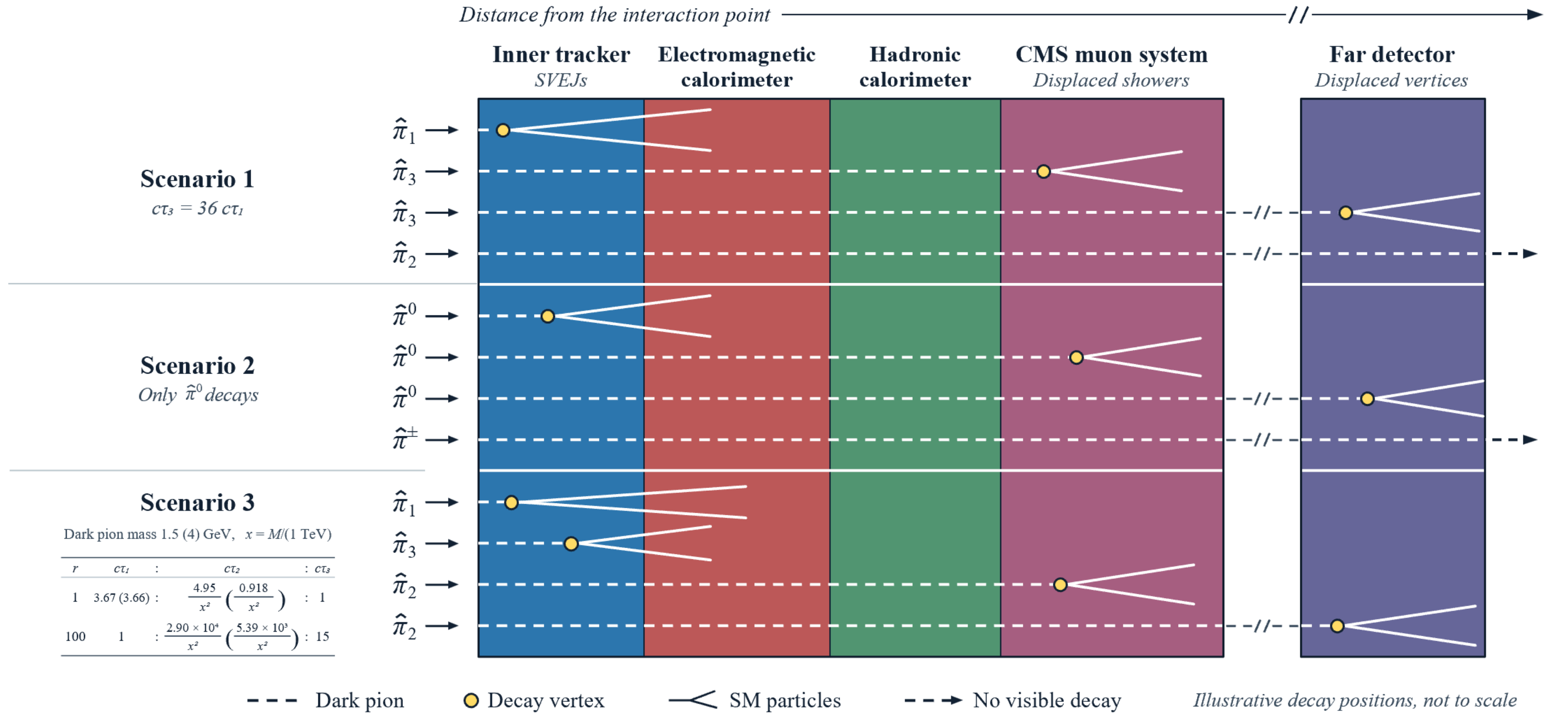}
\caption{Schematic illustration of possible dark pion decay positions within the CMS tracker system, muon system, and a far detector for the three benchmark scenarios. The corresponding dark pion proper decay lengths $c\tau$ for Scenarios~2 and~3 are shown in Fig.~\ref{fig:mass_vs_ctau}.}
\label{fig:decay}
\end{figure}

\begin{figure}[h]
\centering
\includegraphics[width=0.9\textwidth]{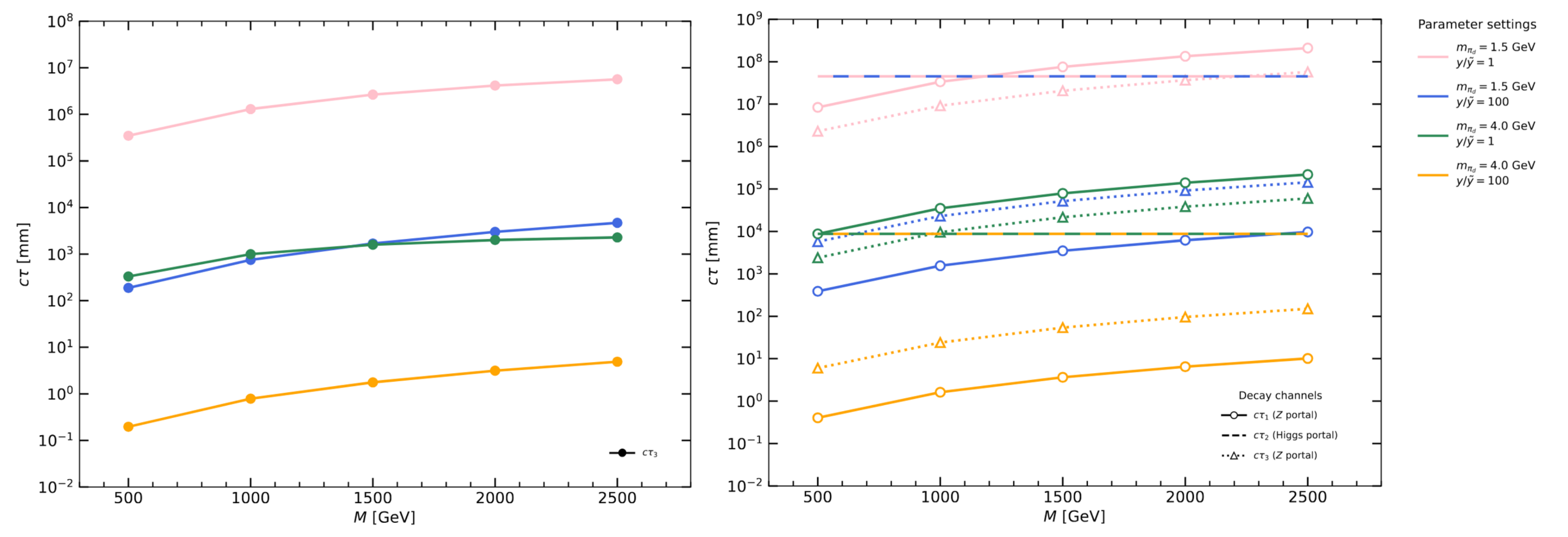}
\caption{Dark pion proper decay lengths as functions of $M$ for Scenario 2 (left) and Scenario 3 (right), with $m_{\hat{\pi}}=1.5$ and $4~\mathrm{GeV}$ and $r=1$ and $100$.}
\label{fig:mass_vs_ctau}
\end{figure}

For both Scenarios~2 and~3, we scan $m_{\hat{\pi}}=1.5,\,4~\mathrm{GeV}$ and $M=500,\,1000,\,1500,\,2000,\,2500~\mathrm{GeV}$ for $r=1$ and $100$. The Yukawa couplings at each BP are determined using the mass relations and the assumption $\hat{f}_\pi=m_q$ from Sec.~\ref{sec:model}. Unlike the phenomenological lifetime scan in the $Z$-portal analysis, the dark pion proper decay lengths in these two scenarios are calculated directly from the model parameters. In Scenario~3, $c\tau_{\hat{\pi}_{1,3}}\propto M^2$ at fixed $m_{\hat{\pi}}$ and $r$, whereas $c\tau_{\hat{\pi}_2}$ is independent of $M$ at leading order. In Scenario~1, the dark pion mass is independent of $y$, allowing us to scan the $(M,c\tau_{\min})$ plane with the lifetime ratio fixed at $c\tau_{\hat{\pi}_1}:c\tau_{\hat{\pi}_3}=1:36$. Figure~\ref{fig:decay} schematically illustrates the possible dark pion decay locations in the CMS tracker system, muon system, and a far detector for all three scenarios, while Fig.~\ref{fig:mass_vs_ctau} shows the corresponding dark pion proper decay lengths as functions of $M$ for Scenarios~2 and~3.

\subsection{Monte Carlo simulation and event generation}
\label{sec:MC simulation}

As discussed in Sec.~\ref{sec:model}, $\mathrm{BR}(Z\to\psi'\bar{\psi}')\propto M^{-4}$ at fixed Yukawa couplings and heavy-fermion mass ratios. In contrast, heavy fermions can be directly pair-produced via electroweak gauge interactions, with cross sections independent of the Yukawa couplings at leading order in heavy--light fermion mixing. Direct production thus complements exotic $Z$ decays in probing the dark sector. For Monte Carlo simulations, we use \texttt{FeynRules}~\cite{Alloul:2013bka} to generate UFO~\cite{Degrande:2011ua} model files for the three scenarios. We then generate parton-level events with \texttt{MadGraph5\_aMC@NLO}~\cite{Alwall:2014hca} and perform (dark) parton showering and hadronization with \texttt{PYTHIA8}~\cite{Bierlich:2022pfr}.

Following the approach of Ref.~\cite{Alva:2014gxa}, we generate the elastic and inelastic contributions to electroweak fusion using the same hard-scattering matrix element with an asymmetric $p\gamma$ initial state. For the elastic contribution, we employ CTEQ6L PDFs and the EPA (\texttt{lpp2=2}), with the default dynamical scale on the quark side and an EPA cutoff of $1.22~\mathrm{GeV}$. For the inelastic contribution, we use the MSHT20 QED NNLO inelastic photon PDF set (LHAPDF ID~28700). We apply a factor of two only to the elastic cross section to account for photon emission from either proton. 

We generate DIS events using CTEQ6L PDFs. For both the inelastic and DIS channels, the factorization scales for the first and second beams are set to $\sqrt{\hat{s}}/2$ and $15~\mathrm{GeV}$, respectively. In all three fusion channels, the generator-level jet cuts $p_T^j>20~\mathrm{GeV}$ and $|\eta_j|<5$ are imposed, and $s$-channel gauge-boson diagrams are excluded. 
%using \verb|$$ w+ w- z a| in \texttt{MadGraph}. 
For the DIS channel, the additional requirements $\Delta R_{jj}>0.4$ and $|\Delta\eta_{jj}|>2.5$ are imposed to favor vector-boson-fusion-like topologies. Since this diagram selection may affect gauge cancellations, the resulting fusion cross sections and sensitivities should be regarded as illustrative phenomenological estimates. 

%The decay widths and branching fractions of the heavy fermions are computed using the \texttt{Auto} option in \texttt{MadGraph} and subsequently passed to \texttt{PYTHIA} for the simulation of heavy fermion decays and subsequent dark showers.

For brevity, we present only the results for Scenario~1 in the main text and defer those for Scenarios~2 and~3 to Appendix~\ref{Scenario2 and Scenario3}.

\subsection{Jets with multiple displaced vertices in the tracker system}
\label{sec:EJ_analysis_1}

Following the ATLAS detector geometry in Ref.~\cite{ATLAS:2019qrr}, we approximate the outer boundaries of the hadronic calorimeter (HCAL) by $L_{xy}^{\max}=4250~\mathrm{mm}$ and $|L_z|^{\max}=6050~\mathrm{mm}$. Stable dark pions and those decaying beyond these boundaries are treated as invisible. The resulting dark showers can therefore contain both visible displaced decay products and invisible dark hadrons, giving rise to SVEJ signatures.

The invisible component of dark showers can substantially reduce the visible jet transverse momentum, particularly in Scenario~2, where only $\hat{\pi}^0$ is unstable. Consequently, conventional EJ searches that rely on multiple high-$p_T$ jets reconstructed with a fixed radius may suffer from reduced signal acceptance.
%To improve signal acceptance, we propose a dynamic-cone jet reconstruction strategy that exploits the angular distribution of multiple DVs to adaptively determine the jet axis and cone radius.

To improve signal acceptance, we propose a dynamic-cone jet reconstruction strategy that uses the angular distribution of multiple DVs to determine the jet axis and cone radius individually for each candidate. The transverse momentum threshold for the best jet candidate is set separately for each benchmark.

For both DY and electroweak fusion production at the $14~\mathrm{TeV}$ HL-LHC, we assume an integrated luminosity of $3000~\mathrm{fb}^{-1}$.
At the trigger level, events are required to satisfy either $p_T^{\mathrm{miss}}>140~\mathrm{GeV}$ or $H_T>900~\mathrm{GeV}$. The missing transverse momentum is calculated from visible final-state particles within $|\eta|<2.5$, while $H_T$ is defined as the scalar sum of the transverse momenta of anti-$k_T$ jets with $R=0.4$ and $p_T>20~\mathrm{GeV}$, reconstructed from visible particles within $|\eta|<2.5$.

The track and DV selection criteria common to all three strategies are motivated by the ATLAS search for light long-lived particles (LLPs) and the recently proposed SVEJ analysis~\cite{ATLAS:2024grv,Carrasco:2025bct}. Charged final-state particles with $p_T>1~\mathrm{GeV}$, $|\eta|<2.5$, and a transverse production radius of $r_{\mathrm{prod}}<600~\mathrm{mm}$ are considered for DV reconstruction. We adopt the $\mathit{It}_5$ tracking efficiency parametrization described in Sec.~\ref{sec:EJ_analysis} and account for the finite resolutions of the transverse ($d_0$) and longitudinal ($d_z$) impact parameters of each track. Only displaced tracks satisfying $|d_0|>0.1~\mathrm{mm}$ are retained.

In the proposed dynamic-cone strategy, seed jets are reconstructed from all visible final-state particles using the anti-$k_T$ algorithm with $R=2.0$. The large radius is chosen to capture widely separated displaced tracks from the same dark shower within a single seed jet, thereby reducing the likelihood of missing associated DVs. Among the seed jets satisfying $p_T^{\mathrm{seed}}>50~\mathrm{GeV}$ and $|\eta_{\mathrm{seed}}|<2.5$, up to four with the highest $p_T$ are retained. Within each retained seed jet, displaced tracks are grouped into DV candidates according to their production positions using a three-dimensional grid with a spacing of $0.1~\mathrm{mm}$. The production point of the highest-$p_T$ track associated with each candidate defines the DV position.

The minimum track multiplicity per DV depends on the dark pion mass. For $m_{\hat{\pi}}=4~\mathrm{GeV}$, we require at least three charged tracks per DV. For the $m_{\hat{\pi}}=1.5~\mathrm{GeV}$ benchmarks, however, important decay modes such as $\hat{\pi}\to\pi^+\pi^-\pi^0$ yield only two charged particles. We therefore lower the minimum track multiplicity per DV to two to improve signal acceptance for these benchmarks.

To suppress pileup contributions, at least one track associated with each DV is required to satisfy
\begin{equation}
\left|\frac{d_0}{d_z}\right|>0.25.
\end{equation}
%{\color{orange}(where $d_0$ and $d_z$ denote the transverse and longitudinal impact parameters of the track, respectively.-- already been defined in the preceding paragraph highlighted in orange.)}
In addition, each DV must contain at least one track satisfying
\begin{equation}
|d_0|>3~\mathrm{mm}.
\end{equation}
These two requirements may be satisfied by different tracks within the same DV. Following Refs.~\cite{ATLAS:2024grv,Carrasco:2025bct}, we further impose
\begin{equation}
\frac{m_{\mathrm{DV}}}{\Delta R_{\max}}>4~\mathrm{GeV},
\qquad
\sum_{i\in\mathrm{DV}}p_{T,i}>10~\mathrm{GeV},
\end{equation}
where $m_{\mathrm{DV}}$ is the invariant mass of all associated tracks calculated under the charged-pion mass hypothesis, and $\Delta R_{\max}$ denotes the maximum angular separation between any pair of tracks within the same DV.

DV candidates satisfying the above requirements are ranked in decreasing order of track multiplicity, with ties broken in favor of the candidate with the larger scalar sum of track transverse momenta. Proceeding in this order, a candidate $i$ is retained only if its three-dimensional distance from every previously selected DV $j$ satisfies
\begin{equation}
d_{\mathrm{VV}}^{ij}=\sqrt{(x_i-x_j)^2+(y_i-y_j)^2+(z_i-z_j)^2}\geq1.5~\mathrm{mm}.
\end{equation}

We apply the DV selection procedure described above, including candidate ranking and spatial separation, independently to each seed jet. We then construct a dynamic-cone jet candidate from every subset of selected DVs that satisfies the minimum multiplicity requirement. The DV multiplicity of each candidate is defined as the number of its constituent vertices. We require at least two DVs per candidate for $m_{\hat{\pi}}=4~\mathrm{GeV}$ and at least three for the $m_{\hat{\pi}}=1.5~\mathrm{GeV}$ benchmarks. The stricter DV multiplicity requirement at the lower mass helps suppress potential backgrounds associated with the relaxed track multiplicity requirement.

For a DV located at $(x_i,y_i,z_i)$ relative to the IP, the angular coordinates of its displacement vector are defined as
\begin{equation}
\eta_i=\operatorname{arsinh}\left(\frac{z_i}{\sqrt{x_i^2+y_i^2}}\right),
\qquad
\phi_i=\operatorname{atan2}(y_i,x_i).
\end{equation}
For each subset, we determine the minimum enclosing circle (MEC) containing all corresponding DV directions in the $\eta$--$\phi$ plane, taking into account the periodicity of the azimuthal angle. The center of the MEC defines the dynamic-cone axis $(\eta_{\mathrm{axis}},\phi_{\mathrm{axis}})$, while its radius $R_{\mathrm{MEC}}$ determines the cone radius,
\begin{equation}
R_{\mathrm{dyn}}=\max(0.4,R_{\mathrm{MEC}}).
\end{equation}
We further require
\begin{equation}
|\eta_{\mathrm{axis}}|<2.5,
\qquad
R_{\mathrm{dyn}}\leq1.5.
\end{equation}

The jet four-momentum is obtained by summing the four-momenta of all visible final-state particles within the dynamic cone,
\begin{equation}
p_J^\mu=\sum_{\substack{k\in\mathrm{visible}\\\Delta R_{k,\mathrm{axis}}\leq R_{\mathrm{dyn}}}}p_k^\mu,
\end{equation}
where $\Delta R_{k,\mathrm{axis}}=\sqrt{(\eta_k-\eta_{\mathrm{axis}})^2+(\Delta\phi_{k,\mathrm{axis}})^2}$, with $\Delta\phi_{k,\mathrm{axis}}\in[-\pi,\pi]$. Each reconstructed candidate is required to satisfy $p_T^{\mathrm{dyn}}>50~\mathrm{GeV}$.

In each event, all qualified dynamic-cone candidates are ranked in decreasing order of DV multiplicity, with ties broken first by higher transverse momentum and then by smaller cone radius. The highest-ranked candidate is denoted by $J_{\mathrm{best}}$. To further improve signal-background discrimination, we require $p_T(J_{\mathrm{best}})>100~\mathrm{GeV}$ for all benchmarks with $m_{\hat{\pi}}=1.5~\mathrm{GeV}$ and for the Scenario~3 benchmark with $m_{\hat{\pi}}=4~\mathrm{GeV}$ and $r=100$. For the remaining $m_{\hat{\pi}}=4~\mathrm{GeV}$ benchmarks, the threshold is set to $60~\mathrm{GeV}$. 

\begin{figure}[htbp]
\centering
\includegraphics[width=0.85\linewidth]{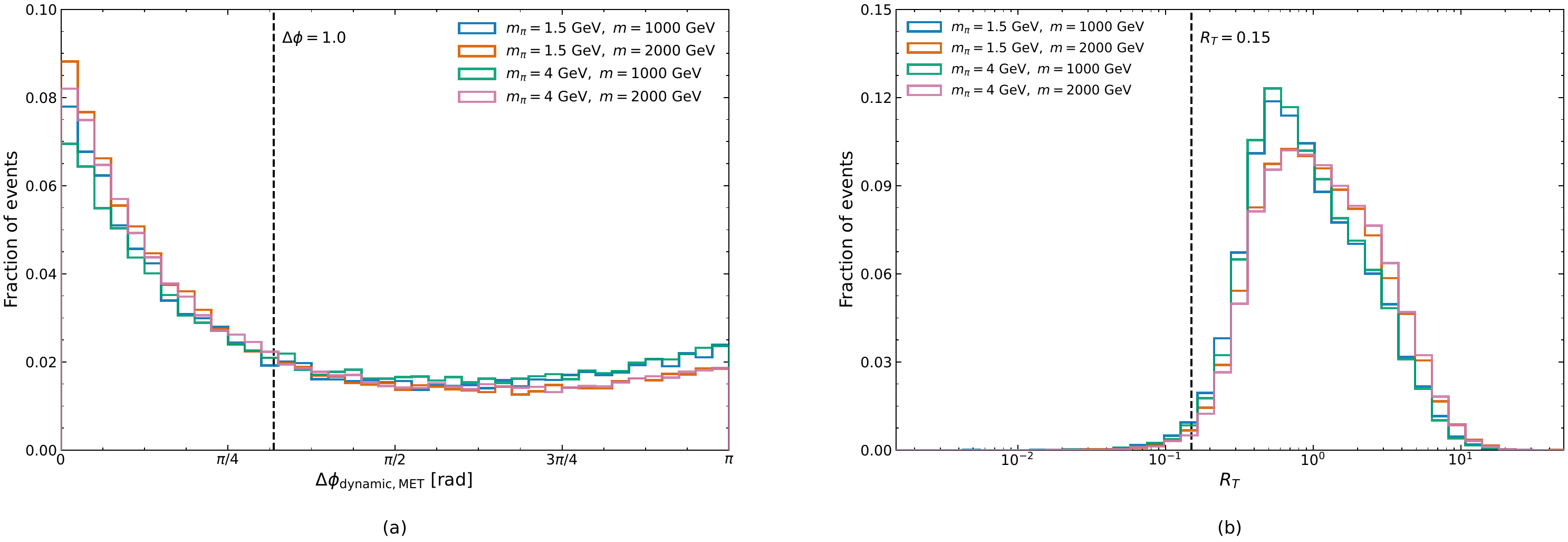}
\caption{Normalized distributions of (a) $\Delta\phi_{\min}$ and (b) $R_T$ for Scenario~1 with $m_{\hat{\pi}}=1.5$ and $4~\mathrm{GeV}$ at $\sqrt{s}=14~\mathrm{TeV}$. Both observables are defined in Eq.~\eqref{eq:deltaphi_RT_def}.}
\label{fig:scenario1-cut}
\end{figure}

In addition to requiring multiple DVs, we introduce two kinematic observables to characterize the semi-visible nature of SVEJ. The visible and invisible components of a dark shower can exhibit strong angular correlations, causing the missing transverse momentum vector to preferentially align with one of the reconstructed dark jets. Adapting the semi-visible jet analysis of Ref.~\cite{Cohen:2015toa} to our dynamic-cone strategy, we define the following kinematic observables: 
\begin{equation}
\begin{aligned}
\Delta\phi_{\min} &= \min_{J_i\in\mathcal{J}_{\mathrm{dyn}}}\Delta\phi(\vec{p}_{T,J_i},\vec{p}_T^{\,\mathrm{miss}}), \\
R_T &= \frac{p_T^{\mathrm{miss}}}{M_T(J_{\mathrm{best}},p_T^{\mathrm{miss}})},
\end{aligned}
\label{eq:deltaphi_RT_def}
\end{equation}
where $\mathcal{J}_{\mathrm{dyn}}$ denotes the set of all selected dynamic-cone jet candidates, and $M_T$ is calculated according to Eq.~\eqref{eq:MT_def} using $J_{\mathrm{best}}$. Motivated by the kinematic distributions shown in Fig.~\ref{fig:scenario1-cut}, we impose the following additional requirements for the final event selection:
\begin{equation}
\Delta\phi_{\min}<1.0,
\qquad
R_T>0.15.
\label{eq:deltaphi_RT_cut}
\end{equation}

The event selection criteria for the dynamic-cone jet strategy of SVEJ are summarized in Table~\ref{tab:selection_dynamic_cone}, highlighting the different track and DV multiplicity requirements for the two dark pion mass benchmarks.
\begin{table*}[htbp]
\centering
\renewcommand{\arraystretch}{1}
\setlength{\tabcolsep}{2.5pt}
\small
\begin{tabular}{|c|c|w{c}{0.34\textwidth}|w{c}{0.34\textwidth}|}
\hline
\multirow{2}{*}{\textbf{Cut}} & \multirow{2}{*}{\textbf{Selection}} & \multicolumn{2}{c|}{Dynamic-cone jet strategy} \\
\cline{3-4}
& & $m_{\hat{\pi}}=1.5~\mathrm{GeV}$ & $m_{\hat{\pi}}=4~\mathrm{GeV}$ \\
\hline
\textbf{1} & Trigger & \multicolumn{2}{c|}{$p_T^{\mathrm{miss}}>140~\mathrm{GeV}$ or $H_T>900~\mathrm{GeV}$} \\
\hline
\textbf{2} & Displaced tracks & \multicolumn{2}{c|}{$p_T>1~\mathrm{GeV}$, $|\eta|<2.5$, $r_{\mathrm{prod}}<600~\mathrm{mm}$, $|d_0|>0.1~\mathrm{mm}$} \\
\hline
\textbf{3} & Seed jets & \multicolumn{2}{c|}{\makecell[c]{Anti-$k_T$ jets with $R=2.0$, $p_T^{\mathrm{seed}}>50~\mathrm{GeV}$, $|\eta_{\mathrm{seed}}|<2.5$}} \\
\hline
\textbf{4} & Tracks per DV & $N_{\mathrm{trk}}^{\mathrm{DV}}\geq2$ & $N_{\mathrm{trk}}^{\mathrm{DV}}\geq3$ \\
\hline
\textbf{5} & Pileup suppression & \multicolumn{2}{c|}{At least one track per DV with $|d_0/d_z|>0.25$} \\
\hline
\textbf{6} & Track displacement & \multicolumn{2}{c|}{At least one track per DV with $|d_0|>3~\mathrm{mm}$} \\
\hline
\textbf{7} & DV kinematics & \multicolumn{2}{c|}{$m_{\mathrm{DV}}/\Delta R_{\max}>4~\mathrm{GeV}$, $\displaystyle\sum_{i\in\mathrm{DV}}p_{T,i}>10~\mathrm{GeV}$} \\
\hline
\textbf{8} & DV separation & \multicolumn{2}{c|}{$d_{\mathrm{VV}}^{ij}\geq1.5~\mathrm{mm}$} \\
\hline
\textbf{9} & DVs per subset & $N_{\mathrm{DV}}\geq3$ & $N_{\mathrm{DV}}\geq2$ \\
\hline
\textbf{10} & Cone geometry & \multicolumn{2}{c|}{$|\eta_{\mathrm{axis}}|<2.5$, $0.4\leq R_{\mathrm{dyn}}\leq1.5$} \\
\hline
\textbf{11} & Dynamic-cone jets & \multicolumn{2}{c|}{At least one candidate with $p_T^{\mathrm{dyn}}>50~\mathrm{GeV}$} \\
\hline
\textbf{12} & $p_T(J_{\mathrm{best}})$ & $>100~\mathrm{GeV}$ & \makecell[c]{$>100~\mathrm{GeV}$ (Scenario~3, $r=100$)\\$>60~\mathrm{GeV}$ otherwise} \\
\hline
\textbf{13} & SVEJ kinematics & \multicolumn{2}{c|}{$\Delta\phi_{\min}<1.0$, $R_T>0.15$} \\
\hline
\end{tabular}
\caption{Summary of the event selection criteria for the dynamic-cone jet strategy of SVEJ search at the $14~\mathrm{TeV}$ HL-LHC for the two dark pion mass benchmarks. The DV multiplicity $N_{\mathrm{DV}}$ refers to the number of selected DVs used to construct each dynamic-cone jet candidate.}
\label{tab:selection_dynamic_cone}
\end{table*}

To illustrate the performance of the proposed dynamic-cone jet strategy, we compare it with the two alternative strategies labeled Multiple DVs and 4-jets \& DVs in Table~\ref{tab:jet_efficiency}. As an example, we consider DY production in Scenario~3 with $m_{\hat{\pi}}=4~\mathrm{GeV}$ and $r=100$. All three strategies employ the same trigger requirement and the same selection criteria for individual tracks and DVs. For this benchmark, each DV must contain at least three charged tracks. The strategies differ in the minimum number of selected DVs and whether they are counted per event, within a jet, or within a dynamic cone jet. The signal efficiency is defined as the fraction of generated signal events passing the trigger and all subsequent selection requirements of each strategy. The dynamic-cone jet strategy achieves substantially higher signal efficiencies than the other two strategies across all five benchmark values of $M$.

\begin{table*}[t]
\centering
\renewcommand{\arraystretch}{1.7}
\setlength{\tabcolsep}{0.009\textwidth}
\setlength{\arrayrulewidth}{0.4pt}
\captionsetup{justification=centering}

\newcommand{\jetmasshead}[1]{\makebox[0.067\textwidth][c]{$#1$}}
\newcommand{\jetcriteria}[1]{\parbox[c]{0.38\textwidth}{\centering\vspace{0.7ex}#1\par\vspace{0.7ex}}}

\begin{tabular}{|c|c|c|c|c|c|c|}
\hline
\multirow{2}{*}{Strategy} & \multirow{2}{*}{Selection criteria} & \multicolumn{5}{c|}{Signal efficiency for $M$ in GeV} \\
\cline{3-7}
& & \jetmasshead{500} & \jetmasshead{1000} & \jetmasshead{1500} & \jetmasshead{2000} & \jetmasshead{2500} \\
\hline
Multiple DVs & \jetcriteria{At least three selected DVs per event (see Sec.~4.2 of Ref.~\cite{Carrasco:2025bct})} & $0.10\%$ & $0.77\%$ & $2.11\%$ & $2.55\%$ & $3.21\%$ \\
\hline
4-jets \& DVs & \jetcriteria{Exactly four jets with $R=1.0$ and $p_T>100~\mathrm{GeV}$, at least one containing two or more selected DVs} & $0.50\%$ & $2.64\%$ & $5.37\%$ & $6.56\%$ & $7.30\%$ \\
\hline
Dynamic-cone jet & \jetcriteria{At least one dynamic-cone jet candidate containing two or more selected DVs, with $p_T(J_{\mathrm{best}})>100~\mathrm{GeV}$} & $0.63\%$ & $3.33\%$ & $6.83\%$ & $8.01\%$ & $9.25\%$ \\
\hline
\end{tabular}
\caption{Signal efficiencies of the three search strategies for DY production at five values of $M$ in Scenario~3 with $m_{\hat{\pi}}=4~\mathrm{GeV}$ and $r=100$. Here, $J_{\mathrm{best}}$ denotes the highest-ranked dynamic-cone jet candidate.}
\label{tab:jet_efficiency}
\end{table*}

Given its higher signal efficiency, we adopt the dynamic-cone jet strategy for the subsequent sensitivity analysis. A dedicated simulation of the SM and instrumental backgrounds, including random track crossings, interactions with detector material, cosmic rays, and beam halo, is beyond the scope of this work. Following the simplified approach of Ref.~\cite{Carrasco:2025bct}, we consider two benchmark hypotheses of $b=3$ and $100$ expected background events after all selection requirements, representing low- and moderate-background scenarios, respectively. We evaluate the projected sensitivities separately under these two assumptions.

For Scenario~1, the scan over the dark pion proper decay length $c\tau$ allows us to determine the projected exclusion contours at $Z=1.96$. In Scenarios~2 and~3, the dark pion proper decay lengths are fixed by the underlying model parameters at each BP. For these two scenarios, we present the BPs satisfying $Z>1.5$ in Appendix~\ref{Scenario2 and Scenario3}. This lower significance threshold is adopted solely for illustrative purposes and does not constitute an exclusion criterion.

\begin{figure}[h]
\centering
\includegraphics[width=0.95\textwidth]{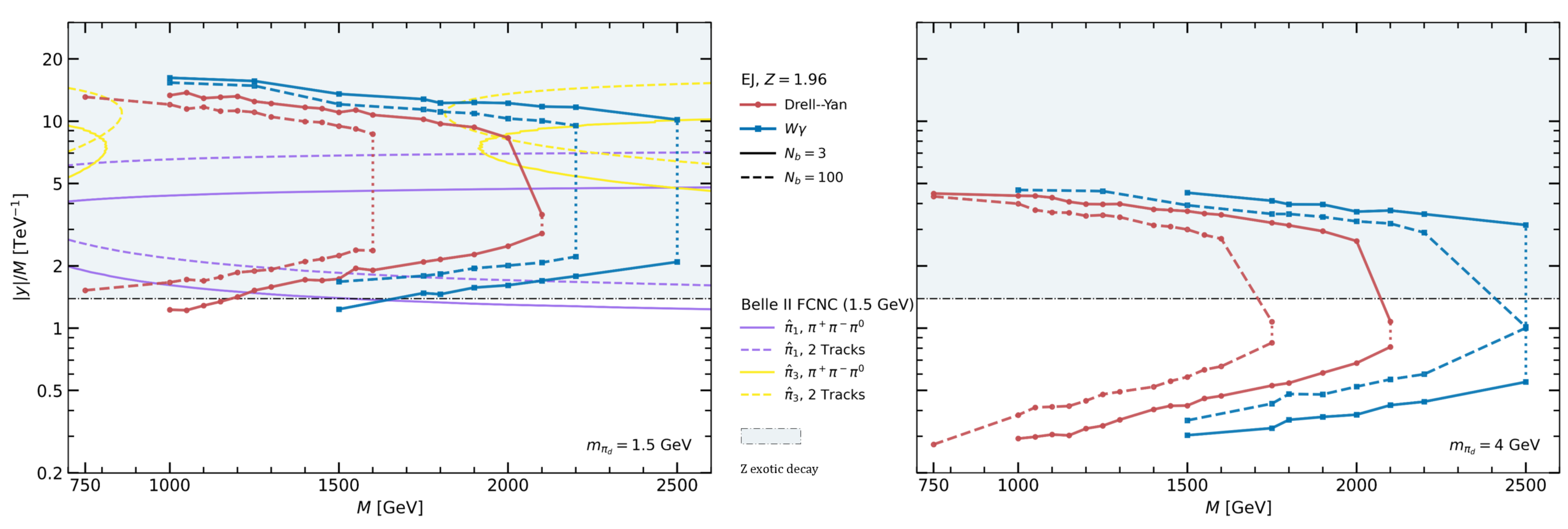}
\caption{Projected $Z=1.96$ sensitivity contours in the $(M,|y|/M)$ plane from the SVEJ search for Scenario~1 at the $14~\mathrm{TeV}$ HL-LHC ($\mathcal{L}=3000~\mathrm{fb}^{-1}$). The left and right panels correspond to $m_{\hat{\pi}}=1.5$ and $4~\mathrm{GeV}$, respectively. The red and blue curves represent DY and electroweak fusion production, respectively. Solid and dashed curves correspond to $b=3$ and $100$ expected background events, respectively. Vertical dotted lines connect the open endpoints of the sensitivity contours. The shaded region is excluded by the $Z$ boson exotic decay search. The projected Belle~II FCNC sensitivities are also shown for the $m_{\hat{\pi}}=1.5~\mathrm{GeV}$ benchmark.}
\label{fig:Scenario1-EJ}
\end{figure}

Figure~\ref{fig:Scenario1-EJ} presents the projected sensitivity contours for Scenario~1 in the $(M,|y|/M)$ plane. The scanned values of $c\tau_{\min}$ are translated into $|y|/M$ using the relations given in Sec.~\ref{sec:model}. The shaded region is already excluded by the $Z$ boson exotic decay search~\cite{Katz:2015zba}. The different dark pion masses, decay constants, and decay widths lead to distinct sensitivity regions for the $m_{\hat{\pi}}=1.5$ and $4~\mathrm{GeV}$ benchmarks. In particular, for $m_{\hat{\pi}}=4~\mathrm{GeV}$, the SVEJ search through electroweak fusion remains sensitive to parameter regions below the existing $Z$ boson exotic decay exclusion bound even at $M=2.5~\mathrm{TeV}$, the upper boundary of our mass scan.

%For Scenarios~2 and~3, only a subset of the benchmark configurations yields sufficient displaced activity within the tracker to achieve appreciable sensitivity, as shown in Fig.~\ref{fig:EJ_1}. In Scenario~2, the proper decay lengths are generally too long for the $m_{\hat{\pi}}=1.5~\mathrm{GeV}$ benchmark with $r=1$ and too short for the $4~\mathrm{GeV}$ benchmark with $r=100$. For $m_{\hat{\pi}}=1.5~\mathrm{GeV}$ and $r=100$, the highest simulated heavy fermion masses satisfying $Z>1.5$ for $b=3$ are $0.5~\mathrm{TeV}$ for DY production and $1~\mathrm{TeV}$ for the illustrative $W\gamma$ fusion estimate. For $m_{\hat{\pi}}=4~\mathrm{GeV}$ and $r=1$, both production mechanisms reach $M=1~\mathrm{TeV}$ under the same background assumption.

%In Scenario~3, the most favorable configuration corresponds to $m_{\hat{\pi}}=4~\mathrm{GeV}$ and $r=100$. In this case, $c\tau_{\max}=c\tau_{\hat{\pi}_2}$ is approximately independent of $M$, while the shorter-lived $\hat{\pi}_1$ and $\hat{\pi}_3$ can produce DVs within the tracker. The highest mass benchmarks satisfying $Z>1.5$ reach $2.0$ and $2.5~\mathrm{TeV}$ for DY and $W\gamma$ fusion production, respectively. However, as discussed in Sec.~\ref{sec:complementarity}, all the $4~\mathrm{GeV}$ benchmarks considered in Scenarios~2 and~3 are already excluded by constraints from undetected Higgs decays. We nevertheless retain these benchmarks to illustrate the dependence of the direct-search sensitivity on the dark pion decay properties and heavy fermion production mechanisms.

\subsection{Displaced shower signatures in the CMS muon system}
\label{sec:CSC_analysis_1}

We adopt the same CMS CSC detector simulation and cluster-level selection criteria as in Sec.~\ref{sec:CSC_analysis}, requiring at least one CSC cluster satisfying all selection requirements. For both DY and electroweak fusion production at the $14~\mathrm{TeV}$ HL-LHC with $\mathcal{L}=3000~\mathrm{fb}^{-1}$, we require either $p_T^{\mathrm{miss}}>140~\mathrm{GeV}$ or $H_T>900~\mathrm{GeV}$. 
%, where $H_T$ is the scalar sum of the transverse momenta of jets satisfying $p_T^j>30~\mathrm{GeV}$ and $|\eta_j|<2.4$.
Under the same optimistic background-free assumption as in Sec.~\ref{sec:CSC_analysis}, we determine the projected exclusion contours corresponding to $N_s=3$ for Scenario~1 and display benchmark points (BPs) satisfying $N_s>3$ for Scenarios~2 and 3.

\begin{figure}[h]
\centering
\includegraphics[width=0.95\textwidth]{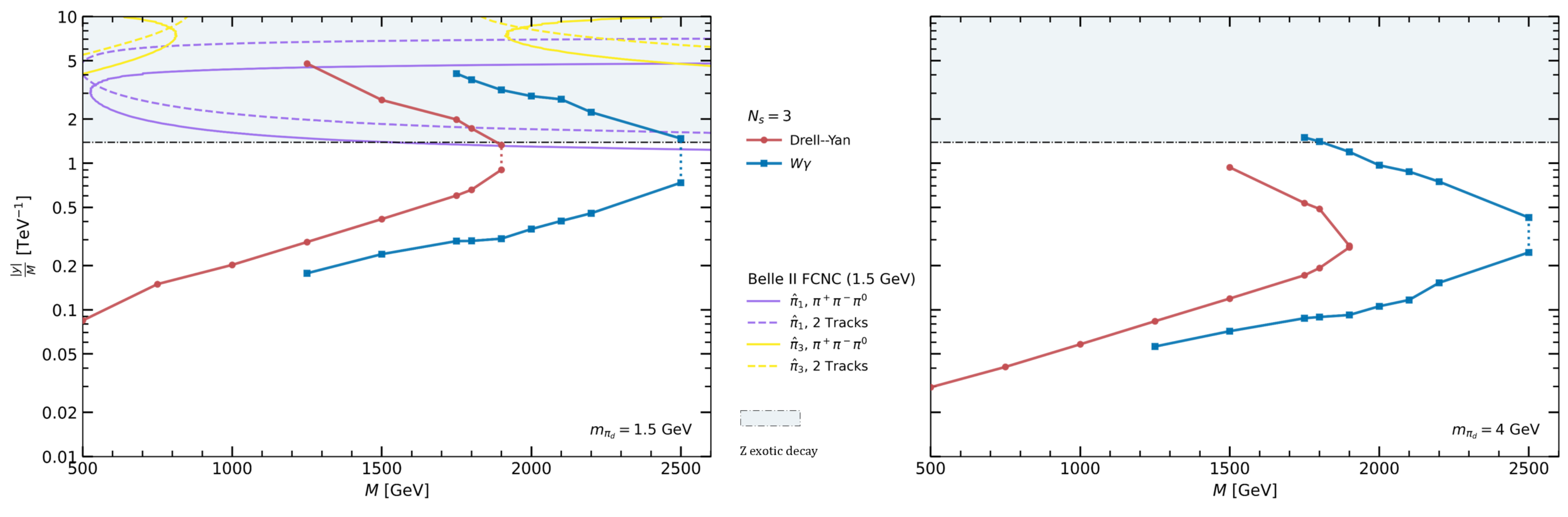}
\caption{Projected $N_s=3$ exclusion contours in the $(M,|y|/M)$ plane from the CMS CSC cluster search for Scenario~1 at the $14~\mathrm{TeV}$ HL-LHC ($\mathcal{L}=3000~\mathrm{fb}^{-1}$). The left and right panels correspond to $m_{\hat{\pi}}=1.5$ and $4~\mathrm{GeV}$, respectively. The red and blue curves represent DY and electroweak fusion production, respectively. Vertical dotted lines connect the open endpoints of the exclusion contours. The horizontal dash-dotted line indicates the existing $Z$ exotic decay constraint, $|y|/M<1.3890~\mathrm{TeV}^{-1}$, with the shaded region excluded. The projected Belle~II FCNC sensitivities are also shown for the $1.5~\mathrm{GeV}$ benchmark.}
\label{fig:Scenario1-CSC}
\end{figure}

Figure~\ref{fig:Scenario1-CSC} presents the projected CSC sensitivities for Scenario~1. For both dark pion mass benchmarks, DY production provides sensitivity to heavy fermion masses up to approximately $1.9~\mathrm{TeV}$, while electroweak fusion remains sensitive at $M=2.5~\mathrm{TeV}$, the upper boundary of our mass scan. Compared with the SVEJ search, the CSC cluster search extends the sensitivity towards smaller values of $|y|/M$, corresponding to longer dark pion proper decay lengths. This complementarity is particularly pronounced for $m_{\hat{\pi}}=4~\mathrm{GeV}$, where the CSC cluster search probes values of $|y|/M$ well below the existing bound of $Z$ boson exotic decays even at the largest heavy fermion mass considered.

%The results for Scenarios~2 and 3 are presented in Fig.~\ref{fig:CSC_1}. In Scenario~2, the highest simulated heavy fermion masses satisfying $N_s>3$ are $1.5$ and $2.0~\mathrm{TeV}$ for DY and $W\gamma$ fusion production, respectively. In Scenario~3, the corresponding masses are $1.0$ and $2.5~\mathrm{TeV}$, respectively, with the latter coinciding with the upper boundary of our mass scan. 

%As discussed in Sec.~\ref{sec:complementarity}, all the $m_{\hat{\pi}}=1.5~\mathrm{GeV}$ benchmarks considered in Scenarios~2 and 3 satisfy the existing constraints from $Z$ boson exotic decays and undetected Higgs boson decays. In contrast, all the $4~\mathrm{GeV}$ benchmarks are excluded by the undetected Higgs boson decay constraints, with those at $r=100$ and $M=500~\mathrm{GeV}$ additionally excluded by $Z$ boson exotic decays. Notably, for Scenario~3 with $m_{\hat{\pi}}=1.5~\mathrm{GeV}$ and $r=100$, the CSC cluster search through $W\gamma$ fusion remains sensitive at $M=2.5~\mathrm{TeV}$ even after accounting for both constraints. 

%The CSC search complements the EJ analysis by extending the sensitivity to longer dark pion proper decay lengths, for which a smaller fraction of dark pions decay within the inner tracker. The two search strategies therefore probe complementary regions of the benchmark parameter space.

\subsection{Displaced vertex signatures in far detectors}
\label{sec:FAR_analysis_1}

We adopt the same far-detector configurations, integrated luminosities, and decay-probability calculation procedure as in the $Z$-portal analysis described in Sec.~\ref{sec:FAR_analysis}. At $\sqrt{s}=14~\mathrm{TeV}$, we investigate the sensitivities of AL3X, ANUBIS, CODEX-b, and MATHUSLA to heavy fermion production through DY and electroweak fusion, comparing the requirements of at least one and at least two DVs within the same detector.

%Assuming negligible backgrounds, we denote the expected numbers of signal events satisfying $N_{\mathrm{DV}}\geq1$ and $N_{\mathrm{DV}}\geq2$ by $N_{s1}$ and $N_{s2}$, respectively. For Scenario~1, we determine the projected exclusion contours corresponding to $N_{s1,s2}=3$. For Scenarios~2 and 3, we display all BPs satisfying $N_{s1}>3$ or $N_{s2}>3$  for the respective selections, including those already excluded by existing experimental constraints.
Assuming negligible backgrounds, we denote by $N_{si}$ the expected number of signal events satisfying $N_{\mathrm{DV}}\geq i$, with $i=1,2$. For each selection, we determine the projected exclusion contour corresponding to $N_{si}=3$ for Scenario~1. For Scenarios~2 and~3, we present in Appendix~\ref{Scenario2 and Scenario3} all BPs satisfying $N_{si}>3$ for each selection separately, including those already excluded by existing experimental constraints.

\begin{figure}[h]
\centering
\includegraphics[width=0.9\textwidth]{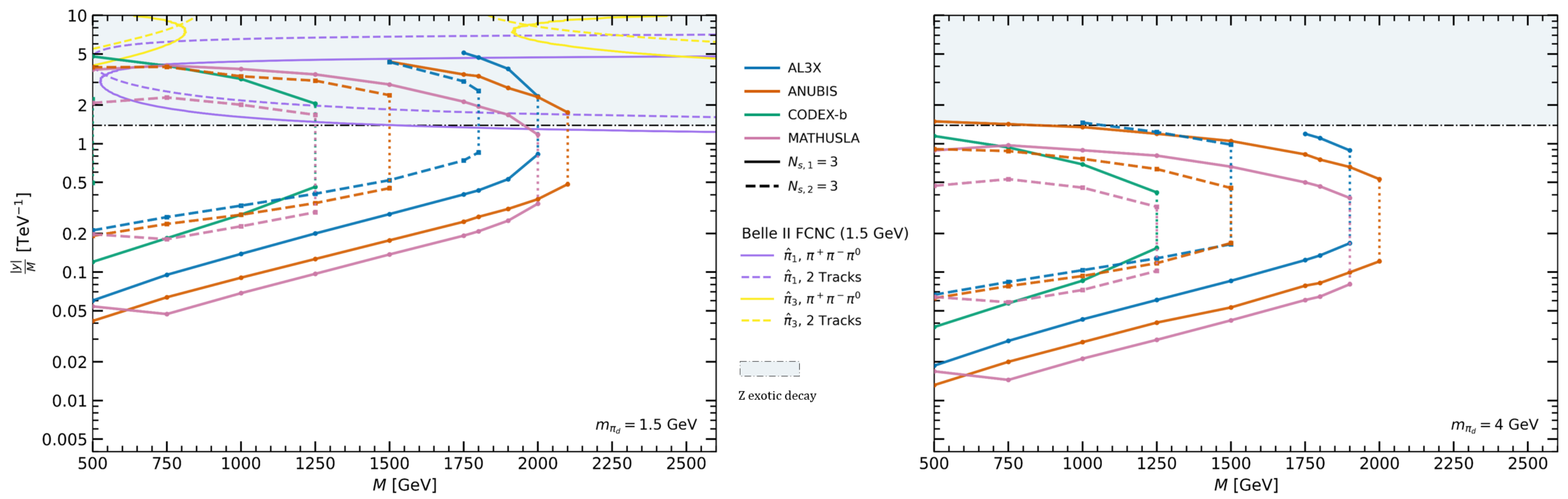}
\includegraphics[width=0.9\textwidth]{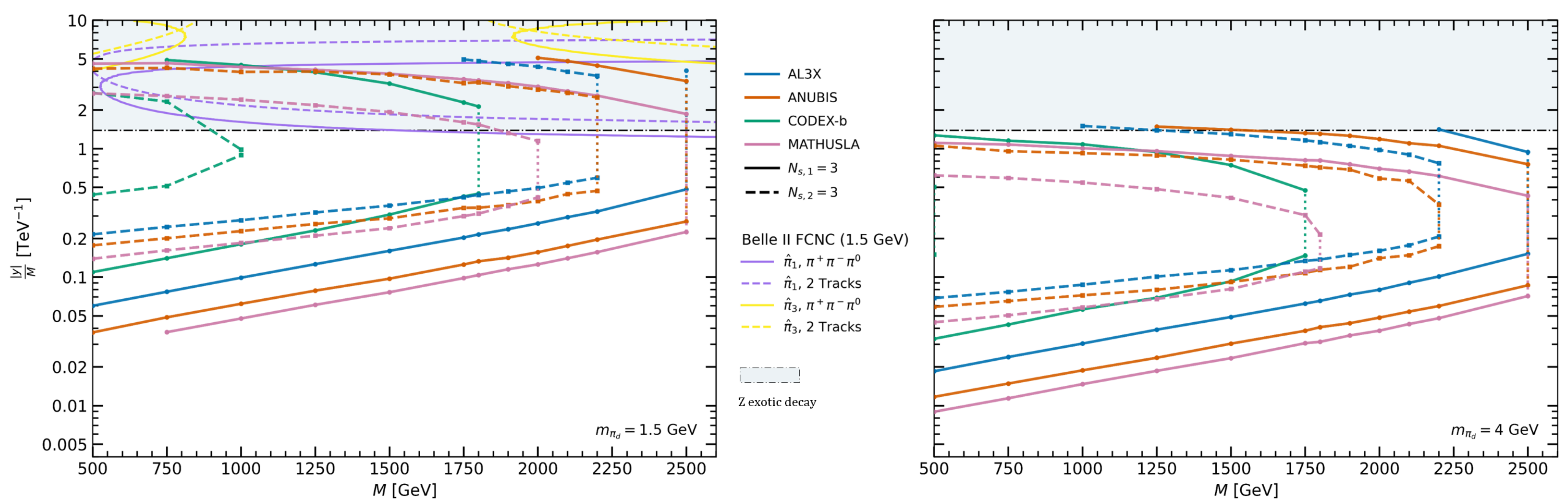}
\caption{Projected exclusion contours in the $(M,|y|/M)$ plane from the far-detector searches for Scenario~1 at $\sqrt{s}=14~\mathrm{TeV}$. The upper and lower rows correspond to DY and electroweak fusion production, while the left and right panels correspond to $m_{\hat{\pi}}=1.5$ and $4~\mathrm{GeV}$, respectively. The blue, orange, green, and pink curves represent AL3X, ANUBIS, CODEX-b, and MATHUSLA, respectively. Solid and dashed colored curves correspond to $N_{s1}=3$ and $N_{s2}=3$, respectively. Vertical dotted lines connect the open endpoints of the exclusion contours. The horizontal black dash-dotted lines indicate the existing $Z$ exotic decay constraint, $|y|/M<1.3890~\mathrm{TeV}^{-1}$, with the excluded regions shaded in light blue. The projected Belle~II FCNC sensitivities are also shown for the $1.5~\mathrm{GeV}$ benchmark.}
\label{fig:Scenario1-FAR}
\end{figure}

Figure~\ref{fig:Scenario1-FAR} shows the projected sensitivities for Scenario~1. The different detector geometries and locations lead to complementary coverage of the parameter space. AL3X retains sensitivity to relatively short dark pion lifetimes owing to its proximity to the IP, while ANUBIS and MATHUSLA extend the sensitivity towards longer lifetimes and smaller values of $|y|/M$. CODEX-b has a comparatively smaller heavy fermion mass reach for the benchmarks considered here. 

With the single-DV requirement, the sensitivity of DY production extends to $M\simeq2~\mathrm{TeV}$, while AL3X, ANUBIS, and MATHUSLA retain sensitivity through electroweak fusion up to $M=2.5~\mathrm{TeV}$, the upper boundary of our mass scan. Requiring at least two DVs reduces the signal acceptance, although AL3X and ANUBIS can still probe masses up to approximately $2.2~\mathrm{TeV}$ through electroweak fusion. In particular, for $m_{\hat{\pi}}=4~\mathrm{GeV}$, MATHUSLA can probe $|y|/M\sim\mathcal{O}(10^{-1})~\mathrm{TeV}^{-1}$ at $M=2.5~\mathrm{TeV}$ with the single-DV requirement, well below the existing exclusion bound of $Z$ boson exotic decays.

%Figures~\ref{fig:FAR-Scenario2} and \ref{fig:FAR-Scenario3} present the results for Scenarios~2 and 3, respectively. In both scenarios, the highest heavy fermion masses with more than three expected signal events in at least one far detector are $2.0$ and $2.5~\mathrm{TeV}$ for DY and $W\gamma$ fusion production, respectively, with the single-DV requirement. With the double-DV requirement, the corresponding masses decrease to $1.5$ and $2.0~\mathrm{TeV}$, respectively. The far detectors also retain sensitivity to benchmark configurations with very long dark pion proper decay lengths, for which the probability of decay inside the main detectors is suppressed.

%As discussed in Sec.~\ref{sec:complementarity}, all the $4~\mathrm{GeV}$ benchmarks considered in Scenarios~2 and 3 are already excluded by constraints from undetected Higgs boson decays, with those at $r=100$ and $M=500~\mathrm{GeV}$ additionally excluded by the $Z$ exotic decay constraint. All the $1.5~\mathrm{GeV}$ benchmarks satisfy both constraints. In particular, for $m_{\hat{\pi}}=1.5~\mathrm{GeV}$ and $r=100$, the single-DV search through $W\gamma$ fusion yields $N_{s1}>3$ at $M=2.5~\mathrm{TeV}$ in at least one far detector for both scenarios. For the benchmarks considered here, the far-detector searches complement the SVEJ and CSC cluster analyses by extending the sensitivity to longer dark pion lifetimes and weaker portal couplings. 

\section{Combined constraints and complementarity}
\label{sec:complementarity}

\subsection{Existing constraints and complementary probes}
\label{sec:Constraints}

\begin{itemize}

\item \textbf{Constraints from Higgs and $Z$ boson decays}

We consider the constraints from Higgs and $Z$ boson exotic decays. Neglecting the dark quark masses, the corresponding partial decay widths are given by
\begin{align}
\Gamma(Z\to\bar{\psi}'\psi')
&\simeq
\frac{N_c^d g_Z^2 m_Z}{96\pi}
\operatorname{Tr}\left(A^2+\widetilde{A}^2\right),
\\
\Gamma(h\to\bar{\psi}'\psi')
&\simeq
\frac{N_c^d m_h}{8\pi}
\operatorname{Tr}(BB^\dagger),
\end{align}
where $N_c^d=3$ is the number of dark colors, and the coupling matrices $A$, $\widetilde{A}$, and $B$ are defined in Sec.~\ref{sec:model}. For the benchmarks in Sec.~\ref{sec:model}, the $Z$ boson exotic decay widths scale as $(y/M)^4$ in Scenario~1 and $(\sqrt{y\widetilde{y}}/M)^4$ in Scenarios~2 and 3 for fixed $r$. In the latter two scenarios, the Higgs boson exotic decay widths scale as $(y\widetilde{y}/M)^2$ and are independent of $r$ at leading order. In Scenario~1, the leading dimension-five Higgs portal interaction vanishes due to $\widetilde{Y}=0$.

%Assuming that Higgs boson decays into dark quarks contribute negligibly to the SM Higgs signal categories, 
We treat Higgs boson decays into dark quarks as undetected exotic decays and impose the $95\%$ C.L. upper limit $\mathrm{BR}_{\mathrm{UND}}(h)<0.16$~\cite{deBlas:2019rxi,CMS:2022dwd}, taking the total Higgs decay width to be the sum of its SM value and the partial width for decays into dark quarks.
%approximating the total Higgs decay width by its SM value. 
Following Ref.~\cite{Katz:2015zba}, we compare the measured $Z$ boson width, $\Gamma_Z^{\mathrm{exp}}=2.4955\pm0.0023~\mathrm{GeV}$, with the indirect electroweak fit prediction, $\Gamma_Z^{\mathrm{SM,ind}}=2.4944\pm0.0006~\mathrm{GeV}$ (Table~10.5 of Ref.~\cite{PDG:2026}), and adopt the approximate $2\sigma$ upper bounds
\begin{equation}
\Delta\Gamma_Z^{\mathrm{exo}}<5.8~\mathrm{MeV},
\qquad
\mathcal{B}_Z\equiv\mathrm{BR}(Z\to\psi'\bar{\psi}')\lesssim2.3\times10^{-3}.
\label{eq:Z_exotic_BR}
\end{equation}
Neglecting other new physics contributions to electroweak observables, this constraint is independent of the subsequent dark pion decay modes and proper decay lengths. The excluded regions are indicated by the orange shaded areas in Figs.~\ref{fig:EJ}--\ref{fig:CODEX-b} and the light-blue shaded areas in Figs.~\ref{fig:Scenario1-EJ}, \ref{fig:Scenario1-CSC}, and \ref{fig:Scenario1-FAR}.

Saturating these bounds, we obtain the upper limits on the relevant coupling-to-mass ratios. For Higgs boson exotic decays, the upper limits on $y\widetilde{y}/M$ are $0.02379~\mathrm{TeV}^{-1}$ and $0.0103~\mathrm{TeV}^{-1}$ for Scenarios~2 and 3, respectively. For $Z$ boson exotic decays, the upper limit on $|y|/M$ is $1.3890~\mathrm{TeV}^{-1}$ for Scenario~1, while those on $\sqrt{y\widetilde{y}}/M$ are $1.1561$ ($0.1887$) and $1.0516$ ($0.1360$) $\mathrm{TeV}^{-1}$ for Scenarios~2 and 3, respectively, with $r=1$ ($r=100$).

\item \textbf{Constraints from FCNC $B^{\pm}\to K^{\pm}\hat{\pi}$ decays}

%For Scenario~1, we consider the flavor-changing neutral current (FCNC) decays $B^{\pm}\to K^{\pm}\hat{\pi}_b$ ($b=1,3$), induced by one-loop electroweak penguin and box diagrams~\cite{Cheng:2021kjg}, which provide complementary probes of light and long-lived dark pions.

The flavor-changing neutral current (FCNC) decays $B^{\pm}\to K^{\pm}\hat{\pi}_b$ ($b=1,3$), induced by one-loop electroweak penguin and box diagrams~\cite{Cheng:2021kjg}, provide complementary probes of light and long-lived dark pions. Since we perform a scan over the dark pion proper decay length $c\tau$ only for Scenario~1, we restrict our analysis of these constraints to this scenario to facilitate a direct comparison with our projected sensitivities.

To retain the dependence on the individual heavy fermion masses, we introduce the effective FCNC coupling scale $f_a^{(b)\prime}$, defined by
\begin{equation}
\frac{1}{f_a^{(b)\prime}}
=
\frac{\hat{f}_\pi}{2v^2}
\operatorname{Tr}
\left[
\sigma_b\left(A_{\mathrm{eff}}-\widetilde{A}_{\mathrm{eff}}\right)
\right],
\label{eq:FCNC_fa}
\end{equation}
where
\begin{align}
A_{\mathrm{eff}}
&=
\frac{v^2}{2}U_R^\dagger Y^\dagger\mathcal{D}YU_R,
\\
\widetilde{A}_{\mathrm{eff}}
&=
\frac{v^2}{2}U_L^\dagger\widetilde{Y}^\dagger\mathcal{D}\widetilde{Y}U_L,
\end{align}
with $\mathcal{D}=\operatorname{diag}(D_1/M_1^2,D_2/M_2^2)$. In the top-quark dominance approximation, we evaluate $D_k=\overline{D}(x_t,0;z_k)$ using the large-$z_k$ approximation in Eq.~(5.2) of Ref.~\cite{Cheng:2021kjg}, where $x_t=m_t^2/m_W^2$ and $z_k=M_k^2/m_W^2$. These mass-dependent loop functions distinguish $f_a^{(b)\prime}$ from the effective decay constant $f_a^{(b)}$ governing dark pion decays.

For Scenario~1, $\widetilde{A}_{\mathrm{eff}}=0$, and we evaluate $A_{\mathrm{eff}}=(v^2/2)Y^\dagger\mathcal{D}Y$ in the original flavor basis using the generators $\sigma'_b$ defined in Sec.~\ref{sec:model}, with $M_1=3M/2$ and $M_2=M$. 
For $m_{\hat{\pi}}=1.5~\mathrm{GeV}$, we approximate the scalar form factor by $f_0^{B\to K}(m_{\hat{\pi}}^2)\simeq f_0^{B\to K}(0)\simeq0.27$~\cite{Cheng:2021kjg}. With the loop functions absorbed into $f_a^{(b)\prime}$, the corresponding branching ratios are
\begin{equation}
\mathrm{BR}(B^{\pm}\to K^{\pm}\hat{\pi}_b)
=
\left(5.9065\times10^3~\mathrm{GeV}^2\right)
\lambda_{K\hat{\pi}}^{1/2}
\left|\frac{1}{f_a^{(b)\prime}}\right|^2,
\qquad b=1,3,
\label{eq:FCNC_BR}
\end{equation}
where the dimensionless two-body phase-space function is
\begin{equation}
\lambda_{K\hat{\pi}}=
\left[1-\frac{(m_K+m_{\hat{\pi}})^2}{m_B^2}\right]
\left[1-\frac{(m_K-m_{\hat{\pi}})^2}{m_B^2}\right].
\end{equation}

We adopt the projected Belle~II sensitivities to $\mathrm{BR}(B^{\pm}\to K^{\pm}\hat{\pi}_b)\times\mathrm{BR}(\hat{\pi}_b\to X_{\mathrm{sig}})$ at an integrated luminosity of $50~\mathrm{ab}^{-1}$ from Fig.~17 of Ref.~\cite{Cheng:2024aco}. For the $\pi^+\pi^-\pi^0$ final state and the two-track selection corresponding to $\mu^+\mu^-$, we adopt branching fractions of $0.7875$ and $0.0238$, respectively.

For fixed heavy fermion and dark pion masses and a fixed dark pion decay constant, both $\mathrm{BR}(B^{\pm}\to K^{\pm}\hat{\pi}_b)$ and $\mathcal{B}_Z$ scale as $(y/M)^4$, allowing us to translate the Belle~II projections into the phenomenological $(c\tau_{\min},\mathcal{B}_Z)$ plane. The underlying model further correlates the dark pion lifetimes with $\mathcal{B}_Z$ through their common dependence on $y/M$. We evaluate the FCNC production and decay of $\hat{\pi}_1$ and $\hat{\pi}_3$ separately, adopting
\begin{equation}
c\tau_{\hat{\pi}_1}=c\tau_{\min},
\qquad
c\tau_{\hat{\pi}_3}=36c\tau_{\min}.
\label{eq:FCNC_lifetime_mapping}
\end{equation}
The resulting Belle~II sensitivity contours are shown in the upper-left panels of Figs.~\ref{fig:EJ}--\ref{fig:CODEX-b}. For $M=1~\mathrm{TeV}$ ($2~\mathrm{TeV}$), the light blue (purple) and orange (green) contours correspond to the $\pi^+\pi^-\pi^0$ final state and the two-track selection, respectively. Solid and dashed contours represent $\hat{\pi}_1$ and $\hat{\pi}_3$, respectively. The enclosed regions are accessible to the corresponding Belle~II searches.

The corresponding Belle~II sensitivities in the $(M,|y|/M)$ plane are shown in the left panels of Figs.~\ref{fig:Scenario1-EJ}, \ref{fig:Scenario1-CSC}, and \ref{fig:Scenario1-FAR}. The purple and yellow contours correspond to $\hat{\pi}_1$ and $\hat{\pi}_3$, while solid and dashed contours represent the $\pi^+\pi^-\pi^0$ final state and the two-track selection, respectively. The enclosed regions are accessible to the corresponding Belle~II searches.

\item \textbf{Constraints from the CMS displaced-dimuon search}

For Scenario~2 with $m_{\hat{\pi}}=1.5~\mathrm{GeV}$, we adopt the $95\%$ C.L. limits on $Z$-initiated dark showers obtained from the recast of the CMS Run~2 displaced-dimuon search, as presented in the top-left panel of Fig.~7 of Ref.~\cite{Cheng:2024aco}. Assuming equal production fractions for the three dark pion species and comparable dark pion multiplicities and kinematic distributions to those in Ref.~\cite{Cheng:2024aco}, the expected single-DV signal yield is reduced by a factor of three since only $\hat{\pi}^0$ is unstable. In the low-efficiency limit, the corresponding upper bound on $\mathcal{B}_Z$ is approximately given by
\begin{equation}
\mathcal{B}_Z^{95}
\simeq
\frac{3L_{\mathrm{CMS}}(c\tau_{\min})}
{\mathrm{BR}(\hat{\pi}^0\to\mu^+\mu^-)},
\label{eq:CMS_dimuon_rescaling}
\end{equation}
where $L_{\mathrm{CMS}}$ denotes the reported upper limit on $\mathrm{BR}(Z\to\psi'\bar{\psi}')\times\mathrm{BR}(\hat{\pi}\to\mu^+\mu^-)$ and $c\tau_{\min}=c\tau_{\hat{\pi}^0}$. The resulting exclusion curves are shown in blue in the Scenario~2 panels of Figs.~\ref{fig:EJ}--\ref{fig:CODEX-b}.

\item \textbf{Electroweak precision tests (EWPT)}

Electroweak precision measurements provide additional constraints on heavy $SU(2)_L$-doublet fermions through their contributions to the oblique parameters $S$, $T$, and $U$~\cite{Cheng:2021kjg,Peskin:1991sw,Albergaria:2023nby}. In particular, Yukawa interactions can induce mass splittings between the charged and neutral components of the heavy fermion doublets after EWSB, thereby breaking custodial symmetry and contributing to the $T$ parameter.

Ref.~\cite{Cheng:2024aco} shows that, in a simplified heavy doublet fermion mediation model with $\widetilde{Y}=0$, the contribution to $S$ can be parametrically suppressed relative to that of $T$ for sufficiently large dark Yukawa couplings, $Y\gtrsim1$. A dedicated evaluation of the EWPT constraints for the three benchmark scenarios is beyond the scope of this work. These constraints are therefore not imposed in our numerical analysis.

\end{itemize} 

\subsection{Complementarity among different detector signatures}
\label{sec:detector_complementarity}

The different detector geometries and reconstruction requirements of the SVEJ, CSC cluster, and LLPs in far-detector searches lead to complementary and partially overlapping sensitivity regions in the $(c\tau_{\min},\mathcal{B}_Z)$ plane, as shown in Figs.~\ref{fig:EJ}--\ref{fig:CODEX-b}. The extent of this overlap depends strongly on the dark pion lifetime hierarchies.

In Scenario~1, for example, $c\tau_{\min}=25~\mathrm{mm}$ corresponds to $c\tau_{\hat{\pi}_1}=25~\mathrm{mm}$ and $c\tau_{\hat{\pi}_3}=900~\mathrm{mm}$. While $\hat{\pi}_1$ can produce displaced tracks within the inner tracker, a fraction of $\hat{\pi}_3$ can reach the CMS muon system or the far detectors. A more pronounced separation of lifetime scales occurs in Scenario~3 with $m_{\hat{\pi}}=1.5~\mathrm{GeV}$ and $r=100$, where $c\tau_{\min}=1~\mathrm{mm}$ corresponds to $c\tau_{\hat{\pi}_2}\simeq76~\mathrm{m}$. Consequently, different dark pion species originating from the same dark shower can produce observable signatures in widely separated detector regions.

The complementarity can also be illustrated by comparing the projected sensitivities at a fixed proper decay length. In Scenario~2, at $c\tau_{\min}=100~\mathrm{mm}$, the projected upper limit on $\mathcal{B}_Z$ from the SVEJ search is approximately $6\times10^{-5}$, while the CSC cluster search at the $14~\mathrm{TeV}$ HL-LHC reaches the $10^{-7}$ level under the background-free assumption. At the same proper decay length, the single-DV AL3X search reaches a few times $10^{-9}$. These results illustrate the additional sensitivity provided by displaced decays beyond the inner tracker. 

For scenarios with multiple unstable dark pion species, the relative contributions of the different species to the far-detector signal vary with $c\tau_{\min}$. At small $c\tau_{\min}$, the signal can be dominated by the longer-lived species. As $c\tau_{\min}$ increases, these particles increasingly escape the detector volume, while the shorter-lived species contribute more substantially. This interplay broadens the lifetime coverage and can account for the non-monotonic behavior observed in several far-detector sensitivity curves, particularly for the double-DV requirement.

The difference between the single-DV and double-DV sensitivities also depends on the detector geometry. The relatively large geometrical acceptance of AL3X increases the probability of observing multiple displaced decays within the same event, reducing the sensitivity gap between the two selections. In the long-lifetime limit, the decay probabilities discussed in Sec.~\ref{sec:FAR_analysis} imply that, for fixed lifetime ratios, the single-DV and double-DV signal acceptances scale approximately as $(c\tau_{\min})^{-1}$ and $(c\tau_{\min})^{-2}$, respectively, explaining the more rapid deterioration of the double-DV sensitivity at large $c\tau_{\min}$.

\subsection{Complementarity between $Z$-portal and direct heavy-fermion searches}
\label{sec:production_complementarity}

The $Z$-portal and direct heavy-fermion searches probe different combinations of the underlying model parameters. The production rate of $Z$-initiated dark showers depends on both the dark Yukawa couplings and the heavy fermion mass scale. Direct heavy fermion production proceeds through electroweak gauge interactions, with cross sections approximately independent of the Yukawa couplings in the small-mixing limit. The Yukawa couplings nevertheless affect the subsequent decays and hence the signal acceptance.

In Scenario~1, for fixed $m_{\hat{\pi}}$ and $\hat f_\pi$, the $Z$ boson exotic decay branching fraction and dark pion proper decay lengths satisfy $\mathcal{B}_Z\propto(|y|/M)^4$ and $c\tau_{\hat{\pi}_b}\propto(|y|/M)^{-4}$ for $b=1,3$, leading to
\begin{equation}
\mathcal{B}_Z\,c\tau_{\min}\simeq\mathrm{constant}.
\label{eq:BR_ctau_correlation}
\end{equation}
This correlation is important when interpreting the phenomenological lifetime scans in Sec.~\ref{sec:Zportal} within the underlying model. At fixed $M$, decreasing $|y|$ simultaneously increases the dark pion proper decay lengths and suppresses the production rate of $Z$-initiated dark showers. Direct heavy fermion production avoids this additional suppression of the production rate.

The impact of this difference can be understood in the dark pion long-lifetime limit. When the mean laboratory decay lengths of unstable dark pions are much larger than the distances to the outer boundary of the detector, the decay probability in Eq.~\eqref{eq:far_decay_probability} scales approximately as $(c\tau_{\hat{\pi}_b})^{-1}\propto(|y|/M)^4$. For the single-DV far-detector searches, assuming prompt heavy fermion decays and approximately unchanged dark shower kinematics, the expected signal yields at fixed $M$ therefore scale as $N_s^Z\propto(|y|/M)^8$ and $N_s^{\mathrm{direct}}\propto(|y|/M)^4$, respectively. Consequently, the signal yield from direct production decreases less rapidly with decreasing portal coupling in this regime. Conversely, at fixed $|y|/M$, both $\mathcal{B}_Z$ and the dark pion proper decay lengths remain approximately unchanged as $M$ varies, whereas the direct heavy fermion production cross sections depend strongly on $M$ through the production threshold and the parton luminosities. 

This complementarity can be illustrated using the benchmark $m_{\hat{\pi}}=4~\mathrm{GeV}$ and $|y|/M=0.4~\mathrm{TeV}^{-1}$. Using the relations in Sec.~\ref{sec:model} and the normalization given in Sec.~\ref{sec:complementarity}, these parameters correspond to $\mathcal{B}_Z\simeq1.6\times10^{-5}$ and $c\tau_{\min}\simeq200~\mathrm{mm}$. At this proper decay length, the $Z$-initiated SVEJ search reaches a projected branching fraction limit of approximately $6\times10^{-5}$ (Fig.~\ref{fig:EJ}). As shown in Fig.~\ref{fig:Scenario1-EJ}, under the background hypothesis of $b=3$, the direct SVEJ search through DY production is sensitive to this coupling-to-mass ratio at $M=1~\mathrm{TeV}$, while the corresponding point at $M=2~\mathrm{TeV}$ lies outside its projected sensitivity region. This example illustrates the additional sensitivity of direct searches to the heavy fermion mass scale, even for benchmarks with the same predicted $\mathcal{B}_Z$ and dark pion lifetimes. Both BPs remain within the projected sensitivities of the $Z$-initiated CSC cluster and single-DV AL3X searches under the assumptions adopted in this work (Figs.~\ref{fig:CSC} and \ref{fig:AL3X}).

For our illustrative electroweak fusion estimate at $M=2~\mathrm{TeV}$ and $m_{\hat{\pi}}=4~\mathrm{GeV}$, the lower boundary of the SVEJ sensitivity region reaches $|y|/M\simeq0.4~\mathrm{TeV}^{-1}$ for $b=3$. The corresponding direct CSC cluster search reaches approximately $0.1~\mathrm{TeV}^{-1}$, while the most sensitive single-DV far-detector searches extend the coverage to a few times $10^{-2}~\mathrm{TeV}^{-1}$ (Figs.~\ref{fig:Scenario1-CSC} and \ref{fig:Scenario1-FAR}).

In Scenarios~2 and 3, the dark pion mass relations in Sec.~\ref{sec:model} imply
\begin{equation}
\frac{y\widetilde{y}}{M}\simeq
\begin{cases}
\displaystyle\frac{m_{\hat{\pi}}^2}{3\pi\hat f_\pi v^2}, & \mathrm{Scenario~2},\\[1em]
\displaystyle\frac{m_{\hat{\pi}}^2}{6.8\pi\hat f_\pi v^2}, & \mathrm{Scenario~3}.
\end{cases}
\label{eq:combined_mass_relation}
\end{equation}
Consequently, for fixed $m_{\hat{\pi}}$, $\hat f_\pi$, and $r$, the exotic decay widths exhibit different dependences on $M$,
\begin{equation}
\Gamma(Z\to\psi'\bar{\psi}')\propto M^{-2},
\qquad
\Gamma(h\to\psi'\bar{\psi}')\propto M^0.
\label{eq:combined_width_scaling}
\end{equation}
The $Z$ boson exotic decay constraint therefore becomes more restrictive at smaller $M$, while the Higgs boson decay constraint restricts the combination $m_{\hat{\pi}}^2/\hat f_\pi$ independently of $M$ and $r$ at leading order. 

Under the benchmark assumption $\hat f_\pi=m_q=m_{\hat{\pi}}/\sqrt{8\pi}$, the $m_{\hat{\pi}}=4~\mathrm{GeV}$ benchmarks yield $y\widetilde{y}/M\simeq0.0352$ and $0.0155~\mathrm{TeV}^{-1}$ for Scenarios~2 and 3, respectively, exceeding the corresponding Higgs boson undetected decay bounds in Sec.~\ref{sec:complementarity}. This explains their exclusion throughout the heavy fermion mass scan. For $m_{\hat{\pi}}=1.5~\mathrm{GeV}$, the corresponding values of $0.0132$ and $0.0058~\mathrm{TeV}^{-1}$ satisfy both the Higgs boson undetected decay bounds.

The same parameter correlations also affect the relative sensitivities of different detector systems. In Scenario~2, increasing $r$ from $1$ to $100$ enhances the $Z$-mediated dark pion decay rate, improving the SVEJ sensitivity for suitable heavy fermion masses. In Scenario~3, for fixed $m_{\hat{\pi}}$, $\hat f_\pi$, and $r$, the proper decay lengths of the two $CP$-odd dark pions increase approximately as $M^2$, while that of the $CP$-even dark pion remains independent of $M$ at leading order. These distinct mass dependences allow the SVEJ, CSC cluster, and LLPs in far-detector searches to probe complementary regions of the underlying model parameter space. 

\section{Conclusions}
\label{sec:conclusion}

We have investigated dark showers originating from $Z$ boson exotic decays and the decays of directly produced heavy vectorlike $SU(2)_L$-doublet fermions in a QCD-like dark sector. Three benchmark scenarios with dark pion masses of $1.5$ and $4~\mathrm{GeV}$ are considered, exploring a variety of visible decay channels, including exclusive hadronic final states, $c\bar{c}$, and $\tau^+\tau^-$.

For $Z$-initiated dark showers, hierarchical dark pion lifetimes allow the tracker, muon system, and far detectors to probe overlapping ranges of $c\tau_{\min}$. At $\sqrt{s}=14~\mathrm{TeV}$, the projected sensitivities to $\mathcal{B}_Z$ reach a few times $10^{-5}$ for the SVEJ search, a few times $10^{-8}$ for the CSC cluster search, and $\mathcal{O}(10^{-9})$ for AL3X in their respective optimal lifetime regions. The latter two projections assume negligible backgrounds. 
%{\color{red}{\st{The AL3X result further assumes at least one DV and unit vertex reconstruction efficiency within the fiducial volume.}} (I don't fully understand this sentence.)}
%{\color{orange}(This sentence clarifies the specific assumptions underlying AL3X's projected sensitivity of $\mathcal{O}(10^{-9})$.)}

For direct heavy-fermion searches, we develop a dynamic-cone reconstruction strategy that uses the angular distribution of multiple DVs to determine the axis and cone radius of each SVEJ. We consider conventional DY production and provide illustrative estimates of the electroweak fusion contributions. For Scenario~1 with $m_{\hat{\pi}}=4~\mathrm{GeV}$, we evaluate the sensitivities of the CSC cluster and LLPs in far-detector searches using our electroweak fusion setup. At $M=2.5~\mathrm{TeV}$, the upper limit of our mass scan, these searches are projected to probe values of $|y|/M$ well below the existing bound from $Z$ boson exotic decays. In particular, the single-DV search at MATHUSLA can probe values of $|y|/M$ of order $10^{-1}~\mathrm{TeV}^{-1}$ at this mass. 

In Scenarios~2 and~3, under the benchmark assumption $\hat f_\pi=m_{\hat{\pi}}/\sqrt{8\pi}$, all the $4~\mathrm{GeV}$ benchmarks considered here are excluded by the undetected Higgs boson decay constraint, whereas the $1.5~\mathrm{GeV}$ benchmarks satisfy both the Higgs and $Z$ bosons exotic decay constraints. For $m_{\hat{\pi}}=1.5~\mathrm{GeV}$ and $r=100$, our electroweak fusion estimates yield more than three expected signal events in at least one far detector at $M=2.5~\mathrm{TeV}$ in both scenarios with the single-DV requirement. The CSC cluster search also retains sensitivity at this mass in Scenario~3.

The complementarity between the two production mechanisms is particularly transparent in Scenario~1, where $\mathcal{B}_Z c\tau_{\min}\simeq\mathrm{constant}$ for fixed $m_{\hat{\pi}}$ and $\hat f_\pi$. Direct heavy-fermion searches provide complementary sensitivity to weak portal couplings and long-lived dark pions, while retaining a strong dependence on the heavy fermion mass scale even for a fixed coupling-to-mass ratio. Together with the complementary lifetime coverage of the different detector systems, these searches offer a means of probing both the low-energy phenomenology of dark showers and their underlying electroweak mediators. Since similar dark sectors arise in some approaches to the electroweak hierarchy problem, including models of neutral naturalness and cosmological relaxation, these searches may also probe new strong dynamics motivated by Higgs naturalness.
%~\cite{Cheng:2021kjg}. A quantitative investigation of electroweak precision constraints for the three benchmark scenarios is left for future work.

%%%%%%%%%%%%%%%%%%%%%%%%%%%%%%%%%%%%%%%%%%%%%
\section*{Acknowledgments}
%%%%%%%%%%%%%%%%%%%%%%%%%%%%%%%%%%%%%%%%%%%%%
We thank Xu-Hui Jiang, Lingfeng Li, and Jackson Carl Burzynski for helpful discussions. C.T.L. and W.Y.C. are supported by the National Natural Science Foundation of China (NNSFC) under grants No.~12335005, No.~12575118, and the Special funds for postdoctoral overseas recruitment, Ministry of Education of China. 

\appendix
\section{Results for Scenarios 2 and 3 in Sec.~\ref{sec:EWportal}}
\label{Scenario2 and Scenario3}

\begin{figure}[h]
\centering
\includegraphics[width=0.46\textwidth]{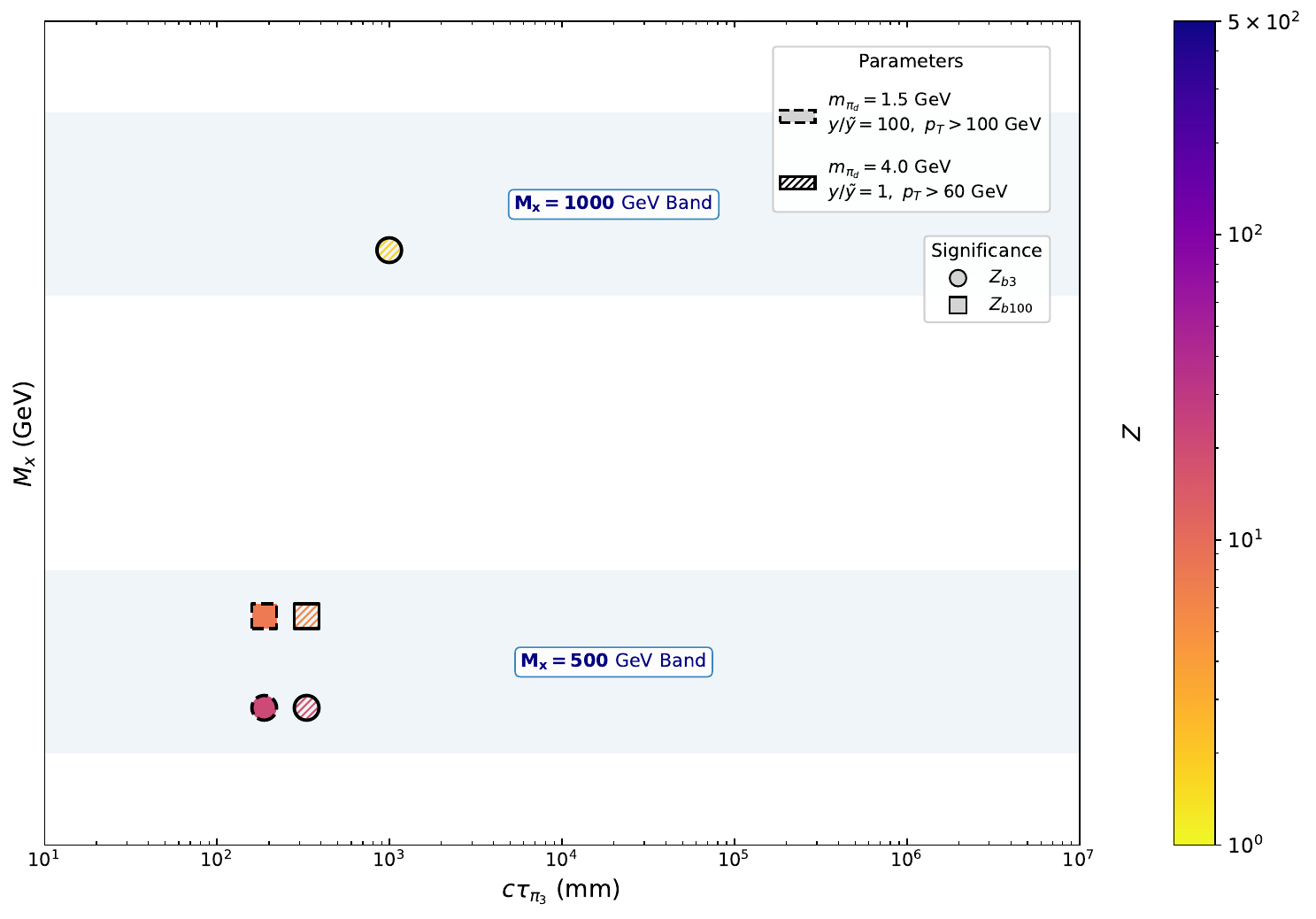}
\includegraphics[width=0.46\textwidth]{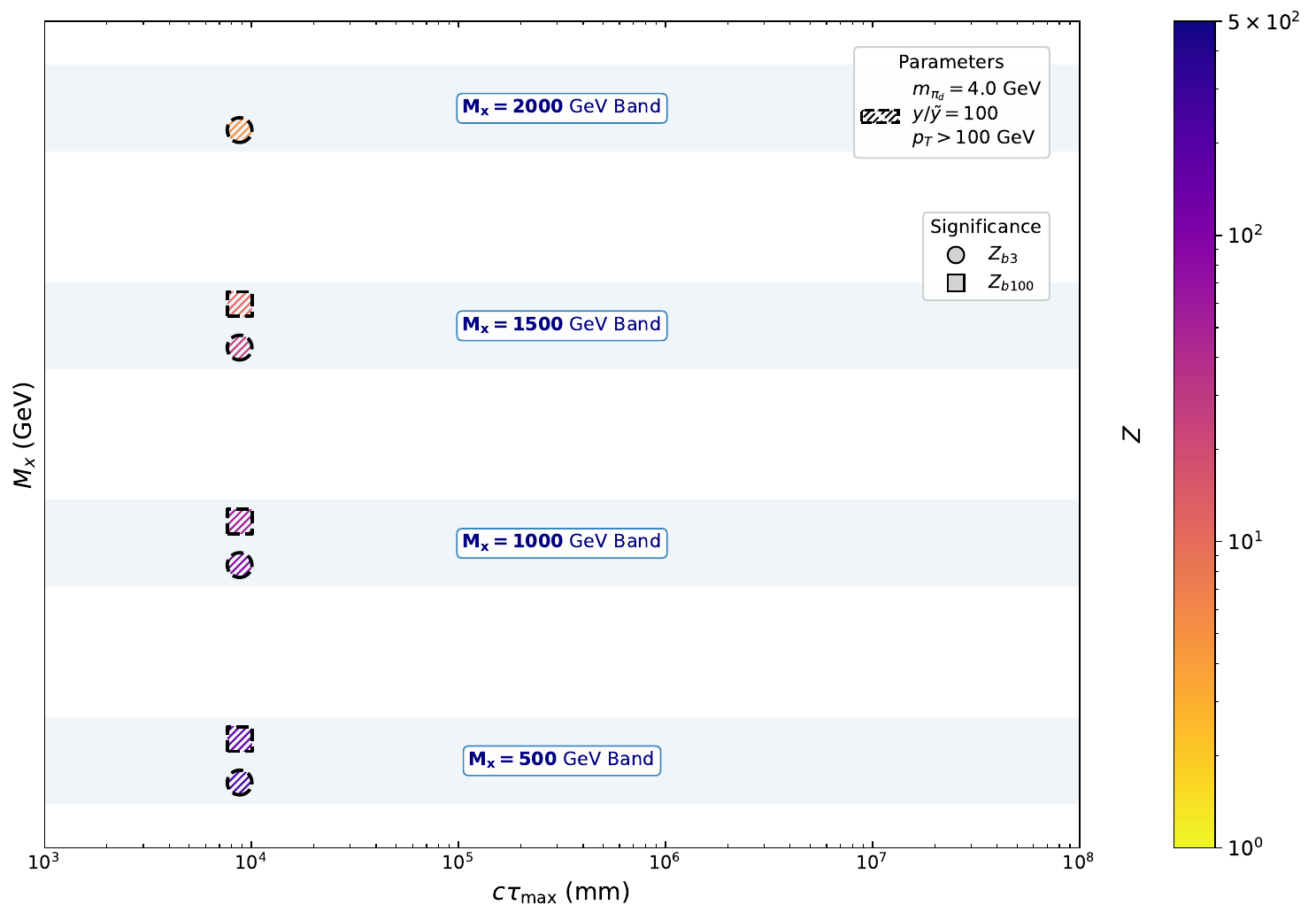}
\includegraphics[width=0.46\textwidth]{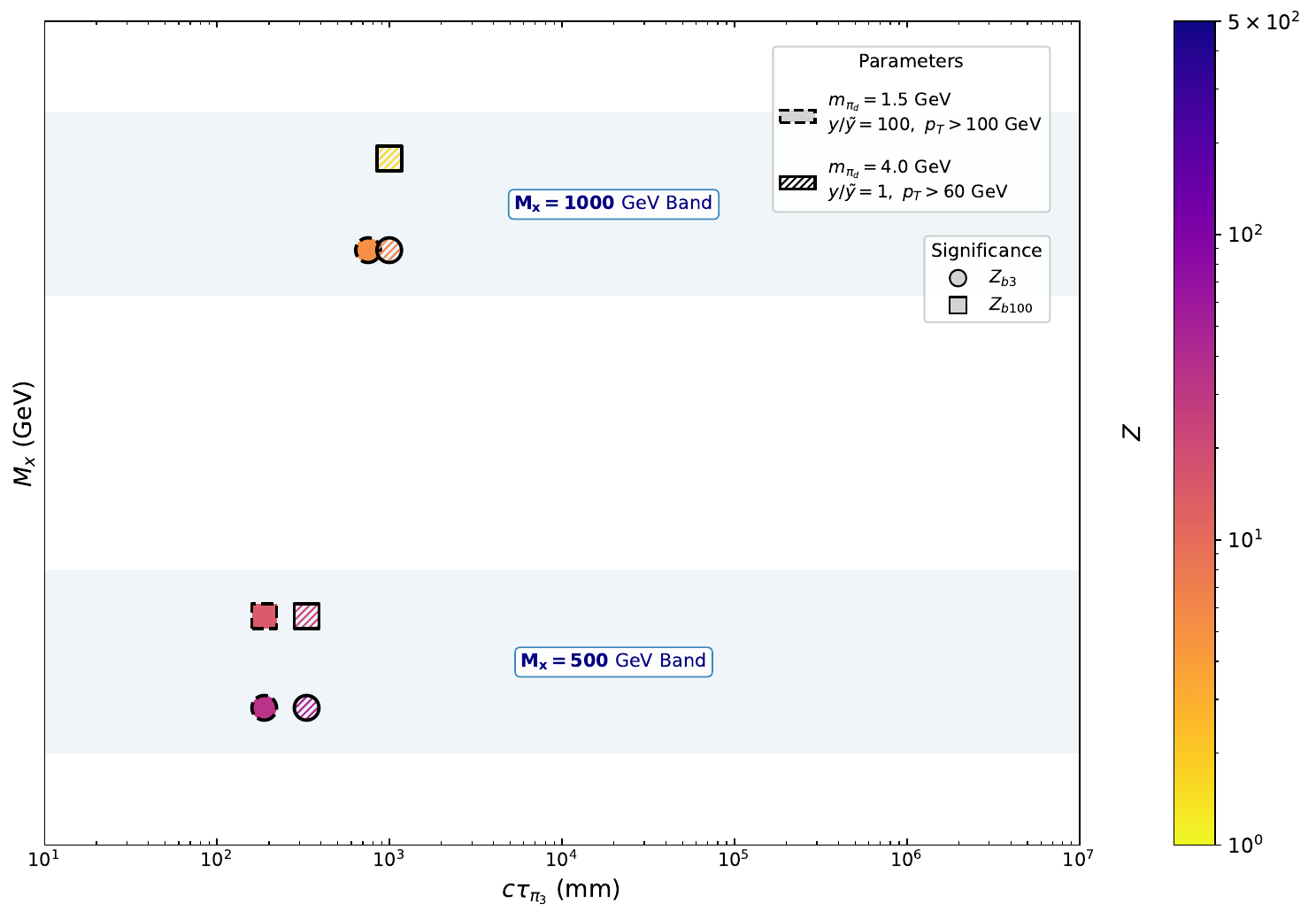}
\includegraphics[width=0.45\textwidth]{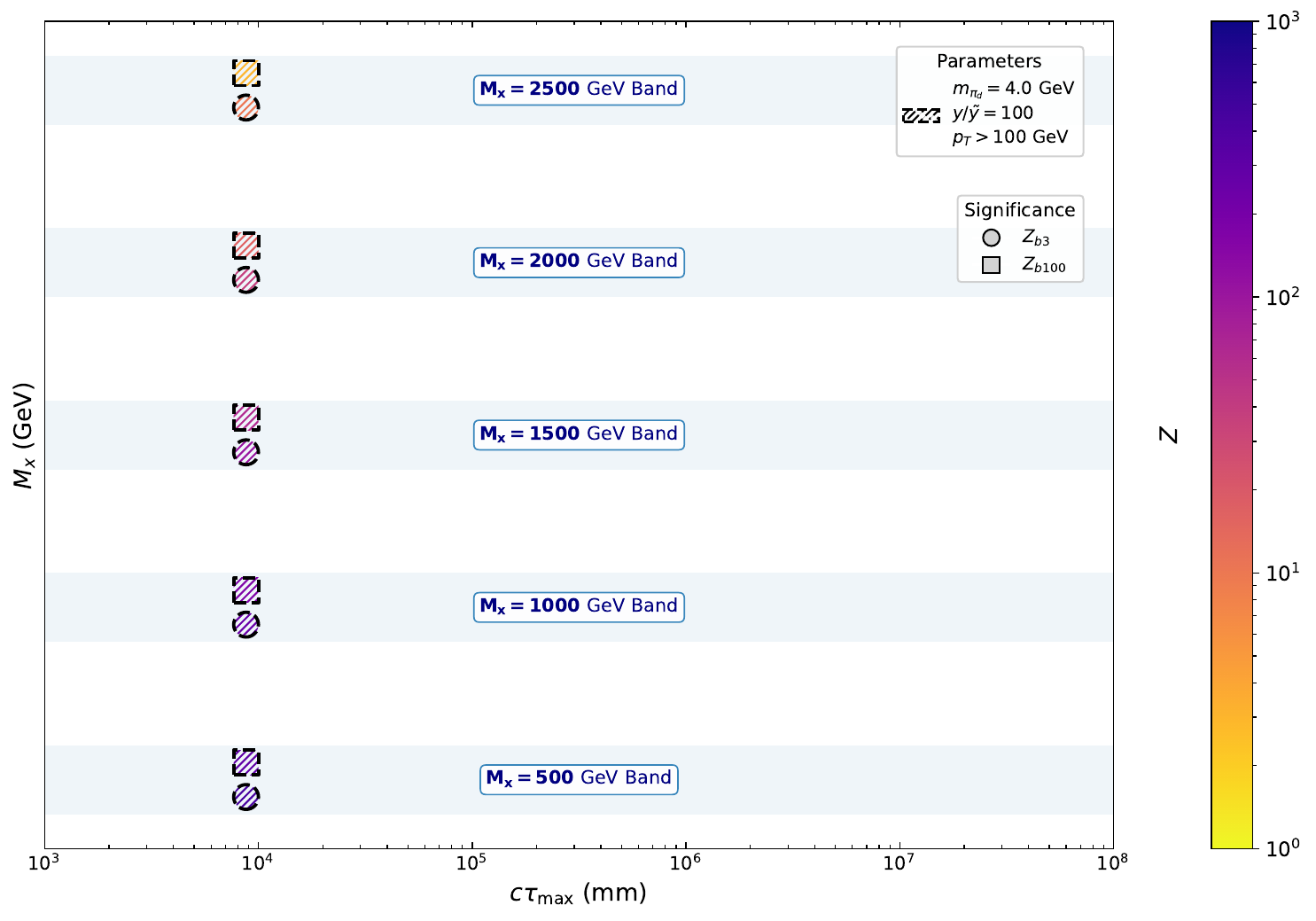}
\caption{Projected SVEJ search sensitivities for Scenarios~2 and~3 at the $14~\mathrm{TeV}$ HL-LHC with $\mathcal{L}=3000~\mathrm{fb}^{-1}$. Only BPs with $Z>1.5$ are shown. The left and right columns correspond to Scenarios~2 and~3, with the horizontal axes representing $c\tau_{\hat{\pi}^0}$ and $c\tau_{\max}=\max_{i=1,2,3}\{c\tau_{\hat{\pi}_i}\}$, respectively. The upper and lower rows represent DY and electroweak fusion production, respectively. Each horizontal band corresponds to a heavy fermion mass benchmark. Circular and square markers represent $b=3$ and $100$, respectively, with a slight vertical offset for clarity. The color scale indicates the statistical significance $Z$. In the left panels, markers with dashed and solid outlines correspond to $(m_{\hat{\pi}},r)=(1.5~\mathrm{GeV},100)$ and $(4~\mathrm{GeV},1)$, respectively. The right panels show $(m_{\hat{\pi}},r)=(4~\mathrm{GeV},100)$.}
\label{fig:EJ_1}
\end{figure}

In this appendix, we first study the SVEJ search for Scenarios~2 and~3. Only a subset of the benchmark configurations yields sufficient displaced activity within the tracker system to achieve appreciable sensitivity, as shown in Fig.~\ref{fig:EJ_1}. In Scenario~2, the proper decay lengths are generally too long for the $m_{\hat{\pi}}=1.5~\mathrm{GeV}$ benchmark with $r=1$ and too short for the $4~\mathrm{GeV}$ benchmark with $r=100$. For $m_{\hat{\pi}}=1.5~\mathrm{GeV}$ and $r=100$, the highest simulated heavy fermion masses satisfying $Z>1.5$ for $b=3$ are $0.5~\mathrm{TeV}$ for DY production and $1~\mathrm{TeV}$ for the illustrative electroweak fusion estimate. For $m_{\hat{\pi}}=4~\mathrm{GeV}$ and $r=1$, both production mechanisms reach $M=1~\mathrm{TeV}$ under the same background assumption.

In Scenario~3, the most favorable configuration corresponds to $m_{\hat{\pi}}=4~\mathrm{GeV}$ and $r=100$. In this case, $c\tau_{\max}=c\tau_{\hat{\pi}_2}$ is approximately independent of $M$, while the shorter-lived $\hat{\pi}_1$ and $\hat{\pi}_3$ can produce DVs within the tracker system. The highest mass benchmarks satisfying $Z>1.5$ reach $2.0$ and $2.5~\mathrm{TeV}$ for DY and electroweak fusion production, respectively. However, as discussed in Sec.~\ref{sec:complementarity}, all the $4~\mathrm{GeV}$ benchmarks considered in Scenarios~2 and~3 are already excluded by constraints from undetected Higgs boson decays. We nevertheless retain these benchmarks to illustrate the dependence of the direct search sensitivity on the dark pion decay properties and heavy fermion production mechanisms.

\begin{figure}[h]
\centering
\includegraphics[width=0.46\textwidth]{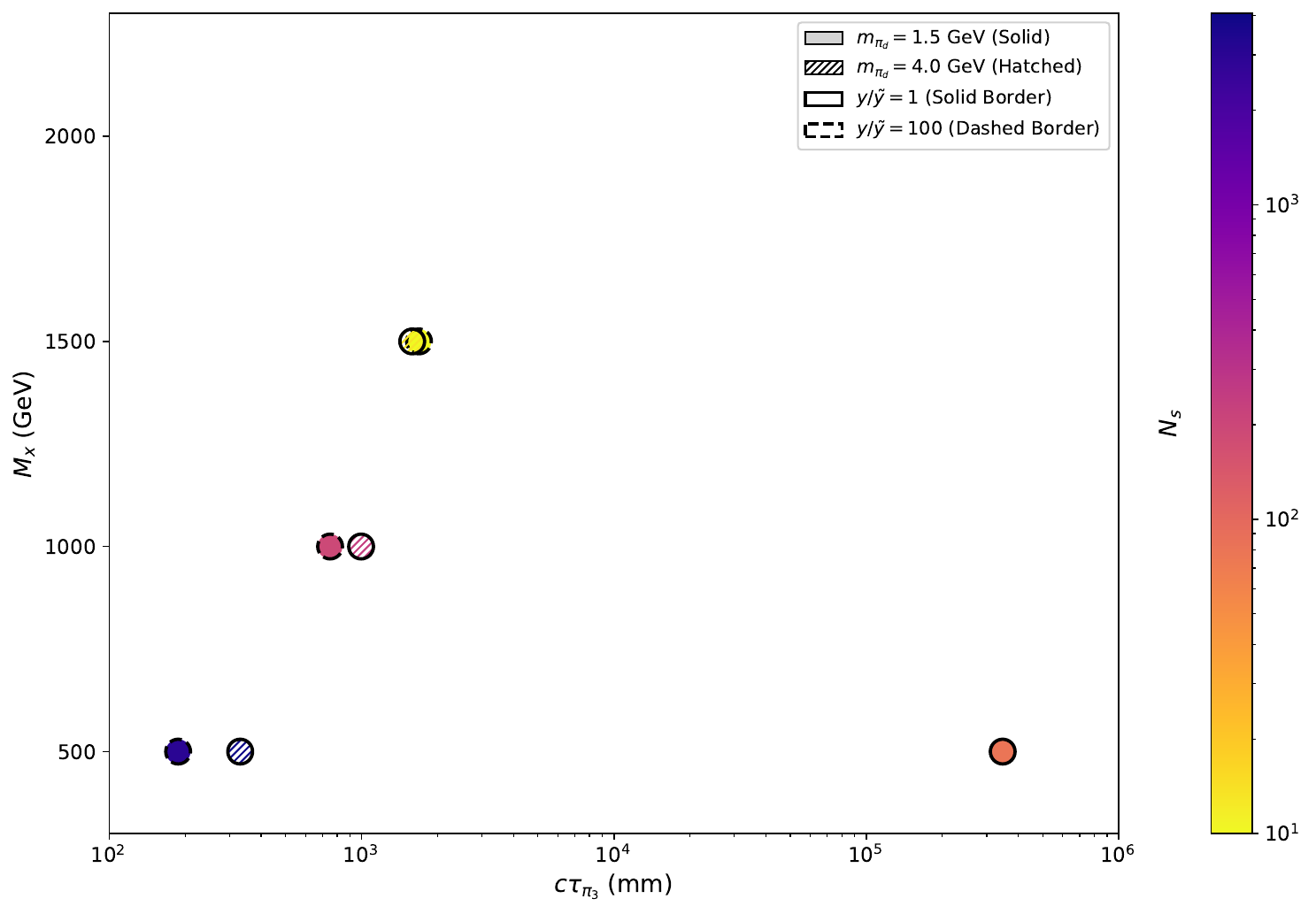}
\includegraphics[width=0.46\textwidth]{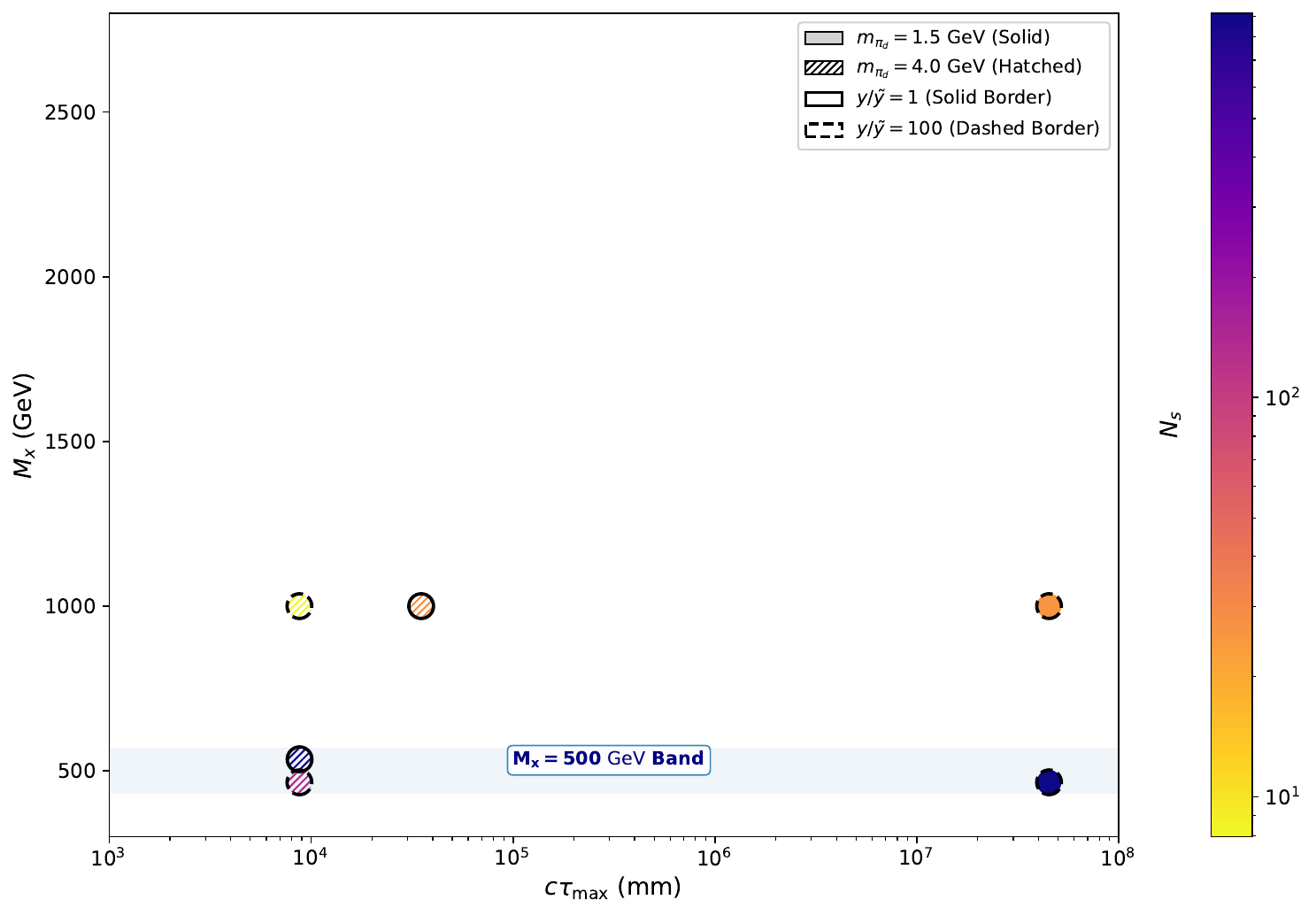}
\includegraphics[width=0.46\textwidth]{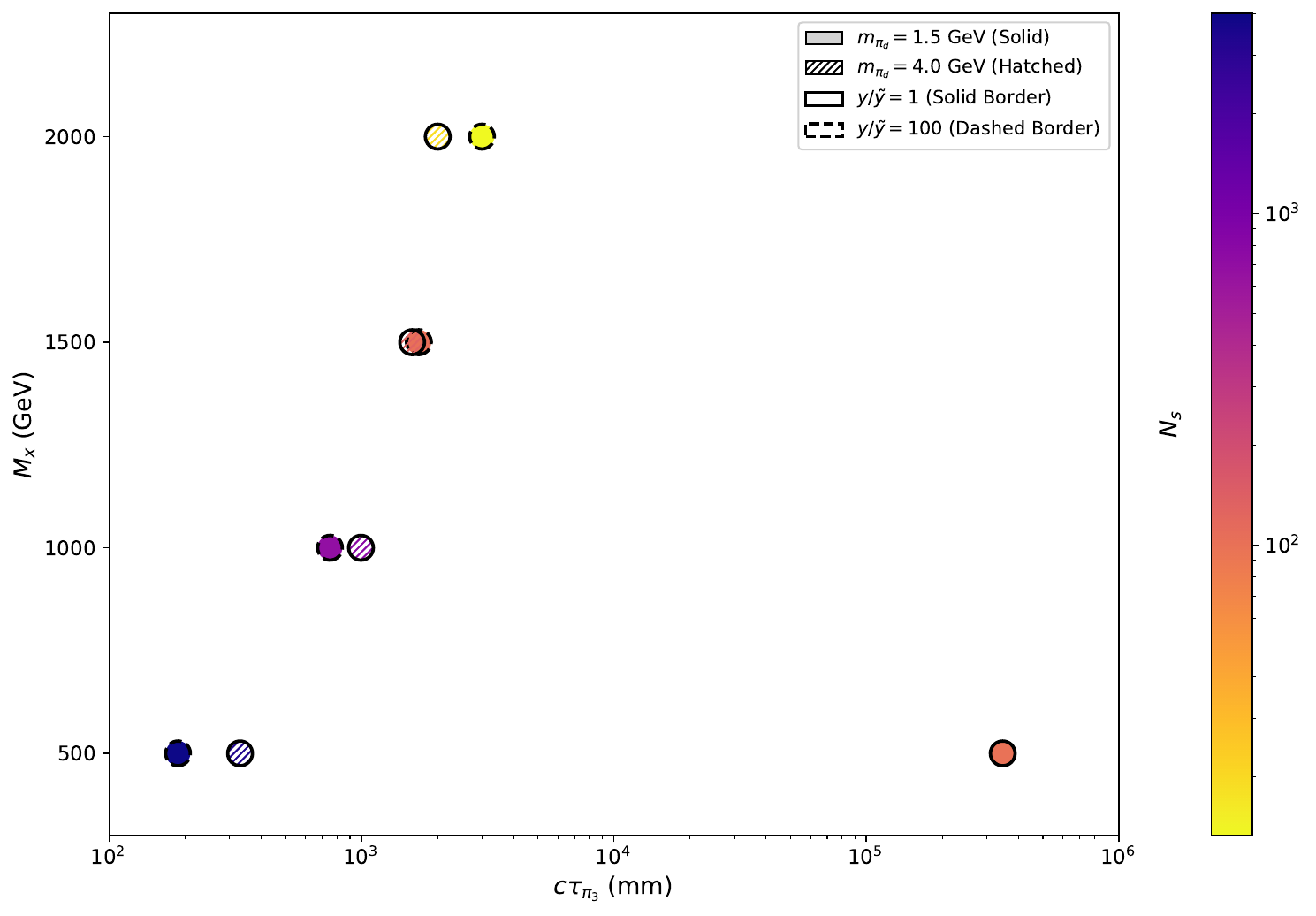}
\includegraphics[width=0.46\textwidth]{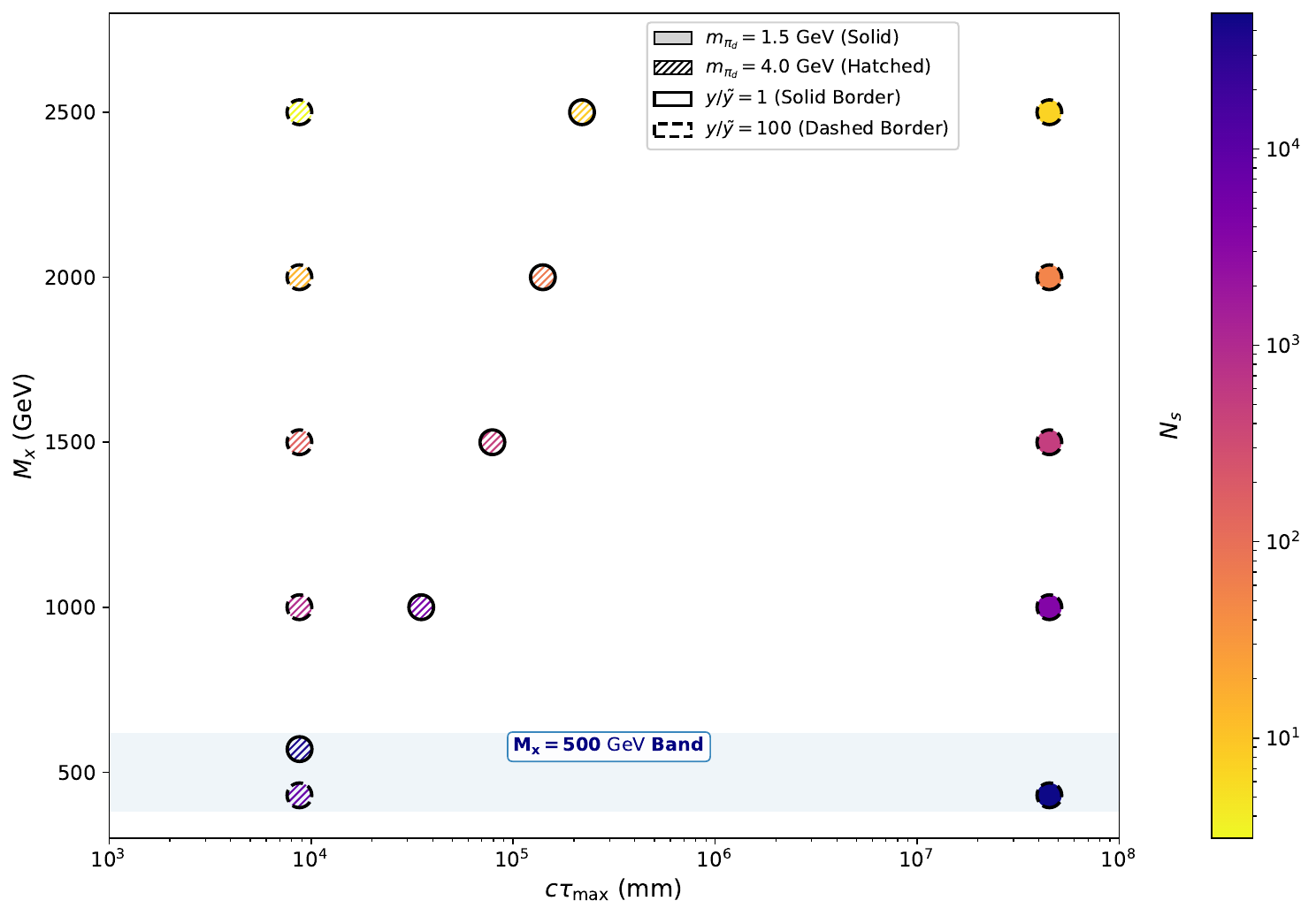}
\caption{Projected CSC cluster search sensitivities for Scenarios~2 and 3 at the $14~\mathrm{TeV}$ HL-LHC ($\mathcal{L}=3000~\mathrm{fb}^{-1}$). Only BPs with $N_s>3$ are shown. The left and right columns correspond to Scenario~2 and Scenario~3, with the horizontal axes representing $c\tau_{\hat{\pi}^0}$ and $c\tau_{\max}=\max_{i=1,2,3}\{c\tau_{\hat{\pi}_i}\}$, respectively. The upper and lower rows represent DY and electroweak fusion production. Solid and hatched fills correspond to $m_{\hat{\pi}}=1.5$ and $4~\mathrm{GeV}$, respectively, while solid and dashed outlines indicate $r=1$ and $100$, respectively. Each panel has its own logarithmic color scale indicating the expected number of signal events $N_s$.}
\label{fig:CSC_1}
\end{figure}

The CSC cluster search results for Scenarios~2 and 3 are presented in Fig.~\ref{fig:CSC_1}. In Scenario~2, the highest simulated heavy fermion masses satisfying $N_s>3$ are $1.5$ and $2.0~\mathrm{TeV}$ for DY and electroweak fusion production, respectively. In Scenario~3, the corresponding masses are $1.0$ and $2.5~\mathrm{TeV}$, respectively, with the latter coinciding with the upper boundary of our mass scan. As discussed in Sec.~\ref{sec:complementarity}, all the $m_{\hat{\pi}}=1.5~\mathrm{GeV}$ benchmarks considered in Scenarios~2 and 3 satisfy the existing constraints from $Z$ boson exotic decays and undetected Higgs boson decays. In contrast, all the $4~\mathrm{GeV}$ benchmarks are excluded by the undetected Higgs boson decay constraints, with those at $r=100$ and $M=500~\mathrm{GeV}$ additionally excluded by $Z$ boson exotic decays. Notably, for Scenario~3 with $m_{\hat{\pi}}=1.5~\mathrm{GeV}$ and $r=100$, the CSC cluster search through electroweak fusion remains sensitive at $M=2.5~\mathrm{TeV}$ even after accounting for both constraints. 

\begin{figure}[h]
\centering
\includegraphics[width=0.46\textwidth]{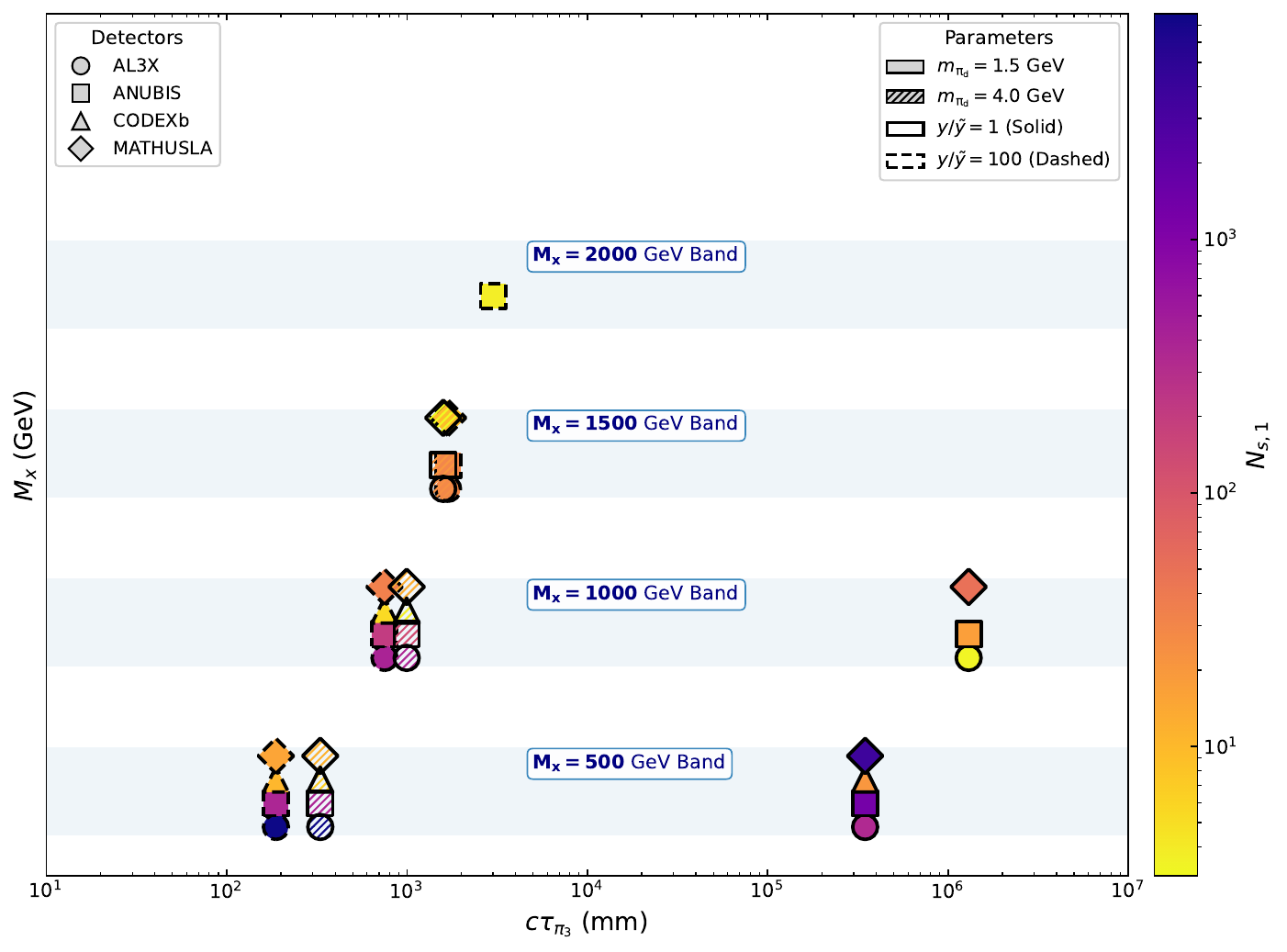}
\includegraphics[width=0.46\textwidth]{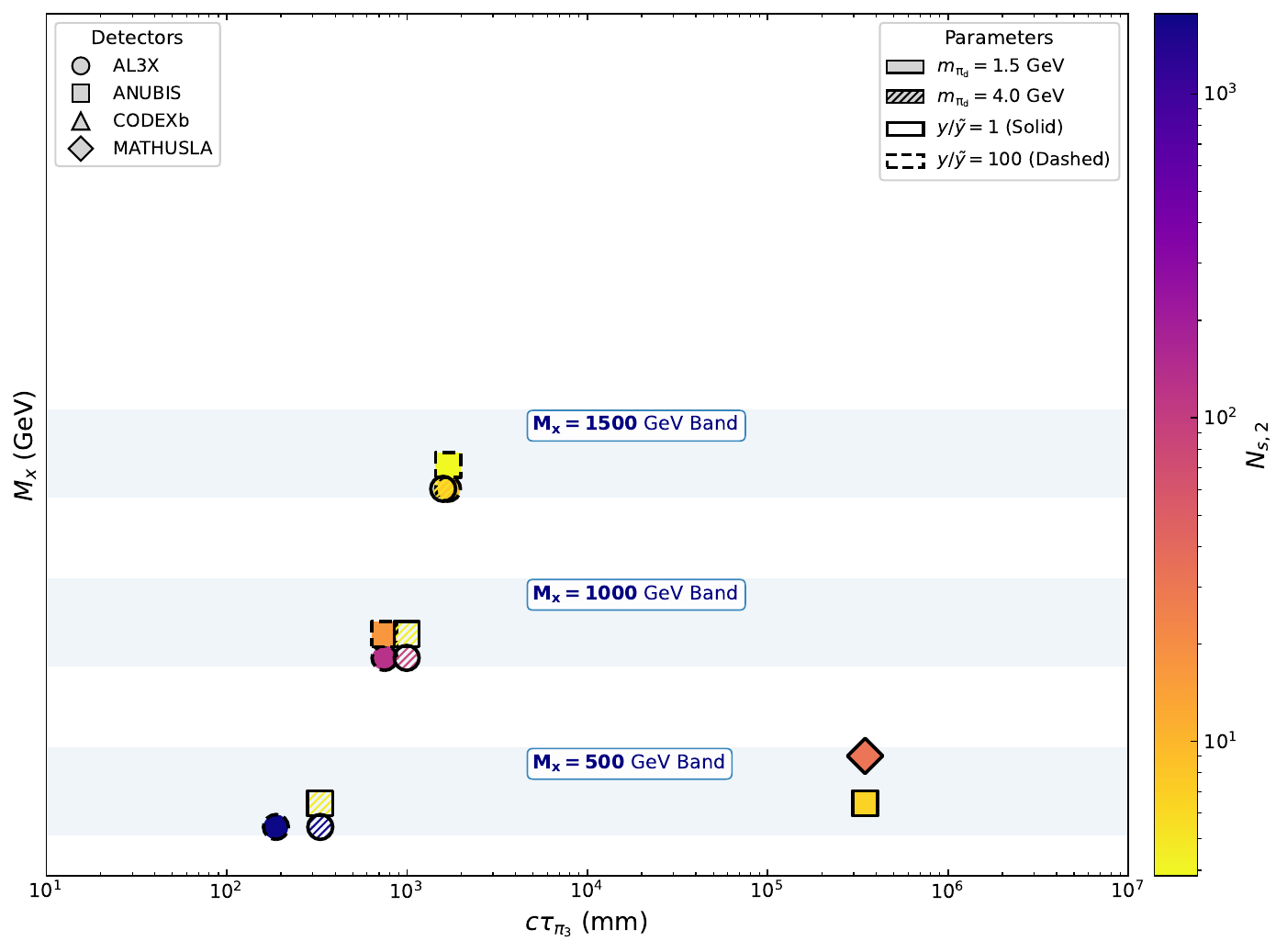}
\includegraphics[width=0.46\textwidth]{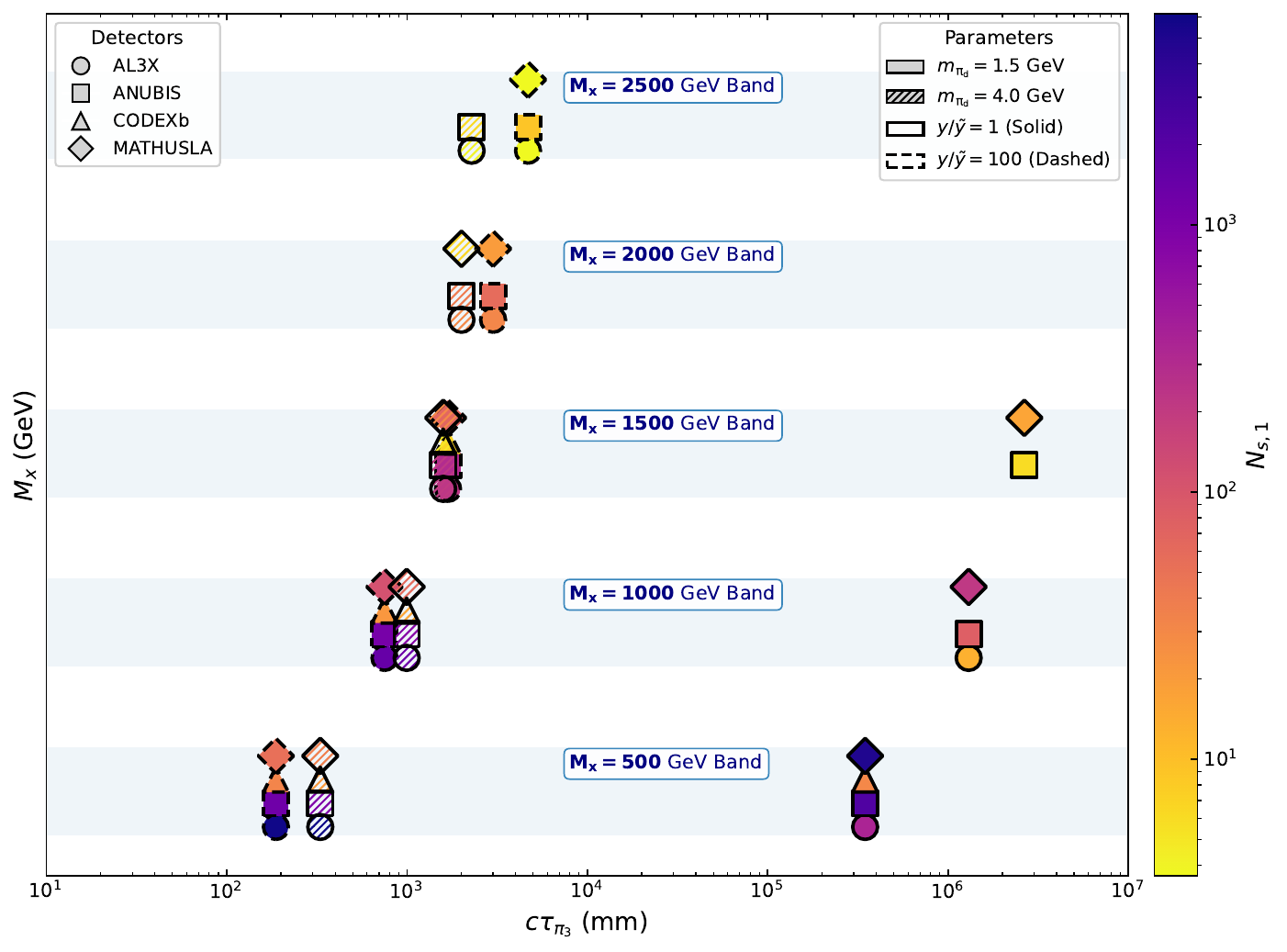}
\includegraphics[width=0.46\textwidth]{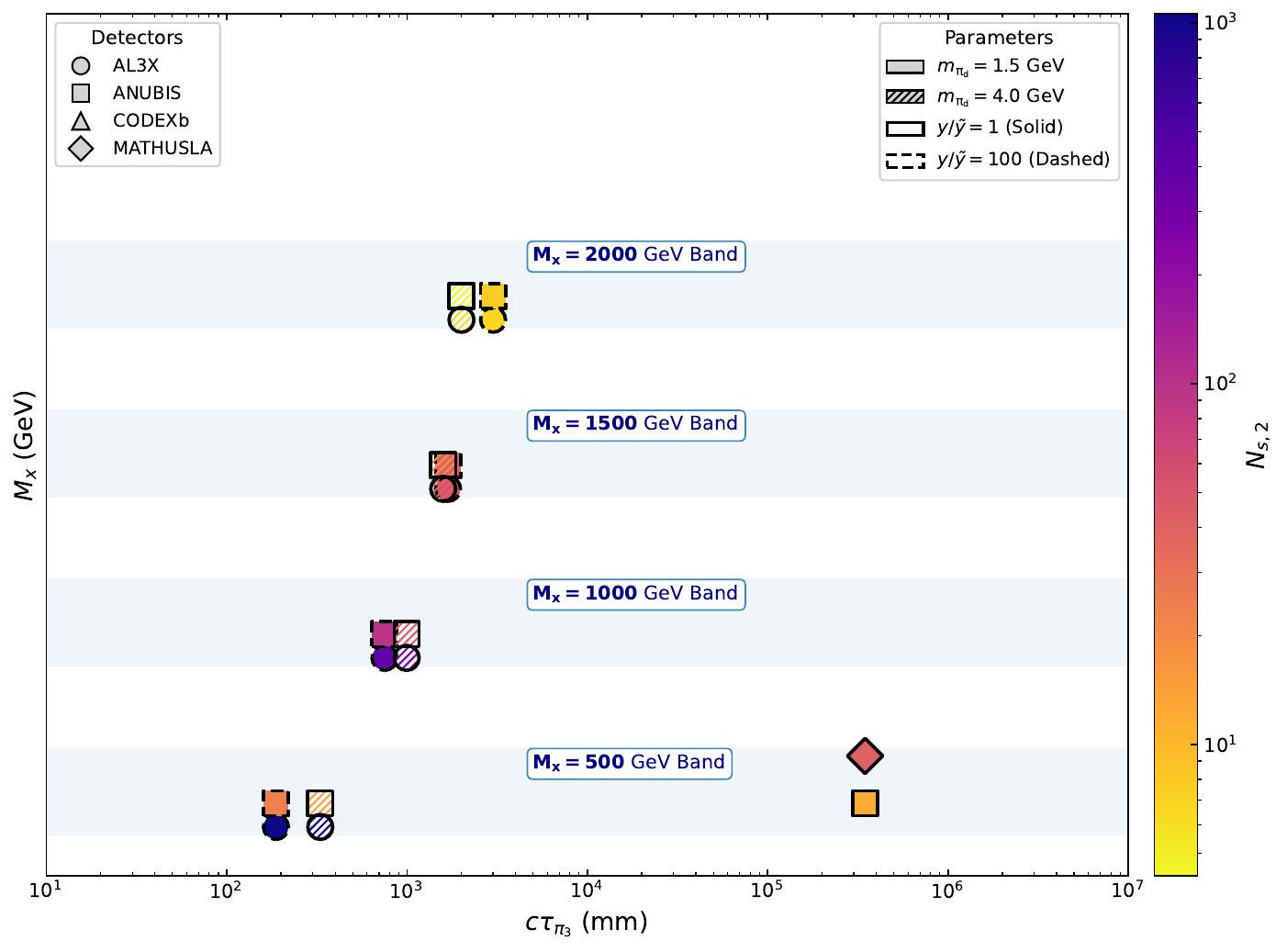}
\caption{Projected far-detector sensitivities for Scenario~2 in the $(c\tau_{\hat{\pi}^0},M)$ plane at $\sqrt{s}=14~\mathrm{TeV}$. The left and right columns show BPs satisfying $N_{s1}>3$ and $N_{s2}>3$, respectively, with the color scales indicating the corresponding expected signal yields. The upper and lower rows represent DY and electroweak fusion production, respectively. Circles, squares, triangles, and diamonds denote AL3X, ANUBIS, CODEX-b, and MATHUSLA, respectively. Solid and hatched fills correspond to $m_{\hat{\pi}}=1.5$ and $4~\mathrm{GeV}$, while solid and dashed outlines indicate $r=1$ and $100$, respectively. The light-blue horizontal bands correspond to different heavy fermion mass benchmarks.}
\label{fig:FAR-Scenario2}
\end{figure}

\begin{figure}[h]
\centering
\includegraphics[width=0.46\textwidth]{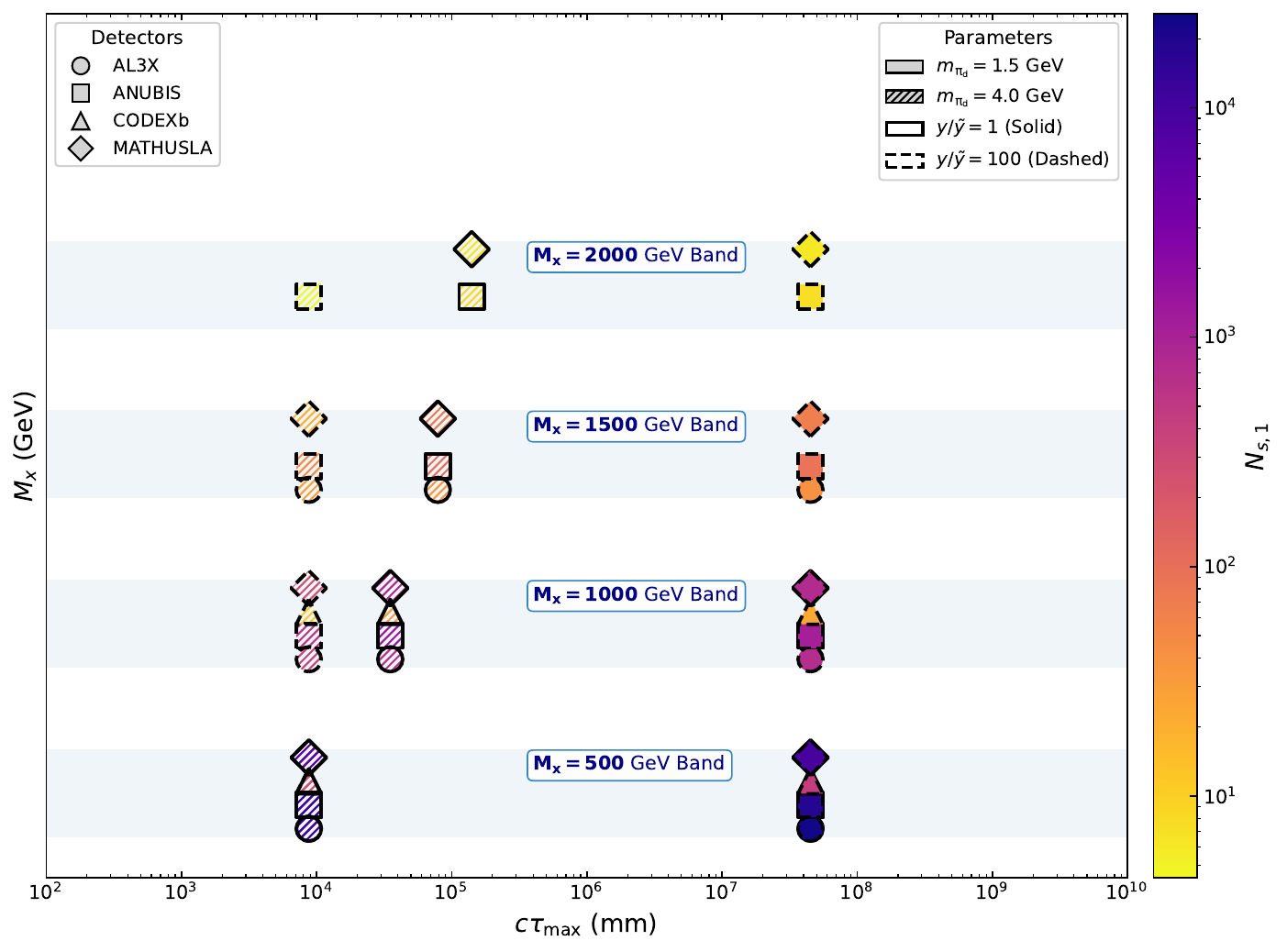}
\includegraphics[width=0.46\textwidth]{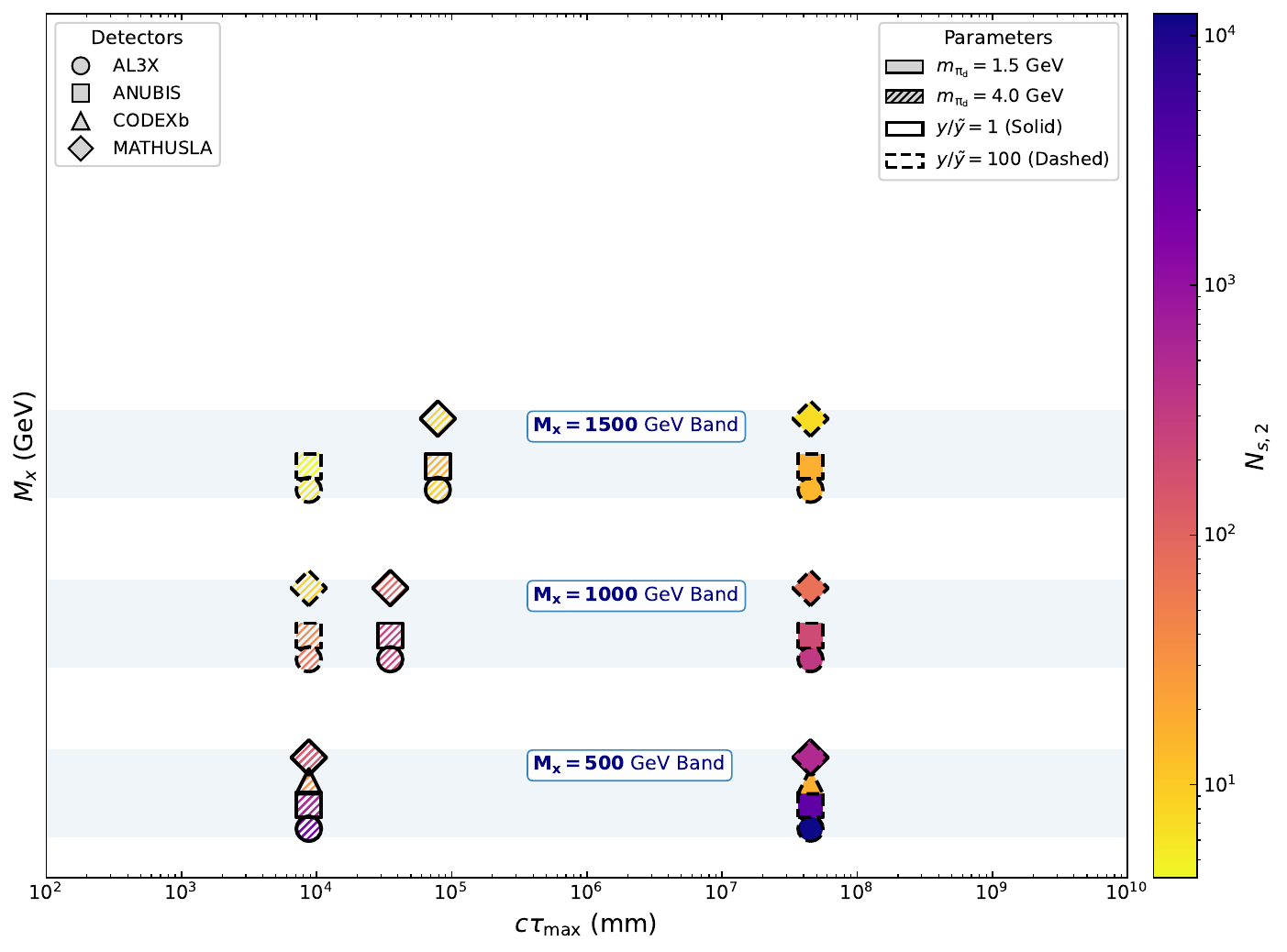}
\includegraphics[width=0.46\textwidth]{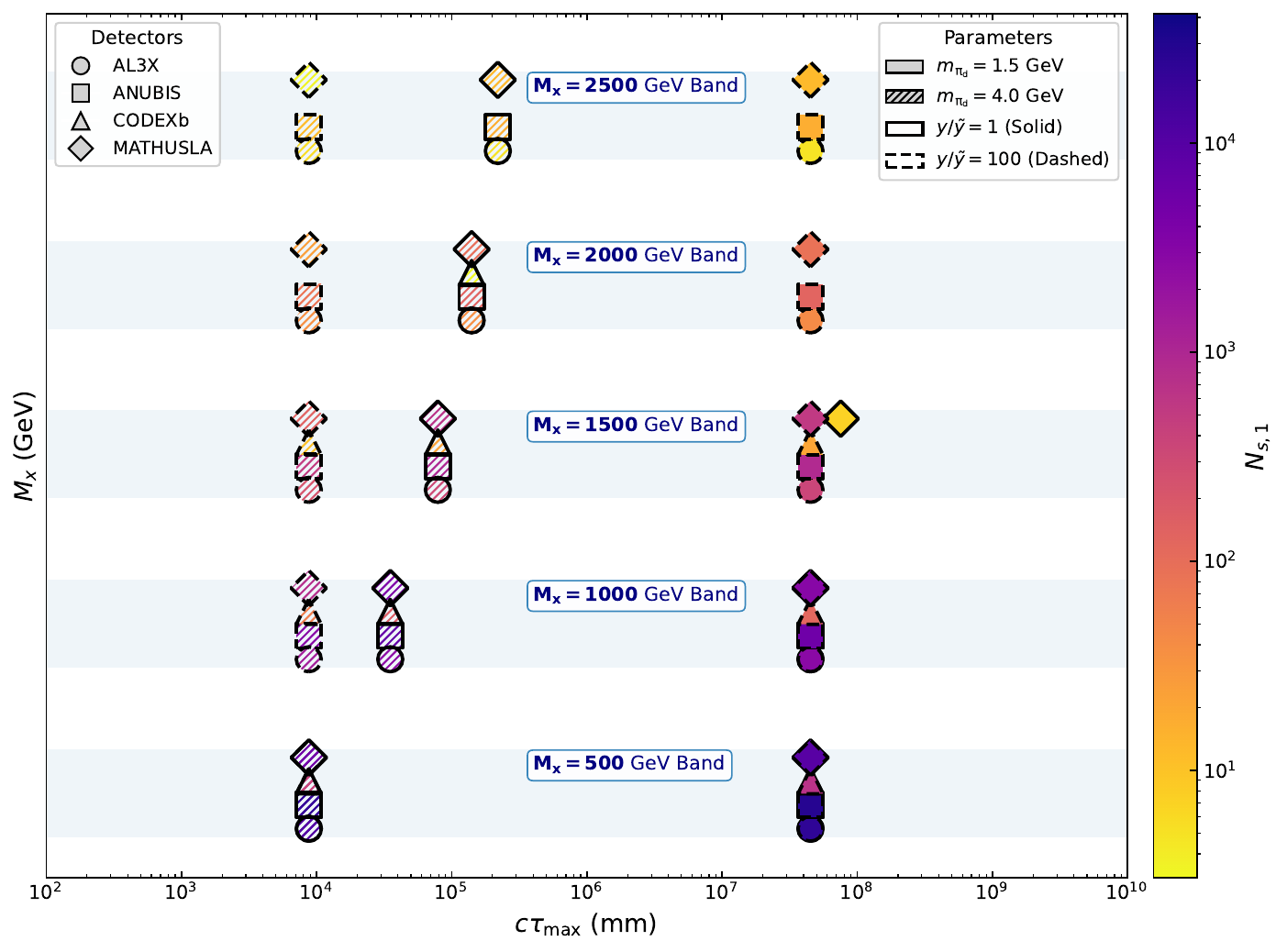}
\includegraphics[width=0.46\textwidth]{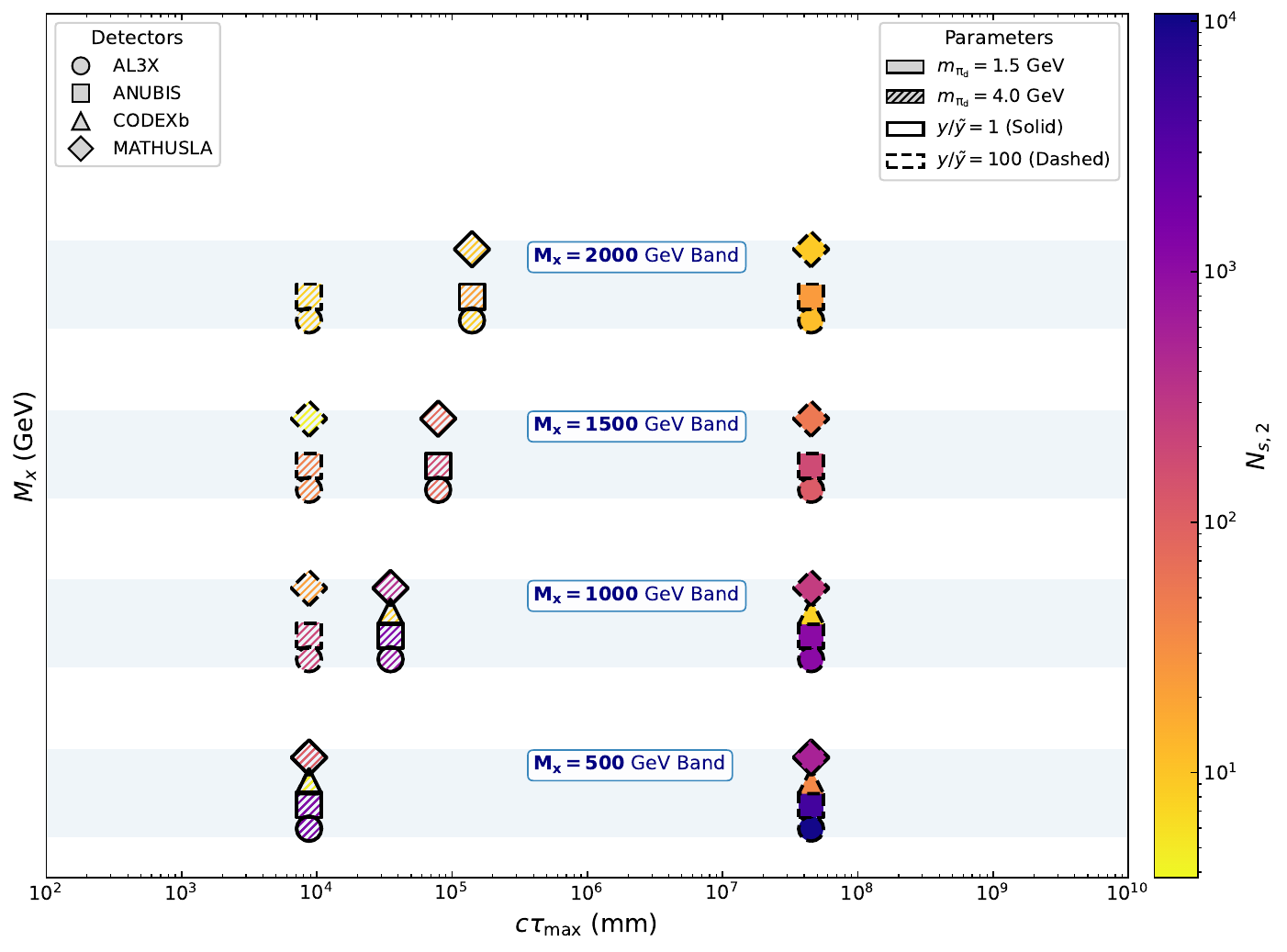}
\caption{Projected far-detector sensitivities for Scenario~3 in the $(c\tau_{\max},M)$ plane, where $c\tau_{\max}$ denotes the longest proper decay length among the three dark pion species. The panel arrangement, marker conventions, and definitions of the color scales are the same as in Fig.~\ref{fig:FAR-Scenario2}.}
\label{fig:FAR-Scenario3}
\end{figure}

Figures~\ref{fig:FAR-Scenario2} and \ref{fig:FAR-Scenario3} present the LLPs in far-detector search results for Scenarios~2 and 3, respectively. In both scenarios, the highest heavy fermion masses with more than three expected signal events in at least one far detector are $2.0$ and $2.5~\mathrm{TeV}$ for DY and electroweak fusion production, respectively, with the single-DV requirement. With the double-DV requirement, the corresponding masses decrease to $1.5$ and $2.0~\mathrm{TeV}$, respectively. The far detectors also retain sensitivity to benchmark configurations with very long dark pion proper decay lengths, for which the probability of decay inside the main detectors is suppressed.

As discussed in Sec.~\ref{sec:complementarity}, all the $4~\mathrm{GeV}$ benchmarks considered in Scenarios~2 and 3 are already excluded by constraints from undetected Higgs boson decays, with those at $r=100$ and $M=500~\mathrm{GeV}$ additionally excluded by the $Z$ exotic decay constraint. All the $1.5~\mathrm{GeV}$ benchmarks satisfy both constraints. In particular, for $m_{\hat{\pi}}=1.5~\mathrm{GeV}$ and $r=100$, the single-DV search through electroweak fusion yields $N_{s1}>3$ at $M=2.5~\mathrm{TeV}$ in at least one far detector for both scenarios. For the benchmarks considered here, the LLPs in far-detector searches complement the SVEJ and CSC cluster analyses by extending the sensitivity to longer dark pion lifetimes and weaker portal couplings.


\begin{thebibliography}{99} 

%\cite{ATLAS:2012yve}
\bibitem{ATLAS:2012yve}
G.~Aad \textit{et al.} [ATLAS],
%``Observation of a new particle in the search for the Standard Model Higgs boson with the ATLAS detector at the LHC,''
Phys. Lett. B \textbf{716}, 1-29 (2012)
doi:10.1016/j.physletb.2012.08.020
[arXiv:1207.7214 [hep-ex]].
%18189 citations counted in INSPIRE as of 25 Dec 2026

%\cite{CMS:2012qbp}
\bibitem{CMS:2012qbp}
S.~Chatrchyan \textit{et al.} [CMS],
%``Observation of a New Boson at a Mass of 125 GeV with the CMS Experiment at the LHC,''
Phys. Lett. B \textbf{716}, 30-61 (2012)
doi:10.1016/j.physletb.2012.08.021
[arXiv:1207.7235 [hep-ex]].
%17546 citations counted in INSPIRE as of 25 Dec 2026

%\cite{ALEPH:2005ab}
\bibitem{ALEPH:2005ab}
S.~Schael \textit{et al.} [ALEPH, DELPHI, L3, OPAL, SLD, LEP Electroweak Working Group, SLD Electroweak Group and SLD Heavy Flavour Group],
%``Precision electroweak measurements on the $Z$ resonance,''
Phys. Rept. \textbf{427}, 257-454 (2006)
doi:10.1016/j.physrep.2005.12.006
[arXiv:hep-ex/0509008 [hep-ex]].
%3756 citations counted in INSPIRE as of 24 Dec 2026

%\cite{Bertone:2004pz}
\bibitem{Bertone:2004pz}
G.~Bertone, D.~Hooper and J.~Silk,
%``Particle dark matter: Evidence, candidates and constraints,''
Phys. Rept. \textbf{405}, 279-390 (2005)
doi:10.1016/j.physrep.2004.08.031
[arXiv:hep-ph/0404175 [hep-ph]].
%6528 citations counted in INSPIRE as of 25 Dec 2026

%\cite{Planck:2018vyg}
\bibitem{Planck:2018vyg}
N.~Aghanim \textit{et al.} [Planck],
%``Planck 2018 results. VI. Cosmological parameters,''
Astron. Astrophys. \textbf{641}, A6 (2020)
[erratum: Astron. Astrophys. \textbf{652}, C4 (2021)]
doi:10.1051/0004-6361/201833910
[arXiv:1807.06209 [astro-ph.CO]].
%24761 citations counted in INSPIRE as of 25 Dec 2026

%\cite{Dine:2003ax}
\bibitem{Dine:2003ax}
M.~Dine and A.~Kusenko,
%``The Origin of the matter - antimatter asymmetry,''
Rev. Mod. Phys. \textbf{76}, 1 (2003)
doi:10.1103/RevModPhys.76.1
[arXiv:hep-ph/0303065 [hep-ph]].
%893 citations counted in INSPIRE as of 18 Dec 2026

%\cite{Morrissey:2012db}
\bibitem{Morrissey:2012db}
D.~E.~Morrissey and M.~J.~Ramsey-Musolf,
%``Electroweak baryogenesis,''
New J. Phys. \textbf{14}, 125003 (2012)
doi:10.1088/1367-2630/14/12/125003
[arXiv:1206.2942 [hep-ph]].
%1184 citations counted in INSPIRE as of 23 Dec 2026

%\cite{Susskind:1978ms}
\bibitem{Susskind:1978ms}
L.~Susskind,
%``Dynamics of Spontaneous Symmetry Breaking in the Weinberg-Salam Theory,''
Phys. Rev. D \textbf{20}, 2619-2625 (1979)
doi:10.1103/PhysRevD.20.2619
%3234 citations counted in INSPIRE as of 23 Dec 2026

%\cite{Giudice:2008bi}
\bibitem{Giudice:2008bi}
G.~F.~Giudice,
%``Naturally Speaking: The Naturalness Criterion and Physics at the LHC,''
doi:10.1142/9789812779762{\_}0010
[arXiv:0801.2562 [hep-ph]].
%313 citations counted in INSPIRE as of 23 Dec 2026

%\cite{Graham:2015cka}
\bibitem{Graham:2015cka}
P.~W.~Graham, D.~E.~Kaplan and S.~Rajendran,
%``Cosmological Relaxation of the Electroweak Scale,''
Phys. Rev. Lett. \textbf{115}, no.22, 221801 (2015)
doi:10.1103/PhysRevLett.115.221801
[arXiv:1504.07551 [hep-ph]].
%873 citations counted in INSPIRE as of 23 Dec 2026

%\cite{Dimopoulos:1981zb}
\bibitem{Dimopoulos:1981zb}
S.~Dimopoulos and H.~Georgi,
%``Softly Broken Supersymmetry and SU(5),''
Nucl. Phys. B \textbf{193}, 150-162 (1981)
doi:10.1016/0550-3213(81)90522-8
%3404 citations counted in INSPIRE as of 25 Dec 2026

%\cite{Martin:1997ns}
\bibitem{Martin:1997ns}
S.~P.~Martin,
%``A Supersymmetry primer,''
Adv. Ser. Direct. High Energy Phys. \textbf{18}, 1-98 (1998)
doi:10.1142/9789812839657{\_}0001
[arXiv:hep-ph/9709356 [hep-ph]].
%5358 citations counted in INSPIRE as of 24 Dec 2026

%\cite{Chacko:2005pe}
\bibitem{Chacko:2005pe}
Z.~Chacko, H.~S.~Goh and R.~Harnik,
%``The Twin Higgs: Natural electroweak breaking from mirror symmetry,''
Phys. Rev. Lett. \textbf{96}, 231802 (2006)
doi:10.1103/PhysRevLett.96.231802
[arXiv:hep-ph/0506256 [hep-ph]].
%922 citations counted in INSPIRE as of 15 Dec 2026

%\cite{Beauchesne:2017ukw}
\bibitem{Beauchesne:2017ukw}
H.~Beauchesne, E.~Bertuzzo and G.~Grilli di Cortona,
%``Constraints on the relaxion mechanism with strongly interacting vector-fermions,''
JHEP \textbf{08}, 093 (2017)
doi:10.1007/JHEP08(2017)093
[arXiv:1705.06325 [hep-ph]].
%25 citations counted in INSPIRE as of 18 Dec 2026

%\cite{Cheng:2021kjg}
\bibitem{Cheng:2021kjg}
H.~C.~Cheng, L.~Li and E.~Salvioni,
%``A theory of dark pions,''
JHEP \textbf{01}, 122 (2022)
doi:10.1007/JHEP01(2022)122
[arXiv:2110.10691 [hep-ph]].
%76 citations counted in INSPIRE as of 23 Dec 2026

%\cite{Cheng:2024aco}
\bibitem{Cheng:2024aco}
H.~C.~Cheng, X.~H.~Jiang and L.~Li,
%``Phenomenology of electroweak portal dark showers: high energy direct probes and low energy complementarity,''
JHEP \textbf{01}, 149 (2025)
doi:10.1007/JHEP01(2025)149
[arXiv:2408.13304 [hep-ph]].
%17 citations counted in INSPIRE as of 18 Dec 2026

%\cite{Strassler:2006im}
\bibitem{Strassler:2006im}
M.~J.~Strassler and K.~M.~Zurek,
%``Echoes of a hidden valley at hadron colliders,''
Phys. Lett. B \textbf{651}, 374-379 (2007)
doi:10.1016/j.physletb.2007.06.055
[arXiv:hep-ph/0604261 [hep-ph]].
%1119 citations counted in INSPIRE as of 23 Dec 2026

%\cite{Schwaller:2015gea}
\bibitem{Schwaller:2015gea}
P.~Schwaller, D.~Stolarski and A.~Weiler,
%``Emerging Jets,''
JHEP \textbf{05}, 059 (2015)
doi:10.1007/JHEP05(2015)059
[arXiv:1502.05409 [hep-ph]].
%247 citations counted in INSPIRE as of 24 Dec 2026

%\cite{Renner:2018fhh}
\bibitem{Renner:2018fhh}
S.~Renner and P.~Schwaller,
%``A flavoured dark sector,''
JHEP \textbf{08}, 052 (2018)
doi:10.1007/JHEP08(2018)052
[arXiv:1803.08080 [hep-ph]].
%82 citations counted in INSPIRE as of 24 Dec 2026

%\cite{Cohen:2015toa}
\bibitem{Cohen:2015toa}
T.~Cohen, M.~Lisanti and H.~K.~Lou,
%``Semivisible Jets: Dark Matter Undercover at the LHC,''
Phys. Rev. Lett. \textbf{115}, no.17, 171804 (2015)
doi:10.1103/PhysRevLett.115.171804
[arXiv:1503.00009 [hep-ph]].
%210 citations counted in INSPIRE as of 24 Dec 2026

%\cite{Cohen:2017pzm}
\bibitem{Cohen:2017pzm}
T.~Cohen, M.~Lisanti, H.~K.~Lou and S.~Mishra-Sharma,
%``LHC Searches for Dark Sector Showers,''
JHEP \textbf{11}, 196 (2017)
doi:10.1007/JHEP11(2017)196
[arXiv:1707.05326 [hep-ph]].
%139 citations counted in INSPIRE as of 24 Dec 2026

%\cite{Liu:2024rbe}
\bibitem{Liu:2024rbe}
B.~Liu and K.~Pedro,
%``Semi-visible jets + X: illuminating dark showers with radiation,''
JHEP \textbf{12}, 105 (2024)
doi:10.1007/JHEP12(2024)105
[arXiv:2409.04741 [hep-ph]].
%11 citations counted in INSPIRE as of 24 Dec 2026

%\cite{Kar:2026yzj}
\bibitem{Kar:2026yzj}
D.~Kar, C.~Scherb, P.~Schwaller and S.~Sinha,
%``Semi-visible Jets from Sneaky Dark Matter,''
[arXiv:2609.13438 [hep-ph]].
%2 citations counted in INSPIRE as of 24 Dec 2026

%\cite{Batz:2026jka}
\bibitem{Batz:2026jka}
A.~Batz, T.~Cohen, G.~A.~Dainelli and S.~Knapen,
%``Theory Space of Semi-visible Jets,''
[arXiv:2612.27350 [hep-ph]].
%2 citations counted in INSPIRE as of 24 Dec 2026

%\cite{Carmona:2024tkg}
\bibitem{Carmona:2024tkg}
A.~Carmona, F.~Elahi, C.~Scherb and P.~Schwaller,
%``Dark showers from sneaky dark matter,''
JHEP \textbf{06}, 198 (2025)
doi:10.1007/JHEP06(2025)198
[arXiv:2411.15073 [hep-ph]].
%17 citations counted in INSPIRE as of 24 Dec 2026

%\cite{Carrasco:2025bct}
\bibitem{Carrasco:2025bct}
J.~Carrasco, S.~Kulkarni, W.~Liu, J.~Lockyer and J.~Zurita,
%``Semi-visible emerging jets,''
JHEP \textbf{07}, 219 (2026)
doi:10.1007/JHEP07(2026)219
[arXiv:2511.02918 [hep-ph]].
%13 citations counted in INSPIRE as of 24 Dec 2026

%\cite{Forsyth:2026dmy}
\bibitem{Forsyth:2026dmy}
J.~Forsyth, M.~Low, C.~Tenney and C.~B.~Verhaaren,
%``Semi-visible Emerging Jets from Natural Quirks,''
[arXiv:2612.15708 [hep-ph]].
%1 citations counted in INSPIRE as of 21 Dec 2026

%\cite{Lu:2026mjq}
\bibitem{Lu:2026mjq}
C.~T.~Lu and H.~Shen,
%``Probing up-flavoured portal dark QCD at the energy and intensity frontiers,''
[arXiv:2612.38573 [hep-ph]].
%0 citations counted in INSPIRE as of 25 Dec 2026

%\cite{Mies:2020mzw}
\bibitem{Mies:2020mzw}
H.~Mies, C.~Scherb and P.~Schwaller,
%``Collider constraints on dark mediators,''
JHEP \textbf{04}, 049 (2021)
doi:10.1007/JHEP04(2021)049
[arXiv:2011.13990 [hep-ph]].
%31 citations counted in INSPIRE as of 24 Dec 2026

%\cite{ATLAS:2023oti}
\bibitem{ATLAS:2023oti}
G.~Aad \textit{et al.} [ATLAS],
%``Search for long-lived, massive particles in events with displaced vertices and multiple jets in pp collisions at $ \sqrt{s} $ = 13 TeV with the ATLAS detector,''
JHEP \textbf{06}, 200 (2023)
doi:10.1007/JHEP06(2023)200
[arXiv:2301.13866 [hep-ex]].
%87 citations counted in INSPIRE as of 17 Dec 2026

%\cite{CMS:2024trg}
\bibitem{CMS:2024trg}
A.~Hayrapetyan \textit{et al.} [CMS],
%``Search for long-lived particles using displaced vertices and missing transverse momentum in proton-proton collisions at s=13{\,}{\,}TeV,''
Phys. Rev. D \textbf{109}, no.11, 112005 (2024)
doi:10.1103/PhysRevD.109.112005
[arXiv:2402.15804 [hep-ex]].
%45 citations counted in INSPIRE as of 25 Dec 2026

%\cite{CMS:2024bvl}
\bibitem{CMS:2024bvl}
A.~Hayrapetyan \textit{et al.} [CMS],
%``Search for long-lived particles decaying in the CMS muon detectors in proton-proton collisions at s=13{\,}{\,}TeV,''
Phys. Rev. D \textbf{110}, no.3, 032007 (2024)
doi:10.1103/PhysRevD.110.032007
[arXiv:2402.01898 [hep-ex]].
%71 citations counted in INSPIRE as of 24 Dec 2026

%\cite{CMS:2018bvr}
\bibitem{CMS:2018bvr}
A.~M.~Sirunyan \textit{et al.} [CMS],
%``Search for new particles decaying to a jet and an emerging jet,''
JHEP \textbf{02}, 179 (2019)
doi:10.1007/JHEP02(2019)179
[arXiv:1810.10069 [hep-ex]].
%121 citations counted in INSPIRE as of 24 Dec 2026

%\cite{CMS:2024gxp}
\bibitem{CMS:2024gxp}
A.~Hayrapetyan \textit{et al.} [CMS],
%``Search for dark QCD with emerging jets in proton-proton collisions at $ \sqrt{s} $ = 13 TeV,''
JHEP \textbf{07}, 142 (2024)
doi:10.1007/JHEP07(2024)142
[arXiv:2403.01556 [hep-ex]].
%51 citations counted in INSPIRE as of 24 Dec 2026

%\cite{ATLAS:2025bsz}
\bibitem{ATLAS:2025bsz}
G.~Aad \textit{et al.} [ATLAS],
%``Search for emerging jets in pp collisions at $\sqrt{s} = 13.6$ TeV with the ATLAS experiment,''
Rept. Prog. Phys. \textbf{88}, no.9, 097801 (2025)
doi:10.1088/1361-6633/adfe17
[arXiv:2505.02429 [hep-ex]].
%42 citations counted in INSPIRE as of 24 Dec 2026

%\cite{ATLAS:2025lfx}
\bibitem{ATLAS:2025lfx}
G.~Aad \textit{et al.} [ATLAS],
%``Search for emerging jets in pp collisions at $\sqrt{s} = 13~\textrm{TeV}$ with the ATLAS experiment,''
Eur. Phys. J. C \textbf{86}, no.7, 808 (2026)
doi:10.1140/epjc/s10052-026-15693-1
[arXiv:2510.12347 [hep-ex]].
%17 citations counted in INSPIRE as of 24 Dec 2026

%\cite{CMS:2021dzg}
\bibitem{CMS:2021dzg}
A.~Tumasyan \textit{et al.} [CMS],
%``Search for resonant production of strongly coupled dark matter in proton-proton collisions at 13 TeV,''
JHEP \textbf{06}, 156 (2022)
doi:10.1007/JHEP06(2022)156
[arXiv:2112.11125 [hep-ex]].
%102 citations counted in INSPIRE as of 21 Dec 2026

%\cite{ATLAS:2023swa}
\bibitem{ATLAS:2023swa}
G.~Aad \textit{et al.} [ATLAS],
%``Search for non-resonant production of semi-visible jets using Run 2 data in ATLAS,''
Phys. Lett. B \textbf{848}, 138324 (2024)
doi:10.1016/j.physletb.2023.138324
[arXiv:2305.18037 [hep-ex]].
%65 citations counted in INSPIRE as of 18 Dec 2026

%\cite{ATLAS:2025kuz}
\bibitem{ATLAS:2025kuz}
G.~Aad \textit{et al.} [ATLAS],
%``Search for new physics in final states with semivisible jets or anomalous signatures using the ATLAS detector,''
Phys. Rev. D \textbf{112}, no.1, 012021 (2025)
doi:10.1103/44zp-mh1q
[arXiv:2505.01634 [hep-ex]].
%50 citations counted in INSPIRE as of 18 Dec 2026

%\cite{CMS:2026jur}
\bibitem{CMS:2026jur}
A.~Gevorgyan \textit{et al.} [CMS],
%``Search for nonresonant production of strongly coupled dark matter in proton-proton collisions at $\sqrt{s}$ = 13 TeV,''
[arXiv:2610.33140 [hep-ex]].
%3 citations counted in INSPIRE as of 21 Dec 2026

%\cite{ATLAS:2021kxv}
\bibitem{ATLAS:2021kxv}
G.~Aad \textit{et al.} [ATLAS],
%``Search for new phenomena in events with an energetic jet and missing transverse momentum in $pp$ collisions at $\sqrt {s}$ =13  TeV with the ATLAS detector,''
Phys. Rev. D \textbf{103}, no.11, 112006 (2021)
doi:10.1103/PhysRevD.103.112006
[arXiv:2102.10874 [hep-ex]].
%435 citations counted in INSPIRE as of 24 Dec 2026

%\cite{CMS:2021far}
\bibitem{CMS:2021far}
A.~Tumasyan \textit{et al.} [CMS],
%``Search for new particles in events with energetic jets and large missing transverse momentum in proton-proton collisions at $ \sqrt{s} $ = 13 TeV,''
JHEP \textbf{11}, 153 (2021)
doi:10.1007/JHEP11(2021)153
[arXiv:2107.13021 [hep-ex]].
%290 citations counted in INSPIRE as of 23 Dec 2026

%\cite{ATLAS:2020uiq}
\bibitem{ATLAS:2020uiq}
G.~Aad \textit{et al.} [ATLAS],
%``Search for dark matter in association with an energetic photon in $pp$ collisions at $\sqrt{s}$ = 13 TeV with the ATLAS detector,''
JHEP \textbf{02}, 226 (2021)
doi:10.1007/JHEP02(2021)226
[arXiv:2011.05259 [hep-ex]].
%124 citations counted in INSPIRE as of 21 Dec 2026

%\cite{CMS:2020ulv}
\bibitem{CMS:2020ulv}
A.~M.~Sirunyan \textit{et al.} [CMS],
%``Search for dark matter produced in association with a leptonically decaying Z boson in proton-proton collisions at $\sqrt{s} =$ 13 TeV,''
Eur. Phys. J. C \textbf{81}, no.1, 13 (2021)
[erratum: Eur. Phys. J. C \textbf{81}, no.4, 333 (2021)]
doi:10.1140/epjc/s10052-020-08739-5
[arXiv:2008.04735 [hep-ex]].
%159 citations counted in INSPIRE as of 21 Dec 2026

%\cite{Pierce:2017taw}
\bibitem{Pierce:2017taw}
A.~Pierce, B.~Shakya, Y.~Tsai and Y.~Zhao,
%``Searching for confining hidden valleys at LHCb, ATLAS, and CMS,''
Phys. Rev. D \textbf{97}, no.9, 095033 (2018)
doi:10.1103/PhysRevD.97.095033
[arXiv:1708.05389 [hep-ph]].
%86 citations counted in INSPIRE as of 23 Dec 2026

%\cite{Cohen:2020afv}
\bibitem{Cohen:2020afv}
T.~Cohen, J.~Doss and M.~Freytsis,
%``Jet Substructure from Dark Sector Showers,''
JHEP \textbf{09}, 118 (2020)
doi:10.1007/JHEP09(2020)118
[arXiv:2004.00631 [hep-ph]].
%68 citations counted in INSPIRE as of 23 Dec 2026

%\cite{Knapen:2021eip}
\bibitem{Knapen:2021eip}
S.~Knapen, J.~Shelton and D.~Xu,
%``Perturbative benchmark models for a dark shower search program,''
Phys. Rev. D \textbf{103}, no.11, 115013 (2021)
doi:10.1103/PhysRevD.103.115013
[arXiv:2103.01238 [hep-ph]].
%86 citations counted in INSPIRE as of 23 Dec 2026

%\cite{Linthorne:2021oiz}
\bibitem{Linthorne:2021oiz}
D.~Linthorne and D.~Stolarski,
%``Triggering on emerging jets,''
Phys. Rev. D \textbf{104}, no.3, 035019 (2021)
doi:10.1103/PhysRevD.104.035019
[arXiv:2103.08620 [hep-ph]].
%27 citations counted in INSPIRE as of 24 Dec 2026

%\cite{Lu:2023gjk}
\bibitem{Lu:2023gjk}
C.~T.~Lu, H.~Lv, W.~Shen, L.~Wu and J.~Zhang,
%``Probing dark QCD sector through the Higgs portal with machine learning at the LHC,''
JHEP \textbf{08}, 187 (2023)
doi:10.1007/JHEP08(2023)187
[arXiv:2304.03237 [hep-ph]].
%16 citations counted in INSPIRE as of 24 Dec 2026

%\cite{Carrasco:2023loy}
\bibitem{Carrasco:2023loy}
J.~Carrasco and J.~Zurita,
%``Emerging jet probes of strongly interacting dark sectors,''
JHEP \textbf{01}, 034 (2024)
doi:10.1007/JHEP01(2024)034
[arXiv:2307.04847 [hep-ph]].
%23 citations counted in INSPIRE as of 24 Dec 2026

%\cite{Chen:2025btv}
\bibitem{Chen:2025btv}
W.~Chen, C.~T.~Lu and H.~Shen,
%``Probing gluons-enriched dark jets from Higgs boson exotic decays at the LHC,''
JHEP \textbf{07}, 17 (2026)
doi:10.1007/JHEP07(2026)017
[arXiv:2512.24814 [hep-ph]].
%8 citations counted in INSPIRE as of 24 Dec 2026

%\cite{Cheng:2026bqf}
\bibitem{Cheng:2026bqf}
H.~C.~Cheng, X.~H.~Jiang, L.~Li and E.~Salvioni,
%``Dark Matter on a Slide,''
[arXiv:2604.06315 [hep-ph]].
%2 citations counted in INSPIRE as of 23 Dec 2026

%\cite{Li:2026jop}
\bibitem{Li:2026jop}
J.~Li, J.~Pei and R.~Zhang,
%``Disentangling Dark Gauge Symmetries with Deep Learning on the Lund Jet Plane,''
[arXiv:2606.25513 [hep-ph]].
%3 citations counted in INSPIRE as of 23 Dec 2026

%\cite{FASER:2022hcn}
\bibitem{FASER:2022hcn}
H.~Abreu \textit{et al.} [FASER],
%``The FASER detector,''
JINST \textbf{19}, no.05, P05066 (2024)
doi:10.1088/1748-0221/19/05/P05066
[arXiv:2207.11427 [physics.ins-det]].
%214 citations counted in INSPIRE as of 24 Dec 2026

%\cite{Chou:2016lxi}
\bibitem{Chou:2016lxi}
J.~P.~Chou, D.~Curtin and H.~J.~Lubatti,
%``New Detectors to Explore the Lifetime Frontier,''
Phys. Lett. B \textbf{767}, 29-36 (2017)
doi:10.1016/j.physletb.2017.01.043
[arXiv:1606.06298 [hep-ph]].
%326 citations counted in INSPIRE as of 25 Dec 2026

%\cite{Gligorov:2018vkc}
\bibitem{Gligorov:2018vkc}
V.~V.~Gligorov, S.~Knapen, B.~Nachman, M.~Papucci and D.~J.~Robinson,
%``Leveraging the ALICE/L3 cavern for long-lived particle searches,''
Phys. Rev. D \textbf{99}, no.1, 015023 (2019)
doi:10.1103/PhysRevD.99.015023
[arXiv:1810.03636 [hep-ph]].
%94 citations counted in INSPIRE as of 16 Dec 2026

%\cite{Archer-Smith:2021ntx}
\bibitem{Archer-Smith:2021ntx}
P.~Archer-Smith, D.~Linthorne and D.~Stolarski,
%``Emerging jets displaced into the future,''
JHEP \textbf{02}, 027 (2022)
doi:10.1007/JHEP02(2022)027
[arXiv:2112.05690 [hep-ph]].
%10 citations counted in INSPIRE as of 24 Dec 2026

%\cite{Albouy:2022cin}
\bibitem{Albouy:2022cin}
G.~Albouy, J.~Barron, H.~Beauchesne, E.~Bernreuther, M.~Bona, C.~Cazzaniga, C.~Cesarotti, T.~Cohen, A.~de Cosa and D.~Curtin, \textit{et al.}
%``Theory, phenomenology, and experimental avenues for dark showers: a Snowmass 2021 report,''
Eur. Phys. J. C \textbf{82}, no.12, 1132 (2022)
doi:10.1140/epjc/s10052-022-11048-8
[arXiv:2203.09503 [hep-ph]].
%101 citations counted in INSPIRE as of 24 Dec 2026

%\cite{Cheng:2019yai}
\bibitem{Cheng:2019yai}
H.~C.~Cheng, L.~Li, E.~Salvioni and C.~B.~Verhaaren,
%``Light Hidden Mesons through the Z Portal,''
JHEP \textbf{11}, 031 (2019)
doi:10.1007/JHEP11(2019)031
[arXiv:1906.02198 [hep-ph]].
%47 citations counted in INSPIRE as of 18 Dec 2026

%\cite{CMS:2021juv}
\bibitem{CMS:2021juv}
A.~Tumasyan \textit{et al.} [CMS],
%``Search for Long-Lived Particles Decaying in the CMS End Cap Muon Detectors in Proton-Proton Collisions at $\sqrt s$ =13{\,}{\,}TeV,''
Phys. Rev. Lett. \textbf{127}, no.26, 261804 (2021)
doi:10.1103/PhysRevLett.127.261804
[arXiv:2107.04838 [hep-ex]].
%98 citations counted in INSPIRE as of 25 Dec 2026

%\cite{Liu:2025bbc}
\bibitem{Liu:2025bbc}
W.~Liu, J.~Lockyer and S.~Kulkarni,
%``Hidden valley scenario sensitivity in the CMS muon end cap detector,''
Phys. Rev. D \textbf{112}, no.7, 075029 (2025)
doi:10.1103/j4dk-qfy4
[arXiv:2505.03058 [hep-ph]].
%15 citations counted in INSPIRE as of 24 Dec 2026

%\cite{Dev:2013wba}
\bibitem{Dev:2013wba}
P.~S.~B.~Dev, A.~Pilaftsis and U.~k.~Yang,
%``New Production Mechanism for Heavy Neutrinos at the LHC,''
Phys. Rev. Lett. \textbf{112}, no.8, 081801 (2014)
doi:10.1103/PhysRevLett.112.081801
[arXiv:1308.2209 [hep-ph]].
%186 citations counted in INSPIRE as of 16 Dec 2026

%\cite{Alva:2014gxa}
\bibitem{Alva:2014gxa}
D.~Alva, T.~Han and R.~Ruiz,
%``Heavy Majorana neutrinos from $W\gamma$ fusion at hadron colliders,''
JHEP \textbf{02}, 072 (2015)
doi:10.1007/JHEP02(2015)072
[arXiv:1411.7305 [hep-ph]].
%207 citations counted in INSPIRE as of 23 Dec 2026

%\cite{Berlin:2018tvf}
\bibitem{Berlin:2018tvf}
A.~Berlin, N.~Blinov, S.~Gori, P.~Schuster and N.~Toro,
%``Cosmology and Accelerator Tests of Strongly Interacting Dark Matter,''
Phys. Rev. D \textbf{97}, no.5, 055033 (2018)
doi:10.1103/PhysRevD.97.055033
[arXiv:1801.05805 [hep-ph]].
%141 citations counted in INSPIRE as of 23 Dec 2026

%\cite{Bernreuther:2019pfb}
\bibitem{Bernreuther:2019pfb}
E.~Bernreuther, F.~Kahlhoefer, M.~Kr{\"a}mer and P.~Tunney,
%``Strongly interacting dark sectors in the early Universe and at the LHC through a simplified portal,''
JHEP \textbf{01}, 162 (2020)
doi:10.1007/JHEP01(2020)162
[arXiv:1907.04346 [hep-ph]].
%103 citations counted in INSPIRE as of 24 Dec 2026

%\cite{Born:2023vll}
\bibitem{Born:2023vll}
S.~Born, R.~Karur, S.~Knapen and J.~Shelton,
%``Scouting for dark showers at CMS and LHCb,''
Phys. Rev. D \textbf{108}, no.3, 035034 (2023)
doi:10.1103/PhysRevD.108.035034
[arXiv:2303.04167 [hep-ph]].
%30 citations counted in INSPIRE as of 21 Dec 2026

%\cite{Alwall:2014hca}
\bibitem{Alwall:2014hca}
J.~Alwall, R.~Frederix, S.~Frixione, V.~Hirschi, F.~Maltoni, O.~Mattelaer, H.~S.~Shao, T.~Stelzer, P.~Torrielli and M.~Zaro,
%``The automated computation of tree-level and next-to-leading order differential cross sections, and their matching to parton shower simulations,''
JHEP \textbf{07}, 079 (2014)
doi:10.1007/JHEP07(2014)079
[arXiv:1405.0301 [hep-ph]].
%11295 citations counted in INSPIRE as of 25 Dec 2026

%\cite{Bierlich:2022pfr}
\bibitem{Bierlich:2022pfr}
C.~Bierlich, S.~Chakraborty, N.~Desai, L.~Gellersen, I.~Helenius, P.~Ilten, L.~L{\"o}nnblad, S.~Mrenna, S.~Prestel and C.~T.~Preuss, \textit{et al.}
%``A comprehensive guide to the physics and usage of PYTHIA 8.3,''
SciPost Phys. Codeb. \textbf{2022}, 8 (2022)
doi:10.21468/SciPostPhysCodeb.8
[arXiv:2203.11601 [hep-ph]].
%2118 citations counted in INSPIRE as of 25 Dec 2026

%\cite{Carloni:2010tw}
\bibitem{Carloni:2010tw}
L.~Carloni and T.~Sjostrand,
%``Visible Effects of Invisible Hidden Valley Radiation,''
JHEP \textbf{09}, 105 (2010)
doi:10.1007/JHEP09(2010)105
[arXiv:1006.2911 [hep-ph]].
%128 citations counted in INSPIRE as of 24 Dec 2026

%\cite{Carloni:2011kk}
\bibitem{Carloni:2011kk}
L.~Carloni, J.~Rathsman and T.~Sjostrand,
%``Discerning Secluded Sector gauge structures,''
JHEP \textbf{04}, 091 (2011)
doi:10.1007/JHEP04(2011)091
[arXiv:1102.3795 [hep-ph]].
%108 citations counted in INSPIRE as of 24 Dec 2026

%\cite{Cazzaniga:2025piw}
\bibitem{Cazzaniga:2025piw}
C.~Cazzaniga, A.~de Cosa, F.~Kahlhoefer, A.~S.~Maria, R.~Seidita and E.~Sitti,
%``Probing the Higgs portal to a strongly-interacting dark sector at the FCC-ee,''
Eur. Phys. J. C \textbf{86}, no.4, 426 (2026)
doi:10.1140/epjc/s10052-026-15671-7
[arXiv:2510.17675 [hep-ph]].
%5 citations counted in INSPIRE as of 03 Dec 2026

%\cite{FernandezPerezTomei:2022saj}
\bibitem{FernandezPerezTomei:2022saj}
T.~R.~Fernandez Perez Tomei [CMS],
%``The High-Level Trigger for the CMS Phase-2 Upgrade,''
PoS \textbf{ICHEP2022}, 209
doi:10.22323/1.414.0209
[arXiv:2211.03684 [hep-ex]].
%4 citations counted in INSPIRE as of 21 Dec 2026

%\cite{ParticleDataGroup:2024cfk}
\bibitem{ParticleDataGroup:2024cfk}
S.~Navas \textit{et al.} [Particle Data Group],
%``Review of particle physics,''
Phys. Rev. D \textbf{110}, no.3, 030001 (2024)
doi:10.1103/PhysRevD.110.030001
%7022 citations counted in INSPIRE as of 25 Dec 2026

%\cite{CMS:2014pgm}
\bibitem{CMS:2014pgm}
S.~Chatrchyan \textit{et al.} [CMS],
%``Description and Performance of Track and Primary-Vertex Reconstruction with the CMS Tracker,''
JINST \textbf{9}, no.10, P10009 (2014)
doi:10.1088/1748-0221/9/10/P10009
[arXiv:1405.6569 [physics.ins-det]].
%1912 citations counted in INSPIRE as of 24 Dec 2026

%\cite{Mitridate:2023tbj}
\bibitem{Mitridate:2023tbj}
A.~Mitridate, M.~Papucci, C.~W.~Wang, C.~Pe{\~n}a and S.~Xie,
%``Energetic long-lived particles in the CMS muon chambers,''
Phys. Rev. D \textbf{108}, no.5, 5 (2023)
doi:10.1103/PhysRevD.108.055040
[arXiv:2304.06109 [hep-ph]].
%26 citations counted in INSPIRE as of 24 Dec 2026

%\cite{Lu:2024ade}
\bibitem{Lu:2024ade}
C.~T.~Lu, X.~Wang, X.~Wei and Y.~Wu,
%``Probing long-lived doubly charged scalar in the Georgi-Machacek model at the LHC and in far detectors,''
JHEP \textbf{02}, 149 (2025)
doi:10.1007/JHEP02(2025)149
[arXiv:2410.19561 [hep-ph]].
%14 citations counted in INSPIRE as of 21 Dec 2026

%\cite{Dercks:2018wum}
\bibitem{Dercks:2018wum}
D.~Dercks, H.~K.~Dreiner, M.~Hirsch and Z.~S.~Wang,
%``Long-Lived Fermions at AL3X,''
Phys. Rev. D \textbf{99}, no.5, 055020 (2019)
doi:10.1103/PhysRevD.99.055020
[arXiv:1811.01995 [hep-ph]].
%87 citations counted in INSPIRE as of 04 Dec 2026

%\cite{Bauer:2019vqk}
\bibitem{Bauer:2019vqk}
M.~Bauer, O.~Brandt, L.~Lee and C.~Ohm,
%``ANUBIS: Proposal to search for long-lived neutral particles in CERN service shafts,''
[arXiv:1909.13022 [physics.ins-det]].
%155 citations counted in INSPIRE as of 25 Dec 2026

%\cite{Shah:2024fpl}
\bibitem{Shah:2024fpl}
A.~Shah [ANUBIS],
%``Searches for long-lived particles with the ANUBIS experiment,''
PoS \textbf{EPS-HEP2023}, 051 (2024)
doi:10.22323/1.449.0051
[arXiv:2401.11604 [hep-ex]].
%16 citations counted in INSPIRE as of 08 Dec 2026

%\cite{Dreiner:2020qbi}
\bibitem{Dreiner:2020qbi}
H.~K.~Dreiner, J.~Y.~G{\"u}nther and Z.~S.~Wang,
%``$R$-parity violation and light neutralinos at ANUBIS and MAPP,''
Phys. Rev. D \textbf{103}, no.7, 075013 (2021)
doi:10.1103/PhysRevD.103.075013
[arXiv:2008.07539 [hep-ph]].
%57 citations counted in INSPIRE as of 30 Nov 2026

%\cite{CODEX-b:2019jve}
\bibitem{CODEX-b:2019jve}
G.~Aielli \textit{et al.} [CODEX-b],
%``Expression of interest for the CODEX-b detector,''
Eur. Phys. J. C \textbf{80}, no.12, 1177 (2020)
doi:10.1140/epjc/s10052-020-08711-3
[arXiv:1911.00481 [hep-ex]].
%202 citations counted in INSPIRE as of 18 Dec 2026

%\cite{Gligorov:2017nwh}
\bibitem{Gligorov:2017nwh}
V.~V.~Gligorov, S.~Knapen, M.~Papucci and D.~J.~Robinson,
%``Searching for Long-lived Particles: A Compact Detector for Exotics at LHCb,''
Phys. Rev. D \textbf{97}, no.1, 015023 (2018)
doi:10.1103/PhysRevD.97.015023
[arXiv:1708.09395 [hep-ph]].
%347 citations counted in INSPIRE as of 25 Dec 2026

%\cite{MATHUSLA:2020uve}
\bibitem{MATHUSLA:2020uve}
C.~Alpigiani \textit{et al.} [MATHUSLA],
%``An Update to the Letter of Intent for MATHUSLA: Search for Long-Lived Particles at the HL-LHC,''
doi:10.2172/1659442
[arXiv:2009.01693 [physics.ins-det]].
%129 citations counted in INSPIRE as of 18 Dec 2026

%\cite{MATHUSLA:2018bqv}
\bibitem{MATHUSLA:2018bqv}
C.~Alpigiani \textit{et al.} [MATHUSLA],
%``A Letter of Intent for MATHUSLA: A Dedicated Displaced Vertex Detector above ATLAS or CMS.,''
[arXiv:1811.00927 [physics.ins-det]].
%121 citations counted in INSPIRE as of 21 Dec 2026

%\cite{Alloul:2013bka}
\bibitem{Alloul:2013bka}
A.~Alloul, N.~D.~Christensen, C.~Degrande, C.~Duhr and B.~Fuks,
%``FeynRules  2.0 - A complete toolbox for tree-level phenomenology,''
Comput. Phys. Commun. \textbf{185}, 2250-2300 (2014)
doi:10.1016/j.cpc.2014.04.012
[arXiv:1310.1921 [hep-ph]].
%3236 citations counted in INSPIRE as of 25 Dec 2026

%\cite{Degrande:2011ua}
\bibitem{Degrande:2011ua}
C.~Degrande, C.~Duhr, B.~Fuks, D.~Grellscheid, O.~Mattelaer and T.~Reiter,
%``UFO - The Universal FeynRules Output,''
Comput. Phys. Commun. \textbf{183}, 1201-1214 (2012)
doi:10.1016/j.cpc.2012.01.022
[arXiv:1108.2040 [hep-ph]].
%1757 citations counted in INSPIRE as of 25 Dec 2026

%\cite{ATLAS:2019qrr}
\bibitem{ATLAS:2019qrr}
M.~Aaboud \textit{et al.} [ATLAS],
%``Search for long-lived neutral particles in $pp$ collisions at $\sqrt{s}$ = 13 TeV that decay into displaced hadronic jets in the ATLAS calorimeter,''
Eur. Phys. J. C \textbf{79}, no.6, 481 (2019)
doi:10.1140/epjc/s10052-019-6962-6
[arXiv:1902.03094 [hep-ex]].
%128 citations counted in INSPIRE as of 18 Dec 2026

%\cite{ATLAS:2024grv}
\bibitem{ATLAS:2024grv}
G.~Aad \textit{et al.} [ATLAS],
%``Search for Light Long-Lived Particles in pp Collisions at s=13{\,}{\,}TeV Using Displaced Vertices in the ATLAS Inner Detector,''
Phys. Rev. Lett. \textbf{133}, no.16, 161803 (2024)
[erratum: Phys. Rev. Lett. \textbf{135}, no.25, 259901 (2025)]
doi:10.1103/PhysRevLett.133.161803
[arXiv:2403.15332 [hep-ex]].
%58 citations counted in INSPIRE as of 25 Dec 2026

%\cite{Katz:2015zba}
\bibitem{Katz:2015zba}
A.~Katz, M.~Reece and A.~Sajjad,
%``Continuum-mediated dark matter{\textendash}baryon scattering,''
Phys. Dark Univ. \textbf{12}, 24-36 (2016)
doi:10.1016/j.dark.2016.01.002
[arXiv:1509.03628 [hep-ph]].
%22 citations counted in INSPIRE as of 16 Dec 2026

%\cite{deBlas:2019rxi}
\bibitem{deBlas:2019rxi}
J.~de Blas, M.~Cepeda, J.~D'Hondt, R.~K.~Ellis, C.~Grojean, B.~Heinemann, F.~Maltoni, A.~Nisati, E.~Petit and R.~Rattazzi, \textit{et al.}
%``Higgs Boson Studies at Future Particle Colliders,''
JHEP \textbf{01}, 139 (2020)
doi:10.1007/JHEP01(2020)139
[arXiv:1905.03764 [hep-ph]].
%527 citations counted in INSPIRE as of 16 Dec 2026

%\cite{CMS:2022dwd}
\bibitem{CMS:2022dwd}
A.~Tumasyan \textit{et al.} [CMS],
%``A portrait of the Higgs boson by the CMS experiment ten years after the discovery.,''
Nature \textbf{607}, no.7917, 60-68 (2022)
[erratum: Nature \textbf{623}, no.7985, E4 (2023)]
doi:10.1038/s41586-022-04892-x
[arXiv:2207.00043 [hep-ex]].
%1137 citations counted in INSPIRE as of 25 Dec 2026

%\cite{PDG:2026}
\bibitem{PDG:2026}
F.~Takahashi \textit{et al.} (Particle Data Group),
%``Review of Particle Physics,''
Int. J. Mod. Phys. A \textbf{41}, 2630011 (2026)
doi:10.1142/S0217751X26300115.

%\cite{Peskin:1991sw}
\bibitem{Peskin:1991sw}
M.~E.~Peskin and T.~Takeuchi,
%``Estimation of oblique electroweak corrections,''
Phys. Rev. D \textbf{46}, 381-409 (1992)
doi:10.1103/PhysRevD.46.381
%2991 citations counted in INSPIRE as of 25 Dec 2026

%\cite{Albergaria:2023nby}
\bibitem{Albergaria:2023nby}
F.~Albergaria, D.~Jur{\v{c}}iukonis and L.~Lavoura,
%``The oblique parameters from arbitrary new fermions,''
JHEP \textbf{05}, 190 (2024)
doi:10.1007/JHEP05(2024)190
[arXiv:2312.09099 [hep-ph]].
%7 citations counted in INSPIRE as of 05 Nov 2026

%In Scenario 1 and Scenario 3, we consider a mixed configuration consisting of three dark pion species with distinct lifetimes. However, the standard punch-through jet veto requirement inevitably introduces an artificial inefficiency by misidentifying valid signal events. This over-rejection becomes particularly severe when the abundance ratios of the three dark pion flavors are comparable and the benchmark dark pion ($4900111$) possesses a relatively short lifetime ($c\tau < 100~\text{mm}$). Under this specific parameter space, a significant fraction of the short-lived dark pions decay in close proximity to the interaction point (IP). The resulting hadronic final-state products are directly reconstructed as conventional SM-like PF jets by the CMS Particle-Flow algorithm. Consequently, the highly collimated MDS cluster and its associated fake PF jet fall within the same $\Delta R < 0.4$ cone, causing these genuine signal events to be erroneously vetoed.

%To mitigate this signal loss, inspired by Ref.~\cite{Gershtein:2020mwi}, we introduce a complementary displaced vertex (DV) recovery mechanism. Specifically, for events that fail the primary punch-through jet veto, a secondary validation is performed utilizing inner tracking information. An MDS cluster is successfully recovered as a signal candidate if it encapsulates a qualified DV, which is algorithmically defined by the following criteria:
%\begin{itemize}
    %\item \textbf{Track Selection:} We collect candidate tracks within a cone of $\Delta R < 0.4$ centered on the MDS cluster axis, requiring each track to satisfy $p_T > 2.0~\text{GeV}$ and a transverse impact parameter $\lvert d_0 \rvert > 1.0~\text{mm}$.
    %\item \textbf{Track Multiplicity:} The cluster must be matched with at least four candidate tracks satisfying the track selection criteria.
    %\item \textbf{Vertex Consistency:} To ensure these tracks originate from a common physical vertex, we require at least four tracks to satisfy spatial consistency constraints relative to a seed track, namely $\Delta d_{xy} < 1.0~\text{mm}$ and $\Delta d_z < 5.0~\text{mm}$.
%\end{itemize}
%If these DV requirements are satisfied, the signal event is retained, thereby maximizing the signal acceptance.

%To quantify the impact of this DV recovery framework, we take the scenario with $y/\tilde{y} = 1$ in Scenario 3 as example, which exhibits the most pronounced improvement across our analysis. A detailed comparison of the event yields with and without the DV recovery is summarized in Table~\ref{tab:DV_comparison}. The results indicate that although the recovered event count exhibits a noticeable absolute increase, this increment remains statistically marginal when evaluated against the total simulated sample of $10^6$ events. Given that the inclusion of the DV criteria does not significantly alter the ultimate exclusion limits or discovery potentials, for the sake of simplicity and maintaining a conservative approach in our physics analysis, all subsequent numerical results presented in this work are derived utilizing exclusively the standard punch-through jet veto to discriminate our signal from the SM backgrounds.
\end{thebibliography}
\end{document}